\documentclass[aip, cha, amsmath, amssymb, reprint]{revtex4-2}

\usepackage{graphicx}

\usepackage{newtx}
\usepackage[utf8]{inputenc}
\usepackage[T1]{fontenc}
\usepackage[english]{babel}
\usepackage{mathtools}
\usepackage{mleftright}
\usepackage{etoolbox}

\usepackage[rgb]{xcolor}
\usepackage{hyperref}
\hypersetup{
    colorlinks,
    linkcolor={red!50!black},
    citecolor={blue!50!black},
    urlcolor={blue!80!black}
}

\newcommand{\D}[1]{\mathop{\mathrm{d}#1}}
\renewcommand{\Im}{\operatorname{Im}}
\renewcommand{\Re}{\operatorname{Re}}
\newcommand{\erfc}{\operatorname{erfc}}
\newcommand{\DawsonF}{\operatorname{F}}
\newcommand{\arccot}{\operatorname{arccot}}
\newcommand{\sign}{\operatorname{sign}}
\newcommand{\Hv}{\operatorname{H}}
\newcommand{\bigO}{\operatorname{O}}
\newcommand{\smallo}{\operatorname{o}}
\newcommand{\wFaddeeva}{\operatorname{w}}
\newcommand{\BesselI}{\operatorname{I}}
\newcommand{\Ei}{\operatorname{Ei}}
\newcommand{\gammaE}{\gammaup_{\mathrm{E}}}
\newcommand{\on}{\mathrm{c}}
\newcommand{\normal}{{\smash{\mathrm{N}}}}
\newcommand{\cauchy}{{\smash{\mathrm{C}}}}
\newcommand{\sinc}{\operatorname{sinc}}
\newcommand{\I}{\mathrm{i}}
\newcommand{\E}{\mathrm{e}}
\newcommand{\cOmega}{\mathnormal{\Omega}}
\newcommand{\cDelta}{\mathnormal{\Delta}}
\newcommand{\cPhi}{\mathnormal{\Phi}}
\newcommand{\abs}[1]{\left|#1\right|}
\NewDocumentCommand{\fun}{O{\lparen} O{\rparen} m m}{#3\mleft#1#4\mright#2}
\newcommand{\cond}[3]{#1\mleft(#2\,\middle|\,#3\mright)}
\newcommand{\point}{\mathpunct{.}}
\newcommand{\pvint}{\fint}
\NewDocumentCommand{\Hilbert}{m m O{}}{\mathcal H\mleft(#1\mright)#3\mleft(#2\mright)}
\NewDocumentCommand{\HypergeometricSymbol}{m m}{\mathord{{\vphantom{\mathrm F}}_{\vphantom{#2}#1}\mathrm F_{\vphantom{#1}#2}}}
\NewDocumentCommand{\HypergeometricPFQ}{m m m m m}{\HypergeometricSymbol{#1}{#2}\mleft(\genfrac{}{}{0pt}{}{#3}{#4};#5\mright)}
\NewDocumentCommand{\KummerF}{m m m}{\HypergeometricPFQ{1}{1}{#1}{#2}{#3}}
\newcommand{\familyprime}{\mkern1mu\mathord{\smash{\raisebox{0.55ex}{\ensuremath{\scriptstyle\prime}}}}}
\newcommand{\cLambda}{\mathnormal{\Lambda}}
\newcommand{\cXi}{\mathnormal{\Xi}}
\newcommand{\degree}{{}^\circ}
\newcommand{\K}[1]{\mathcal K_{#1}}
\newcommand{\Kf}[1]{{\hat{\mathcal K}}_{#1}}

\NewDocumentCommand{\twolineleftright}{m m m m}{\left#1 #3\vphantom{#3#4}\right.\\ \left.\vphantom{#3#4}#4 \right#2}

\makeatletter
\newcommand{\lfracslashfactor}{700}
\newcommand{\lfrac@slash@aux}[3]{%
  \begingroup
  \delimiterfactor=\lfracslashfactor\relax
  \delimitershortfall=1000pt
  \nulldelimiterspace=0pt
  \hbox{$\m@th#1\left.\vphantom{#2#3}\right/$}%
  \endgroup
}
\newcommand{\lfrac@slash}[2]{%
  \mathchoice
    {\lfrac@slash@aux{\displaystyle}{#1}{#2}}
    {\lfrac@slash@aux{\textstyle}{#1}{#2}}
    {\lfrac@slash@aux{\scriptstyle}{#1}{#2}}
    {\lfrac@slash@aux{\scriptscriptstyle}{#1}{#2}}%
}
\NewDocumentCommand{\lfrac}{o o m m}{%
  \mathord{%
    \IfNoValueTF{#1}
      {%
        \mathord{#3}%
        \mathord{\smash{\lfrac@slash{#3}{#4}}}%
        \mathord{#4}%
      }
      {%
        \left#1
        \mathord{#3}%
        \mathord{\smash{\lfrac@slash{#3}{#4}}}%
        \mathord{#4}%
        \IfNoValueTF{#2}{\right.}{\right#2}%
      }%
  }%
}
\makeatother

\makeatletter
\def\@email#1#2{%
 \endgroup
 \patchcmd{\titleblock@produce}
  {\frontmatter@RRAPformat}
  {\frontmatter@RRAPformat{\produce@RRAP{*#1\href{mailto:#2}{#2}}}\frontmatter@RRAPformat}
  {}{}
}%
\makeatother
\begin{document}


\title[Synchronization onset in ensembles of noisy inertial rotators]{A geometric perspective on synchronization onset in large ensembles of noisy inertial rotators}
\author{V. A. Kostin}
 \email{vasily.kostin@itmm.unn.ru}
 \affiliation{Gaponov-Grekhov Institute of Applied Physics of the Russian Academy of Sciences, 46 Ul'yanov Street, Nizhny Novgorod 603951, Russia
}
 \affiliation{Department of Control Theory, Lobachevsky State University of Nizhny Novgorod, 23 Gagarin Avenue, Nizhny Novgorod 603022, Russia
}
\author{L. A. Smirnov}
 \affiliation{Department of Control Theory, Lobachevsky State University of Nizhny Novgorod, 23 Gagarin Avenue, Nizhny Novgorod 603022, Russia
}

\date{\today}

\allowdisplaybreaks

\begin{abstract}
  We study synchronization onset in large ensembles of globally coupled noisy inertial rotators with phase-lagged coupling and arbitrary natural-frequency distributions.
  Expanding the stationary Fokker--Planck equation in the mean-field amplitude, we reduce the onset problem for any frequency density to a linear and a cubic response kernel of a single free rotator, which depend on the inertia but not on the density.
  The linear kernel is the free-rotator susceptibility given by the Kubo formula; the cubic kernel is reduced to real, nonoscillatory convolution integrals.
  Convolved with the frequency density, they yield the candidate synchronization frequencies and couplings, the forward or backward direction of the weakly synchronized branch, and the linear stability of incoherence.
  These are tied together by the hodograph of the linear response, a Nyquist plot of the dispersion relation of incoherence: its intersections with the coupling-phase ray locate marginal onsets, its crossing directions and tangencies fix the local transition type, and its windings count unstable modes as in the Penrose criterion for collisionless plasma stability.
  For broad densities, the hodograph is the analytic signal of the density without inertia and its derivative at any positive inertia, making the analogy with a Vlasov plasma literal.
  For purely odd coupling, inertia then renders every regular attractive branch backward, replaces the local curvature test by a nonlocal one, and permits repulsive onset for sufficiently resolved multimodal densities.
  Applying the theory to representative frequency densities, we obtain limiting phase lags separating forward (supercritical) from backward (subcritical) onset.
\end{abstract}

\maketitle

\begin{quotation}
  Large populations of coupled oscillators synchronize once the coupling exceeds a threshold, and whether the transition is gradual or abrupt depends on the spread of natural frequencies, on noise, on inertia, and on a phase lag in the coupling.
  We show that for noisy rotators with inertia all this information is contained in two response functions of a single free rotator, and that the onset can be read off a curve in the complex plane---a Nyquist-type hodograph of the linear response.
  Its intersections locate candidate onsets, its crossing directions and tangencies characterize the local transition, and its windings reveal how inertia can permit onset under purely odd repulsive coupling in populations with multimodal frequency distributions.
\end{quotation}

\section{\label{sec:introduction}Introduction}

The Kuramoto model of globally coupled phase oscillators\cite{kuramoto_self-entrainment_1975,kuramoto_chemical_1984} remains the basic paradigm for the emergence of collective synchrony in large heterogeneous populations.\cite{strogatz_kuramoto_2000,acebron_kuramoto_2005,pikovsky_dynamics_2015}
In the thermodynamic limit, the incoherent state loses stability at a critical coupling, and a partially synchronized state with a nonzero mean field branches off.
The location of this onset is remarkably insensitive to the shape of the distribution of natural frequencies: for a symmetric unimodal density, it is fixed by the peak value alone, whereas the emerging branch is governed by the curvature at the peak.\cite{kuramoto_chemical_1984,strogatz_kuramoto_2000,chiba_proof_2015}
Beyond this simplest case, the shape of the distribution matters in many ways.
Flat-topped densities produce discontinuous transitions.\cite{pazo_thermodynamic_2005,basnarkov_phase_2007}
For asymmetric densities, the synchronization frequency at onset becomes an additional unknown, which coincides with the rotation velocity of the marginal perturbation of incoherence.\cite{basnarkov_kuramoto_2008}
A phase lag in the coupling, as in the Sakaguchi--Kuramoto model,\cite{sakaguchi_soluble_1986} brings the Hilbert transform of the density into the onset condition and opens a variety of nonuniversal scenarios, in which synchrony can decay with increasing coupling, incoherence can regain stability, and several partially synchronized states can coexist.\cite{omelchenko_nonuniversal_2012,omelchenko_bifurcations_2013}
Higher coupling harmonics alter the scaling of the onset\cite{crawford_scaling_1995,crawford_synchronization_1999,chiba_center_2011} and produce a multiplicity of synchronous states that exist already before incoherence loses stability.\cite{komarov_multiplicity_2013,komarov_kuramoto_2014}
Bimodal densities, the simplest multimodal case, add competing onsets at different frequencies, standing and traveling waves, bistability, and hysteresis,\cite{bonilla_nonlinear_1992,crawford_amplitude_1994,bonilla_time-periodic_1998,acebron_breaking_1998,martens_exact_2009,pazo_existence_2009,pietras_first-order_2018} and widely separated frequency groups interact resonantly.\cite{komarov_dynamics_2013}
In each of these cases, the transition is decided by a few functionals of the frequency density; which functionals matter depends on the model.

Noise is unavoidable in physical realizations and changes the mathematical structure of the problem.
The kinetic equation becomes a Fokker--Planck equation,\cite{kuramoto_chemical_1984,sakaguchi_cooperative_1988} and the incoherent state, which without noise is only neutrally stable and relaxes through a generalized Landau damping,\cite{strogatz_stability_1991,strogatz_coupled_1992,chiba_proof_2015,dietert_stability_2016,fernandez_landau_2016} acquires a genuine linear-stability threshold with a spectral gap,\cite{strogatz_stability_1991} so that the onset becomes accessible to bifurcation theory and amplitude expansions.\cite{kuramoto_chemical_1984,bonilla_nonlinear_1992,crawford_amplitude_1994,bonilla_chapman-enskog_2000}
For first-harmonic coupling, the coefficients of the amplitude equation remain finite as the noise vanishes,\cite{crawford_amplitude_1994} whereas higher coupling harmonics make them singular.\cite{crawford_scaling_1995,crawford_synchronization_1999}
Noise also smooths the frequency density before the mean field probes it: the noisy onset coupling is determined by the density averaged over a noise-dependent frequency scale,\cite{sakaguchi_cooperative_1988} and increasing noise gradually erases the bimodal structure of the phase diagram.\cite{campa_phase_2020}
Exact low-dimensional reductions\cite{ott_low_2008} survive for Cauchy noise,\cite{tonjes_low-dimensional_2020} which has made a complete bifurcation analysis of noisy bimodal ensembles possible;\cite{kostin_synchronization_2023} for Gaussian noise, one works with the Fokker--Planck equation itself, with hierarchies of order parameters,\cite{campa_phase_2020} or with circular-cumulant closures.\cite{tyulkina_dynamics_2018,goldobin_kinetic_2025}

Inertia enters whenever the oscillators are rotators with a finite moment of inertia.
Second-order phase models of this kind describe synchronous machines in power grids, where generators and consumers form a naturally bimodal frequency distribution,\cite{filatrella_analysis_2008,dorfler_synchronization_2014,rodrigues_kuramoto_2016} Josephson junction arrays\cite{wiesenfeld_frequency_1998} with non-negligible junction capacitance,\cite{trees_synchronization_2005} coupled phase-locked loops with first-order loop filters,\cite{metivier_onset_2020} and biological oscillators with frequency adaptation;\cite{ermentrout_adaptive_1991} the now standard second-order extension of the Kuramoto model was motivated by applications of this kind.\cite{tanaka_first_1997,tanaka_self-synchronization_1997}
Sufficiently large inertia makes the transition discontinuous and hysteretic,\cite{tanaka_first_1997,olmi_hysteretic_2014} and in the noiseless model an arbitrarily small inertia can change the character of the onset, from continuous to discontinuous or vice versa;\cite{barre_bifurcations_2016} a phase lag in the coupling has a similar effect.\cite{metivier_onset_2020}
With noise, the single-rotator problem is the Kramers problem of Brownian motion in a tilted periodic potential,\cite{risken_fokker-planck_1996} whose stationary density has no closed form, and in the absence of frequency dispersion the population reduces to the Brownian version of the Hamiltonian mean-field model of long-range interacting particles.\cite{campa_statistical_2009,chavanis_brownian_2014,gupta_nonequilibrium_2014,komarov_synchronization_2014,gupta_statistical_2018}
The linear stability of incoherence in the noisy inertial model is known from its dispersion relation; the same analysis showed that inertia hardens the bifurcation from incoherence, turning a supercritical onset subcritical, and that the rotating-wave branches of bimodal ensembles can be unstable at birth.\cite{acebron_synchronization_2000}
The complete phase diagram in the space of inertia, noise, and frequency spread has been mapped for unimodal densities, with a first-order transition bounded from below by the linear-stability threshold of incoherence.\cite{gupta_nonequilibrium_2014,gupta_kuramoto_2014,gupta_statistical_2018}
The stationary self-consistency equations of a generic model with noise, phase lag, and distributed inertia and frequencies have been solved exactly, revealing reentrant synchronous regimes.\cite{komarov_synchronization_2014}
Small-inertia reductions have been obtained by the Chapman--Enskog method,\cite{bonilla_chapman-enskog_2000} by direct expansion of the stationary Fokker--Planck equation,\cite{munyaev_analytical_2020} and by cumulant-type closures that generalize the Ott--Antonsen reduction to small inertia,\cite{goldobin_kinetic_2025} and the Penrose method of plasma kinetic theory\cite{penrose_electrostatic_1960} has recently been applied to the stability of incoherence and the emergence of cluster states in the noisy inertial model.\cite{alexandrov_penrose_2024}

These results leave open how the onset location and type depend jointly on the frequency-density shape, coupling phase, and inertia in the presence of noise.
For the inertia-free noisy model, the answer is implicit in the amplitude expansions,\cite{bonilla_nonlinear_1992,crawford_amplitude_1994} and analytical criteria separating supercritical from subcritical transitions were obtained for small inertia;\cite{munyaev_analytical_2020} for the noiseless Sakaguchi--Kuramoto model, the onset is governed by the density and its Hilbert transform,\cite{sakaguchi_soluble_1986,omelchenko_bifurcations_2013} while in the noiseless inertial model with a phase lag unstable-manifold expansions yield a singular cubic coefficient that still distinguishes supercritical from subcritical onset.\cite{barre_bifurcations_2016,metivier_onset_2020}
At finite inertia and noise, however, the available approaches are numerical, restricted to small mass, or confined to the linear problem, and the way in which the shape of the density enters has not been made explicit.

In this paper we show that the stationary onset problem for noisy inertial rotators with phase-lagged first-harmonic coupling reduces, for an arbitrary frequency density, to two universal response kernels, a linear and a cubic one, which depend on the inertia but not on the density.
They arise from a perturbation expansion of the stationary Fokker--Planck equation in the mean-field amplitude, organized as a recursion over phase harmonics that extends directly to higher-harmonic coupling.
The linear kernel is the susceptibility of a free noisy rotator: by the Kubo formula,\cite{risken_fokker-planck_1996} its spectrum is the derivative of the phase autocorrelation function of the free rotator, which gives the kernel in closed form and makes its causality and analyticity transparent.
The cubic kernel is obtained through a phantom-frequency Fourier representation that turns the triple recursion integrals into real, nonoscillatory convolutions suitable for quadrature.
Convolution of the kernels with the frequency density then yields everything the stationary theory can say about the onset: the candidate synchronization frequencies and couplings, the direction, forward or backward, of the weakly synchronized branch, and the linear stability of incoherence.

The last two are tied together by a geometric object, the hodograph of the linear response, that is, the curve traced by the convolved linear kernel as the synchronization frequency runs along the real axis.
The hodograph is the Nyquist plot\cite{astrom_feedback_2008} of the dispersion relation of incoherence: its intersections with the ray of the coupling phase are the marginal candidates, the direction of crossing decides whether a candidate destabilizes or restabilizes incoherence, and its windings about the inverse-coupling point count the unstable modes, exactly as in the Penrose criterion.\cite{penrose_electrostatic_1960,alexandrov_penrose_2024}
The cubic kernel adds what the linear theory cannot provide: the sign of the weak-branch coefficient is fixed by the crossing direction together with the cubic response.
In the broad-distribution limits, the two degeneracies of the cubic theory become tangency conditions on the hodograph: loss of phase transversality corresponds to radial tangency, while cubic degeneracy corresponds to horizontal tangency at positive inertia and higher-order contact with the tangent line without inertia.
The cusps at which new candidate pairs are born are the stationary signature of the Bogdanov--Takens points known from bimodal ensembles.\cite{crawford_amplitude_1994,bonilla_time-periodic_1998,bonilla_chapman-enskog_2000,martens_exact_2009}

The shape dependence of the onset becomes most transparent for broad frequency densities, and there the analogy between the incoherent state and a collisionless plasma, noted for the inertia-free model in the context of Landau damping,\cite{strogatz_coupled_1992,strogatz_kuramoto_2000} becomes literal.
Without inertia, the leading hodograph is the analytic signal of the density, that is, the density with its Hilbert transform as imaginary part, exactly as for the noiseless Sakaguchi--Kuramoto model; at any fixed positive inertia, it is the derivative of the analytic signal, which is the dispersion curve of a Vlasov plasma whose velocity distribution is the frequency density.
Penrose's plot for a Maxwellian plasma (Fig.~1 of Ref.~\onlinecite{penrose_electrostatic_1960}) is, up to scaling and reflection, the inertial broad-distribution hodograph of a normal density, and the same curve describes identical rotators at large mass, whose Maxwellian spread of thermal angular velocities then plays the part of the frequency distribution.
The correspondence has physical content.
Purely odd attractive coupling finds a candidate at a nondegenerate global maximum of a broad smooth density, much as a self-gravitating medium is unstable for any single-humped velocity distribution.
For purely odd repulsive coupling, a regular candidate instead requires a stationary point with a positive Penrose integral, making geometric multimodality necessary but not sufficient in this limit.
Synchronization with repulsive coupling is known for populations that mix attractive and repulsive couplings;\cite{hong_kuramoto_2011} here the coupling is uniformly repulsive, and the mechanism is kinetic.
The passage from the analytic signal to its derivative also reverses the direction of the weak branch: the integrated cubic response is positive at any fixed positive inertia, so that every regular branch under purely odd attractive coupling becomes backward once the density is broad enough; this places the known hardening of the bifurcation with inertia\cite{acebron_synchronization_2000} on a quantitative footing.
The same passage replaces the local curvature test for symmetric densities by a nonlocal one, so that geometric mode splitting and the response of the onset to multimodality generally occur at different modal separations, and it ties the cubic degeneracy to the inflection points of the density.
Multimodality of the density must therefore be distinguished from multimodality resolved by the onset response.
The winding number of the positive-mass limiting hodograph provides a global existence criterion: more than one net clockwise turn about the origin guarantees a candidate for every coupling phase, including purely odd repulsion, whereas local folds can create candidate pairs without changing the winding.
Nonsmooth, compactly supported, and oscillatory densities show, finally, that support edges and cusps of the density are the places where the onset is most sensitive to its shape.

The analysis is stationary.
The linear stability of incoherence follows exactly from the same kernel, and the stability of the weak branch follows under explicit hypotheses of a simple critical mode and a spectral gap; whether a backward branch leads to hysteresis or to nonstationary collective states, and how simultaneously critical modes compete, is left to dynamical analysis.
The dependence of the onset on inertia at a fixed frequency density, including the small- and large-mass asymptotics of the kernels, is left to a separate study.

The paper is organized as follows.
Section~\ref{sec:problem_statement} formulates the model and the stationary kinetic problem, Sec.~\ref{sec:perturbation_approach} derives the response kernels and their properties, and Sec.~\ref{sec:order_parameter} develops the onset theory: self-consistency, linear stability of incoherence, stability of the weak branch, and the spectral form of the coefficients.
Section~\ref{sec:width_dependence} derives the broad-distribution expansions and the width-induced reversal of the branch direction, and Sec.~\ref{sec:uni_multimodal_distributions} presents the hodograph geometry (center tests, the cusp-and-loop mechanism, the winding number, and the tangency rules) with benchmarks for unimodal, bimodal, oscillatory, one-sided, and compactly supported densities and the resolution of multimodal features at finite width.
Section~\ref{sec:conclusions} summarizes the results, and technical derivations are collected in the appendices.

\section{\label{sec:problem_statement}Model and stationary kinetic problem}

Consider an ensemble of $N$ globally coupled rotators with phases $\fun{\varphi_n}{t}$, $n = 1, 2, \ldots, N$, satisfying
\begin{gather}
  \label{eq:basic}
  \mu \ddot\varphi_n + \chi \dot\varphi_n = \omega_n + \frac{\varepsilon}{N} \sum_{n' = 1}^N\fun{\sin}{\varphi_{n'} - \varphi_n + \alpha} + \varsigma \zeta_n,
\end{gather} 
where $\mu \geq 0$ is the moment of inertia of the rotator (often called mass), $\chi > 0$ is the rotational viscous friction coefficient, $\omega_n$ is the torque acting on the $n$th rotator (often called its natural frequency), $\varepsilon > 0$ is the global coupling strength, $\alpha$ is the phase lag, $\varsigma \neq 0$ is the noise amplitude, and $\fun{\zeta_n}{t}$ are independent Gaussian white noises normalized by $\left\langle \fun{\zeta_n}{t}\right\rangle = 0$ and $\left\langle \fun{\zeta_n}{t}\fun{\zeta_{n'}}{t'}\right\rangle = 2\deltaup_{n n'} \fun{\deltaup}{t - t'}$, with $\deltaup_{n n'}$ the Kronecker delta and $\fun{\deltaup}{t - t'}$ the Dirac delta function.
Equation~\eqref{eq:basic} combines the phase lag of the Sakaguchi--Kuramoto model\cite{sakaguchi_soluble_1986} with the inertia of the second-order Kuramoto model\cite{tanaka_first_1997,tanaka_self-synchronization_1997} and with noise;\cite{sakaguchi_cooperative_1988,acebron_synchronization_2000} with all these ingredients present, it was studied in Refs.~\onlinecite{komarov_synchronization_2014,munyaev_analytical_2020}.
By choosing the time unit and a common multiplier in Eq.~\eqref{eq:basic}, one can eliminate two of the four parameters $\mu$, $\chi$, $\varepsilon$, and $\varsigma$; we eliminate $\chi$ and $\varsigma$ by the substitution
\begin{gather*}
  \tilde t = \frac{\varsigma^2}{\chi^2} t, \quad \tilde \mu = \frac{\varsigma^2}{\chi^3} \mu, \quad \tilde\omega_n = \frac{\chi}{\varsigma^2} \omega_n, \quad \tilde\varepsilon = \frac{\chi}{\varsigma^2} \varepsilon,\\
  \tilde\chi = 1, \quad \tilde\varsigma = 1, \quad \fun{\tilde\zeta_n}{\tilde t} = \frac{\chi}{\varsigma} \fun{\zeta_n}{t}\point
\end{gather*}
Below we thus set $\chi = \varsigma = 1$ without loss of generality and omit the tildes.
We consider the thermodynamic limit $N \to \infty$ with the natural frequencies $\omega_n$ distributed with the density $\fun{g}{\omega}$, $\int_{-\infty}^{\infty} \fun{g}{\omega}\D{\omega} = 1$.
Equation~\eqref{eq:basic} can be recast into
\begin{gather}
  \label{eq:basic_mean_field}
  \mu \ddot\varphi_n + \dot\varphi_n = \omega_n + \varepsilon \fun{\Im}{R\E^{-\I \left(\varphi_n - \alpha\right)}} + \zeta_n,
\end{gather}
where $\fun{R}{t} = N^{-1}\sum_{n' = 1}^N \E^{\I\fun{\varphi_{n'}}{t}}$ is the mean field.\cite{sakaguchi_soluble_1986,strogatz_kuramoto_2000,pikovsky_dynamics_2015}

We seek partially synchronized stationary states with constant mean-field amplitude $r > 0$ and angular velocity (synchronization frequency) $\cOmega$: $\fun{R}{t} = r\E^{\I\left(\cOmega t + \psi\right)}$, where $\psi$ is a constant phase origin.
In the frame rotating synchronously with the mean field, with the offset phases $\theta_n = \varphi_n - \cOmega t - \psi$ and frequency detunings $\nu_n = \omega_n - \cOmega$, Eq.~\eqref{eq:basic_mean_field} takes the form
\begin{gather}
  \label{eq:basic_stationary}
  \mu\ddot\theta_n + \dot\theta_n = \nu_n - A \fun{\sin}{\theta_n - \alpha} + \zeta_n,
\end{gather}
where the constant $A = \varepsilon r$ characterizes the synchrony level.

For $\mu > 0$, the thermodynamic limit of Eq.~\eqref{eq:basic_stationary} is described by the steady-state Fokker--Planck (Kramers) equation\cite{risken_fokker-planck_1996,acebron_synchronization_2000,gupta_nonequilibrium_2014}
\begin{gather}
  \label{eq:fokker-planck}
  \frac{u}{\mu} \frac{\partial P}{\partial \theta} = \frac{\partial}{\partial u} \left\{\left[ \frac{u}{\mu} - \nu + A \fun{\sin}{\theta - \alpha} \right]P\right\} + \frac{\partial^2 P}{\partial u^2}
\end{gather}
for the stationary probability density $\cond{P}{\theta, u}{\nu}$ of the offset phase $\theta$ and angular momentum $u = \mu\dot\theta$ in the subgroup of rotators with detunings infinitesimally close to $\nu$, with $P$ periodic in $\theta$, $\cond{P}{\piup, u}{\nu} = \cond{P}{-\piup, u}{\nu}$, normalized to unity, $\int_{-\piup}^{\piup} \D{\theta} \int_{-\infty}^{\infty} \D{u} \cond{P}{\theta, u}{\nu} = 1$, and with zero probability flux at $u \to \pm\infty$, $\left[\nu - A \fun{\sin}{\theta - \alpha} - \lfrac{u}{\mu}\right]P - \lfrac{\partial P}{\partial u} \to 0$.
The self-consistency conditions $\Im Q = 0$, $r = \Re Q > 0$, and $A = \varepsilon r$ for the global order parameter (mean-field amplitude) $r$ and the synchronization frequency $\cOmega$ involve
\begin{gather}
  \label{eq:order_parameter}
  \fun{Q}{A,\cOmega} = \int_{-\infty}^{\infty} \fun{g}{\nu + \cOmega} \fun{\mathcal R}{\nu; A} \D{\nu},
\end{gather}
where
\begin{gather*}
  \fun{\mathcal R}{\nu; A} = \int_{-\piup}^{\piup} \D{\theta} \E^{\I\theta} \int_{-\infty}^{\infty} \D{u} \cond{P}{\theta, u}{\nu}
\end{gather*}
is the complex subgroup order parameter.

An asymptotic solution of Eq.~\eqref{eq:fokker-planck} is known for $\mu \to 0$.\cite{munyaev_analytical_2020}
Here we seek one as $A \to 0$.

\section{\label{sec:perturbation_approach}Response kernels}

\subsection{\label{subsec:general_equations}Perturbation expansion and recursion}

To find the asymptotic solution at $A \to 0$, we first perform the Fourier transform with respect to $u$,
\begin{gather*}
  \cond{p_\kappa}{\theta}{\nu} = \int_{-\infty}^{\infty} \E^{-\I\kappa u} \cond{P}{\theta, u}{\nu} \D{u},
\end{gather*}
where $\kappa$ is the Fourier variable and $\cond{p_\kappa}{\theta}{\nu}$ is the complex conjugate of the respective partial characteristic function.
The resulting equation for the Fourier transform is
\begin{gather*}
  \frac 1{\mu} \left(\kappa + \I \frac{\partial}{\partial\theta}\right) \frac{\partial p_\kappa}{\partial\kappa} + \kappa \left(\kappa + \I\nu\right) p_\kappa = \I A \kappa \fun{\sin}{\theta - \alpha} p_\kappa
\end{gather*}
with the normalization $\int_{-\piup}^{\piup} \cond{p_0}{\theta}{\nu} \D{\theta} = 1$.

At $A = 0$, the stationary free-rotator density is independent of $\theta$.
Setting $\lfrac{\partial p_\kappa}{\partial\theta} = 0$ therefore gives the Maxwellian angular-momentum distribution centered at $u = \mu\nu$,
\begin{gather*}
  \cond{p_\kappa}{\theta}{\nu} = \fun{f}{\kappa, \nu} \equiv \frac 1{2\piup} \fun{\exp}{-\mu\left[\frac{\kappa^2}2 + \I\nu\kappa\right]},\\
  \cond{P}{\theta, u}{\nu} = \frac 1{\left(2\piup\right)^{\lfrac{3}{2}} \sqrt{\mu}} \fun{\exp}{-\frac{\left(u - \mu\nu\right)^2}{2\mu}}\point
\end{gather*}
Writing $\cond{p_\kappa}{\theta}{\nu} = \fun{f}{\kappa, \nu} \fun{h}{\theta, \kappa, \nu}$ gives
\begin{gather}
  \label{eq:characteristic_function}
  \frac 1{\mu} \left(\kappa + \I \frac{\partial}{\partial\theta}\right) \frac{\partial h}{\partial\kappa} + \left(\nu - \I\kappa\right) \frac{\partial h}{\partial \theta} = \I A \kappa \fun{\sin}{\theta - \alpha} h 
\end{gather}
with the normalization $\int_{-\piup}^{\piup} \fun{h}{\theta, 0, \nu} \D{\theta} = 2\piup$.
The subgroup order parameter is expressed as
\begin{gather*}
  \fun{\mathcal R}{\nu} = \frac 1{2\piup}\int_{-\piup}^{\piup} \E^{\I\theta} \fun{h}{\theta, 0, \nu} \D{\theta}\point
\end{gather*}

For $A \to 0$, substituting $h = h_0 + A h_1 + A^2 h_2 + A^3 h_3 + \cdots$, with $h_0 = 1$, into Eq.~\eqref{eq:characteristic_function} gives the equation for the perturbation $h_j$, $j \geq 1$:
\begin{gather}
  \label{eq:perturbations}
  \frac 1{\mu} \left(\kappa + \I \frac{\partial}{\partial\theta}\right) \frac{\partial h_j}{\partial\kappa} + \left(\nu - \I\kappa\right) \frac{\partial h_j}{\partial \theta} = \I \kappa \fun{\sin}{\theta - \alpha} h_{j - 1}\point 
\end{gather}
By Eq.~\eqref{eq:perturbations}, the $j$th-order perturbation contains only harmonics of $\theta$ of order $\abs{l} \leq j$ with $j - l$ even,
\begin{gather*}
  \fun{h_j}{\theta, \kappa, \nu} = \sum_{\substack{l = -j\\j-l \text{ even}}}^j \fun{b_{j,l}}{\kappa, \nu} \E^{\I l\left(\theta - \alpha\right)},
\end{gather*}
where $\fun{b_{j,l}}{\kappa, \nu}$ is the amplitude of the $l$th harmonic in the $j$th-order perturbation.
Therefore,
\begin{gather}
  \label{eq:subgroup_order_parameter_asymptotics}
  \fun{\mathcal R}{\nu} = \E^{\I\alpha} \left[\fun{\K{1}}{\nu} A + \fun{\K{3}}{\nu} A^3 + \cdots\right],
\end{gather}
where $\fun{\K{j}}{\nu} \equiv \fun{b_{j,-1}}{0, \nu}$.
The resulting equation for $\fun{b_{j,l}}{\kappa, \nu}$ is
\begin{gather}
  \label{eq:amplitudes}
  \frac{\kappa - l}{\mu} \frac{\partial b_{j, l}}{\partial \kappa} + l\left(\kappa + \I\nu\right) b_{j, l} = \frac{\kappa}2 \left(b_{j - 1, l - 1} - b_{j - 1, l + 1}\right)
\end{gather}
with $b_{0, 0} = 1$ and $b_{j, l} = 0$ for $\abs{l} > j$.
For $l \neq 0$, Eq.~\eqref{eq:amplitudes} has a singular point at $\kappa = l$.
The $\mathrm{L}^1$-regularity of the probability-density perturbations requires $\fun{b_{j, l}}{l, \nu}$ to remain finite and continuous at $\kappa = l$, which supplies the boundary condition for Eq.~\eqref{eq:amplitudes} if $l \neq 0$.
If $l = 0$ and $j > 0$, then there are no singular points, and the boundary condition $\fun{b_{j, 0}}{0, \nu} = 0$ follows from the normalization.

\begin{figure}
\includegraphics[width=\columnwidth]{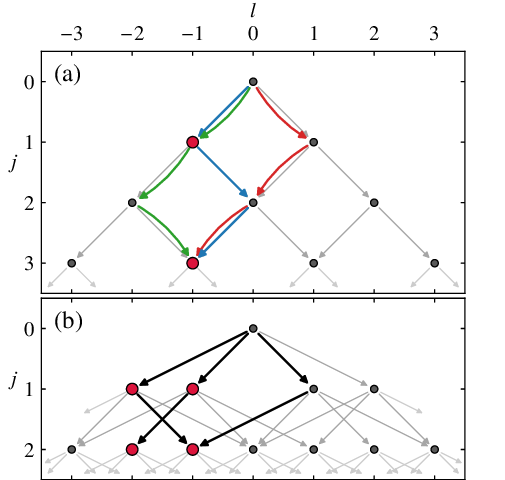}
\caption{%
  Schematic representation of the recursion for the perturbation amplitudes $\fun{b_{j,l}}{\kappa,\nu}$ in the $\left(j, l\right)$ plane.
  Arrows indicate the elementary recursion steps, in which the order $j$ increases by one; short fading arrows show that the scheme continues indefinitely beyond the displayed region.
  (a)~First-harmonic coupling, Eq.~\eqref{eq:recursive_integral}: each step changes $l$ by $\pm 1$.
  The red, blue, and green routes from $\left(0, 0\right)$ to $\left(3, -1\right)$ correspond, respectively, to the three triple integrals in Eq.~\eqref{appeq:third_order_triple_integral}.
  The emphasized points $\left(1, -1\right)$ and $\left(3, -1\right)$ mark the amplitudes that determine the position and type of the transition to synchrony.
  (b)~Coupling with second-harmonic terms: steps changing $l$ by $\pm 1$ and
  $\pm 2$ are allowed.
  The emphasized points mark the informative amplitudes $\fun{b_{1,-1}}{0,\nu}$, $\fun{b_{2,-1}}{0,\nu}$ (first order parameter) and $\fun{b_{1,-2}}{0,\nu}$, $\fun{b_{2,-2}}{0,\nu}$ (second order parameter); thick arrows show all routes leading to them from $\left(0, 0\right)$.%
}
\label{fig:recursion_schematic}
\end{figure}

Variation of parameters in Eq.~\eqref{eq:amplitudes} gives the amplitude recursion illustrated in Fig.~\ref{fig:recursion_schematic}(a),
\begin{multline}
  \label{eq:recursive_integral}
  \fun{b_{j, l}}{\kappa, \nu} = \frac{\mu}{2} \int_0^{\kappa - l} \E^{l\mu \left(\tau - \kappa + l\right)} \left(1 + \frac{l}{\tau}\right) \left(\frac{\tau}{\kappa - l}\right)^{l\mu\left(l +\I\nu\right)} \\
    {}\times \left[\fun{b_{j - 1, l - 1}}{\tau + l, \nu} - \fun{b_{j - 1, l + 1}}{\tau + l, \nu}\right] \D{\tau}\point
\end{multline}
Here the principal branch of the power $\lfrac[\lbrack][\rbrack]{\tau}{\left(\kappa - l\right)}^{l\mu\left(l +\I\nu\right)}$ is assumed.
For numerical work, it is convenient to scale the integration interval to $(0, 1)$ by setting $\tau = (\kappa - l)s$.

Thus, synchronization onset and the leading nonlinear behavior of the emerging branches can be studied using only the linear and cubic response kernels $\fun{\K{1}}{\nu}$ and $\fun{\K{3}}{\nu}$.
After convolution with the frequency distribution, the linear response determines the candidate onset couplings and synchronization frequencies, while the cubic response determines the forward or backward direction of a nondegenerate weakly synchronized branch.

Models with second- or higher-harmonic coupling\cite{crawford_synchronization_1999,chiba_center_2011,komarov_multiplicity_2013,komarov_kuramoto_2014} can also be treated by extending Eq.~\eqref{eq:basic} and applying the recursion.
If all coupling harmonics are assigned a common small parameter $A$, the presence of the $m$th harmonic permits recursion steps $l \mapsto l \pm m$.
For coupling containing the fundamental and second harmonics, the informative amplitudes are $\fun{b_{1,-1}}{0,\nu}$ and $\fun{b_{2,-1}}{0,\nu}$ for the first order parameter, and $\fun{b_{1,-2}}{0,\nu}$ and $\fun{b_{2,-2}}{0,\nu}$ for the second, as illustrated in Fig.~\ref{fig:recursion_schematic}(b).
If the harmonic amplitudes are independent self-consistent quantities, a multivariate perturbation expansion in these amplitudes is required.

\subsection{\label{subsec:linear_kernel}Linear kernel}

For $\fun{\K{1}}{\nu}$, the integral~\eqref{eq:recursive_integral} reduces to the incomplete gamma function\cite{dlmf} (Appendix~\ref{appsec:representations_of_the_first-order_perturbation}), but it is more convenient to work with the Fourier transform
\begin{gather*}
  \fun{\Kf{j}}{\xi} = \frac 1{2\piup} \int_{-\infty}^{\infty} \E^{-\I \nu\xi} \fun{\K{j}}{\nu} \D{\nu}\point
\end{gather*}
Fourier transformation of Eq.~\eqref{eq:recursive_integral} with respect to $\nu$ reduces the integral to a trivial convolution with the Dirac delta function and gives the closed-form expression
\begin{gather}
  \label{eq:first_order_main_fourier}
  \fun{\Kf{1}}{\xi} = \frac{\fun{\Hv}{\xi}}2 \E^{\mu\left(1 - \E^{-\lfrac{\xi}{\mu}}\right) - \xi} \left(1 - \E^{-\lfrac{\xi}{\mu}}\right),
\end{gather}
where $\fun{\Hv}{\xi}$ is the Heaviside step function.

The spectral variable $\xi$ has a direct physical meaning as a time lag.
For $A = 0$ and $\mu > 0$, the stationary angular momentum is an Ornstein--Uhlenbeck process\cite{risken_fokker-planck_1996} with mean $\mu\nu$, variance $\mu$, and correlation time $\mu$.
In the frame rotating with the free mean angular velocity, the stationary process $\E^{\I\left[\fun{\theta}{t} - \nu t\right]}$ has the real, even autocorrelation
\begin{gather}
  \label{eq:free_rotator_correlation}
  \fun{\mathcal C_\mu}{t} = \E^{\mu\left(1 - \E^{-\lfrac{\abs{t}}{\mu}}\right) - \abs{t}}\point
\end{gather}
Its inertia-free limit is $\fun{\mathcal C_0}{t} = \E^{-\abs{t}}$.
Equation~\eqref{eq:first_order_main_fourier} therefore becomes
\begin{gather*}
  \fun{\Kf{1}}{\xi} = -\frac{\fun{\Hv}{\xi}}{2}\frac{\D{}}{\D{\xi}}\fun{\mathcal C_\mu}{\xi}\point
\end{gather*}
This expression also follows from the Kubo formula\cite{risken_fokker-planck_1996} for the response to the torque $-A\fun{\sin}{\theta - \alpha}$ (Appendix~\ref{appsec:kubo_derivation}).
Its one-sidedness expresses causality, while its exponential decay makes $\fun{\K{1}}{\nu}$ analytic for $\Im\nu > -1$.
For $\mu > 0$, the vanishing response at zero lag reflects the absence of an instantaneous phase response to a torque impulse.
Integration by parts gives
\begin{gather}
  \label{eq:linear_kernel_coherence}
  \fun{\K{1}}{\nu} = \frac{1}{2} + \frac{\I\nu}{2}\int_0^{\infty}\E^{\I\nu t}\fun{\mathcal C_\mu}{t}\D{t}\point
\end{gather}
For real $\nu$, this yields $\Im\fun{\K{1}}{\nu} = \left(\lfrac{\nu}{4}\right)\int_{-\infty}^{\infty}\E^{\I\nu t}\fun{\mathcal C_\mu}{t}\D{t}$.
The integral is the spectral density of the stationary process and is nonnegative by the Wiener--Khinchin theorem.\cite{risken_fokker-planck_1996}
Hence, $\Im\fun{\K{1}}{\nu} \geq 0$ for $\nu > 0$ and $\Im\fun{\K{1}}{\nu} \leq 0$ for $\nu < 0$ at every $\mu \geq 0$.
Its real zeros are isolated because it is real analytic and $\Im\fun{\K{1}'}{0} = \left(\lfrac{1}{2}\right)\int_0^{\infty}\fun{\mathcal C_\mu}{t}\D{t} > 0$.

\subsection{\label{subsec:cubic_kernel}Cubic kernel}

For the third-order perturbation $\fun{\K{3}}{\nu}$, successive application of Eq.~\eqref{eq:recursive_integral} gives a sum of three triple integrals, corresponding to the red, blue, and green routes in Fig.~\ref{fig:recursion_schematic}(a).
Direct Fourier transformation with respect to the common detuning $\nu$ eliminates one integration, but the resulting delta-function constraints involve products or ratios of integration variables and leave cumbersome integration regions.

To simplify these constraints, we note that the detuning enters the $j$th recursion step~\eqref{eq:recursive_integral} only through the factor $\lfrac[\lbrack][\rbrack]{\tau}{\left(\kappa - l\right)}^{\I l\mu\nu}$, a power of the integration variable of that step alone.
We therefore introduce an independent \emph{phantom frequency} $\nu_j$ at each step of the recursion.
The factorized dependence on the phantom frequencies allows their Fourier transforms to fix the rescaled integration variables at nonzero-harmonic steps.
A zero-harmonic step instead gives a delta function in its Fourier variable and leaves an elementary integral, so the triple transform is still obtained in closed form.
When the phantom frequencies are set equal to $\nu$, only the sum of their Fourier variables is conjugate to the common detuning, and the spectrum $\fun{\Kf{3}}{\xi}$ is recovered by integrating the explicit transform over the auxiliary Fourier variables whose sum is $\xi$.
Appendix~\ref{appsec:representations_of_the_third-order_perturbation} derives the resulting single and double convolution integrals.
Although the expressions are lengthy, their integrands are real and nonoscillatory, making this representation more convenient for numerical quadrature than the original detuning-dependent triple integrals.
The same phantom-frequency construction applies to the higher-harmonic routes in Fig.~\ref{fig:recursion_schematic}(b).

\subsection{\label{subsec:properties_of_the_kernels}Properties of the kernels}

For the first-harmonic coupling considered here and all $\mu \geq 0$,
\begin{gather*}
  \fun{\K{1}}{0} = \int_0^{\infty} \fun{\Kf{1}}{\xi} \D{\xi} = \frac 12, \\
  \fun{\K{3}}{0} = \int_{-\infty}^{\infty} \fun{\Kf{3}}{\xi} \D{\xi} = -\frac 1{16}\point
\end{gather*}
These values are the Taylor coefficients of $\fun{\mathcal R}{0; A} = \lfrac{\E^{\I\alpha}\fun{\BesselI_1}{A}}{\fun{\BesselI_0}{A}}$, which follows from the exact stationary solution of the Fokker--Planck equation at $\nu = 0$ for $\mu > 0$,\cite{acebron_synchronization_2000,acebron_kuramoto_2005,gupta_kuramoto_2014}
\begin{gather*}
  \cond{P}{\theta, u}{0} = \frac{\fun{\exp}{-\lfrac{u^2}{2\mu} + A\fun{\cos}{\theta - \alpha}}}{\left(2\piup\right)^{\lfrac{3}{2}}\sqrt{\mu}\, \fun{\BesselI_0}{A}},
\end{gather*}
where $\BesselI_y$ denotes the modified Bessel function of the first kind.\cite{dlmf}
For $\mu = 0$, the same angular stationary density follows directly from the inertia-free Fokker--Planck equation, so that $\fun{\mathcal R}{0; A}$ is independent of the mass; the small-mass expansion\cite{munyaev_analytical_2020} recovers the same expression.

At $\mu = 0$, the kernels reduce to the known expressions\cite{munyaev_analytical_2020}
\begin{gather}
  \label{eq:linear_massless_kernel}
  \fun{\K{1}}{\nu} = \frac{1}{2\left(1 - \I\nu\right)}, \\
  \label{eq:cubic_massless_kernel}
  \fun{\K{3}}{\nu} = -\frac{1}{8\left(1 - \I\nu\right)^2\left(2 - \I\nu\right)};
\end{gather}
and their spectra are
\begin{gather}
  \label{eq:linear_massless_spectrum}
  \fun{\Kf{1}}{\xi} = \frac{\fun{\Hv}{\xi}\E^{-\xi}}2, \\
  \label{eq:cubic_massless_spectrum}
  \fun{\Kf{3}}{\xi} = \frac{\fun{\Hv}{\xi}}8\left[\left(1 - \xi\right)\E^{-\xi} - \E^{-2\xi}\right]\point
\end{gather}

For fixed $\mu > 0$, the limiting phase of $\fun{\K{1}}{\nu}$ at $\nu \to +\infty$ and the side from which it is approached follow from the one-sided expansion of Eq.~\eqref{eq:first_order_main_fourier}:
\begin{multline}
  \label{eq:linear_spectrum_origin_expansion}
  \fun{\Kf{1}}{\xi} = \frac{\xi}{2\mu} - \frac{\xi^2}{4\mu^2} + \frac{\left(1 - 3\mu\right)\xi^3}{12\mu^3} - \frac{\left(1 - 10\mu\right)\xi^4}{48\mu^4} \\
  {} + \frac{\left(1 - 25\mu + 15\mu^2\right)\xi^5}{240\mu^5} + \cdots
\end{multline}
as $\xi \to 0+$, which, by endpoint integration by parts, gives
\begin{gather*}
  \fun{\K{1}}{\nu} = -\frac{1}{2\mu\nu^2} + \frac{\I}{2\mu^2\nu^3} + \fun{\bigO}{\nu^{-4}}
\end{gather*}
as $\nu \to +\infty$.
Thus, the linear kernel approaches the negative real axis from the upper half-plane, and its principal phase satisfies $\arg\fun{\K{1}}{\nu} = \piup - \lfrac{1}{\mu\nu} + \fun{\bigO}{\nu^{-3}}$.
For $\mu = 0$, one has Eq.~\eqref{eq:linear_massless_kernel}, whose phase increases from $0$ to $\lfrac{\piup}{2}$ as $\nu$ runs from $0$ to $+\infty$ along the real axis.

A similar endpoint argument applies to the cubic kernel.
The derivative jumps listed in Appendix~\ref{appsec:broad_distribution_C3} give, for every fixed $\mu > 0$,
\begin{gather*}
  \fun{\K{3}}{\nu} = -\frac{5}{16\mu^3\nu^6} + \frac{15\I}{32\mu^4\nu^7} + \fun{\bigO}{\nu^{-8}}
\end{gather*}
as $\nu \to +\infty$.
Consequently, the cubic kernel approaches the negative real axis from the upper half-plane, and its principal phase satisfies $\arg\fun{\K{3}}{\nu} = \piup - \lfrac{3}{2\mu\nu} + \fun{\bigO}{\nu^{-3}}$.
For $\mu = 0$, the phase of the cubic kernel in Eq.~\eqref{eq:cubic_massless_kernel} increases continuously from $-\piup$ to $\lfrac{\piup}{2}$ as $\nu$ runs from $0$ to $+\infty$ along the real axis.
Higher-order terms of these fixed-mass large-detuning expansions are given in Appendices~\ref{appsec:representations_of_the_first-order_perturbation} and \ref{appsec:broad_distribution_C3}.

For $\mu > 0$, numerical evaluation indicates that neither $\fun{\K{1}}{\nu}$ nor $\fun{\K{3}}{\nu}$ has zeros on the real detuning axis and that their continuously unwrapped phases increase monotonically with $\nu$.
The phase monotonicity implies that $\Re\fun{\K{1}}{\nu}$ changes sign exactly once on the positive detuning axis.

\begin{figure}
\includegraphics[width=\columnwidth]{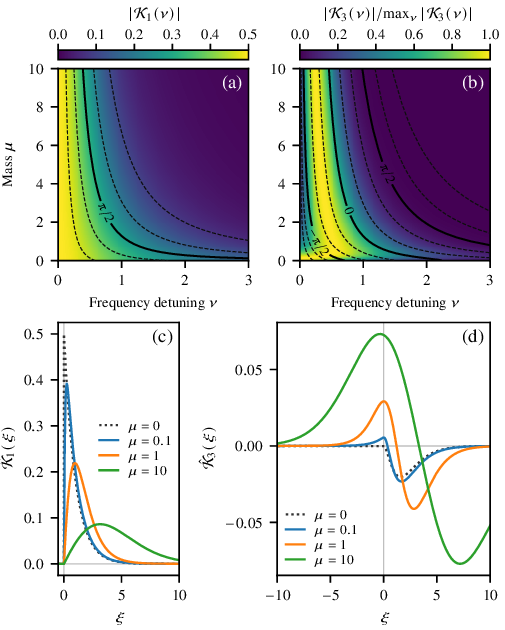}
\caption{%
  Linear and cubic response kernels and their Fourier spectra.
  (a)~Magnitude $\abs{\fun{\K{1}}{\nu}}$ of the linear response kernel as a function of the detuning $\nu$ and mass $\mu$.
  (b)~Normalized magnitude $\lfrac{\abs{\fun{\K{3}}{\nu}}}{\max_{\nu}\abs{\fun{\K{3}}{\nu}}}$ of the cubic response kernel.
  In~(a) and~(b), the contours show the kernel phases at intervals of $\lfrac{\piup}{6}$.
  The contours corresponding to phases divisible by $\lfrac{\piup}{2}$ are solid and labeled, while the intermediate contours are dashed.
  (c)~Fourier spectrum $\fun{\Kf{1}}{\xi}$ of the linear response kernel.
  (d)~Fourier spectrum $\fun{\Kf{3}}{\xi}$ of the cubic response kernel.
  The dotted curves in~(c) and~(d) correspond to the inertia-free limit $\mu=0$, while the solid curves correspond to $\mu=0.1$, $1$, and $10$.%
}
  \label{fig:b_amplitudes}
\end{figure}

The kernels are Hermitian-symmetric, $\fun{\K{j}}{-\nu} = \fun{\K{j}^{*}}{\nu}$, and their spectra $\fun{\Kf{1}}{\xi}$ and $\fun{\Kf{3}}{\xi}$ are real.
Figure~\ref{fig:b_amplitudes} illustrates their behavior.

\section{\label{sec:order_parameter}Onset of synchronization: candidates, criticality, stability}

\subsection{\label{subsec:self_consistency}Self-consistency near onset}

According to Eqs.~\eqref{eq:order_parameter} and \eqref{eq:subgroup_order_parameter_asymptotics}, one has $\lfrac{1}{\varepsilon} = \E^{\I\alpha} \left[\fun{C_1}{\cOmega} + A^2 \fun{C_3}{\cOmega} + \fun{\bigO}{A^4}\right]$, where 
\begin{gather}
  \label{eq:Cj_original}
  \fun{C_j}{\cOmega} = \int_{-\infty}^{\infty} \fun{g}{\nu + \cOmega} \fun{\K{j}}{\nu} \D{\nu},
\end{gather}
and the synchronization frequency $\cOmega$ satisfies the equation $\fun{\Im}{\E^{\I\alpha}\left[\fun{C_1}{\cOmega} + A^2\fun{C_3}{\cOmega}\right]} = \fun{\bigO}{A^4}$.
Therefore, the limiting coupling is $\varepsilon_{\on} = \lim_{r \to 0} \varepsilon = \lfrac{\E^{-\I\alpha}}{\fun{C_1}{\cOmega_{\on}}}$, with limiting synchronization frequencies $\cOmega_{\on} = \lim_{r \to 0} \cOmega$ determined by
\begin{gather}
  \label{eq:phase_omega}
  \fun{\Im}{\E^{\I\alpha}\fun{C_1}{\cOmega_{\on}}} = 0, \quad \fun{\Re}{\E^{\I\alpha}\fun{C_1}{\cOmega_{\on}}} > 0\point
\end{gather}
Each admissible root defines a \emph{candidate} bifurcation coupling.
A candidate is called \emph{transverse} if $\fun{\Im}{\E^{\I\alpha}\fun{C_1'}{\cOmega_{\on}}} \neq 0$, that is, if it is a simple root of the phase condition~\eqref{eq:phase_omega}.
When $\cOmega_{\on}\neq0$, a genuine simple instability is an Andronov--Hopf bifurcation in the laboratory (nonrotating) frame.
In the frame rotating with the critical frequency, or after quotienting by the global $S^1$ phase-shift symmetry, the corresponding bifurcation of relative equilibria has a pitchfork-like square-root amplitude structure.

In the nondegenerate case, $\fun{\Im}{\fun{{C_1'}^{*}}{\cOmega_{\on}}\fun{C_3}{\cOmega_{\on}}} \neq 0$ and $\fun{\Im}{\E^{\I\alpha}\fun{C_1'}{\cOmega_{\on}}} \neq 0$, one gets
\begin{gather}
  \notag
  r = \sqrt{q_{\on}\left(\varepsilon - \varepsilon_{\on}\right)} + \fun{\smallo}{\left|\varepsilon - \varepsilon_{\on}\right|^{\lfrac{1}{2}}}, \\
  \notag
  \cOmega = \cOmega_{\on} - \frac{\fun{\Im}{\E^{\I\alpha}\fun{C_3}{\cOmega_{\on}}}}{\fun{\Im}{\fun{{C_1'}^{*}}{\cOmega_{\on}}\fun{C_3}{\cOmega_{\on}}}} \frac{\varepsilon - \varepsilon_{\on}}{\varepsilon_{\on}^2} + \fun{\smallo}{\abs{\varepsilon - \varepsilon_{\on}}}, \\
  \label{eq:q_on}
  q_{\on} = \frac{1}{\varepsilon_{\on}^4} \frac{\fun{\Im}{\E^{\I\alpha}\fun{C_1'}{\cOmega_{\on}}}}{\fun{\Im}{\fun{{C_1'}^{*}}{\cOmega_{\on}}\fun{C_3}{\cOmega_{\on}}}}
\end{gather}
at $\varepsilon \to \varepsilon_{\on}$, in the same form as for the noiseless model.\cite{sakaguchi_soluble_1986,omelchenko_bifurcations_2013}
The limit is from above, $\varepsilon \to \varepsilon_{\on} + 0$, if $q_{\on} > 0$, and from below, $\varepsilon \to \varepsilon_{\on} - 0$, if $q_{\on} < 0$.
Accordingly, we call the weakly synchronized branch (the \emph{weak branch}) \emph{forward} if $q_{\on} > 0$ and \emph{backward} if $q_{\on} < 0$.

If $\fun{\Im}{\fun{{C_1'}^{*}}{\cOmega_{\on}}\fun{C_3}{\cOmega_{\on}}} = 0$ and $\fun{\Im}{\E^{\I\alpha}\fun{C_1'}{\cOmega_{\on}}} \neq 0$, the cubic-order self-consistency equations become singular,\cite{omelchenko_bifurcations_2013} and higher-order terms, including $C_5$ and frequency-correction terms, must be retained.
Under additional genericity conditions, this may lead to quartic-root scaling $r \sim \abs{\varepsilon - \varepsilon_{\on}}^{\lfrac{1}{4}}$.
In previously studied parameter families,\cite{kostin_synchronization_2023} such points were reported to coincide with Bogdanov--Takens points on the basis of a separate dynamical analysis within the Ott--Antonsen ansatz,\cite{ott_low_2008} which is exact for Cauchy noise.\cite{tonjes_low-dimensional_2020}
The stationary self-consistency-based condition $\fun{\Im}{\fun{{C_1'}^{*}}{\cOmega_{\on}}\fun{C_3}{\cOmega_{\on}}} = 0$ by itself establishes only the degeneracy of the cubic amplitude coefficient.

If $\fun{\Im}{\E^{\I\alpha}\fun{C_1'}{\cOmega_{\on}}} = 0$ and $\fun{\Im}{\fun{{C_1'}^{*}}{\cOmega_{\on}}\fun{C_3}{\cOmega_{\on}}} \neq 0$, the phase condition~\eqref{eq:phase_omega} is not transverse in $\cOmega$, the coefficient $q_{\on}$ vanishes,\cite{omelchenko_bifurcations_2013} and the above square-root expansion is invalid.
When an additional control parameter is varied, this condition can coincide with a saddle-node of roots of the phase equation~\eqref{eq:phase_omega}, provided the corresponding second-derivative and parameter-transversality conditions hold.

Along a parameterized family of phase-condition roots, $\fun{C_1}{\cOmega_{\on}}$ may pass through zero; the candidate curve then leaves or enters the finite-coupling parameter plane through $\varepsilon_{\on} = \infty$.
In view of the positivity convention for $\varepsilon$, this is a passage through the origin of the complex plane of $\lfrac{\E^{-\I\alpha}}{\varepsilon}$, and the local expansion above is not uniform there; see Sec.~\ref{sec:uni_multimodal_distributions}.

\subsection{\label{subsec:incoherence_stability}Linear stability of incoherence}

The linear response also determines the stability of incoherence: physically, $\fun{C_1}{\cOmega}$ is the susceptibility of incoherence to a weak external field rotating at frequency $\cOmega$, and an eigenmode of incoherence is a response sustained by the mean field itself.
The zero-frequency susceptibility of the noiseless inertia-free model was studied previously.\cite{daido_susceptibility_2015}
Since the order parameter averages $\E^{\I\theta}$, its response is determined by the density harmonic $\E^{-\I\theta}$.
For a perturbation proportional to $\E^{-\I\theta}\E^{\lambda t}$, linearization of the time-dependent Fokker--Planck equation replaces $\nu$ by $\nu+\I\lambda$ in $\K{1}$.
With the subgroup normalizations fixed, the collective eigenvalues with $\Re\lambda>-1$ in the frame rotating with $\cOmega$ satisfy
\begin{gather}
  \label{eq:incoherent_dispersion}
  \varepsilon\E^{\I\alpha}\fun{C_1}{\cOmega-\I\lambda} = 1\point
\end{gather}
The harmonic $\E^{\I\theta}$ has the conjugate eigenvalue.
The Fourier representation~\eqref{eq:Cj_fourier} below defines $C_1$ analytically for $\Im\cOmega < 1$, without continuing $g$ to complex arguments.

Setting $\lambda=0$ gives exactly the candidate condition~\eqref{eq:phase_omega}.
Every candidate therefore corresponds to marginal stability in its critical rotating frame.
For the inertia-free noiseless model with an asymmetric frequency density, this coincidence of the onset frequency with the rotation velocity of the marginal perturbation of incoherence was noted previously.\cite{basnarkov_kuramoto_2008,chiba_proof_2015}
In the laboratory frame, the corresponding eigenvalue is $\I\cOmega_{\on}$, or $-\I\cOmega_{\on}$ for the conjugate density harmonic $\E^{\I\varphi}$.
Incoherence is stable at $\varepsilon=0$, and coupling affects only the first harmonics.
Hence, if the lowest positive candidate is transverse, it is the first loss of linear stability, independently of the emerging branch.
A nontransverse candidate is marginal but need not destabilize incoherence.

For a simple eigenvalue, differentiation at fixed $g$, $\alpha$, $\mu$, and rotating frequency $\cOmega=\cOmega_{\on}$ gives $\fun{\lambda'}{\varepsilon_{\on}}=-\lfrac{\I\E^{-\I\alpha}}{\varepsilon_{\on}^2\fun{C_1'}{\cOmega_{\on}}}$ and therefore
\begin{gather*}
  \left.\frac{\D{\Re\lambda}}{\D{\varepsilon}}\right|_{\varepsilon=\varepsilon_{\on}} = -\frac{\fun{\Im}{\E^{\I\alpha}\fun{C_1'}{\cOmega_{\on}}}}{\varepsilon_{\on}^2\abs{\fun{C_1'}{\cOmega_{\on}}}^2}\point
\end{gather*}
A positive derivative means a destabilizing crossing.
The same numerator enters Eq.~\eqref{eq:q_on}, so the sign of $q_{\on}$ is minus the product of the crossing sign and the sign of $\fun{\Im}{\fun{{C_1'}^{*}}{\cOmega_{\on}}\fun{C_3}{\cOmega_{\on}}}$.
This criterion has a geometric interpretation in terms of the curve traced by $\fun{C_1}{\cOmega}$ in the complex plane as $\cOmega$ runs along the real axis, which we call the \emph{hodograph} of the linear response.
As $\cOmega$ increases, the hodograph crosses the ray $\E^{-\I\alpha}\mathbb R_+$ clockwise at destabilizing crossings and counterclockwise at restabilizing crossings.
For an isolated loop reached while incoherence is stable, the outer intersection is destabilizing and the inner one restabilizing.
At an ordinary \emph{radial tangency}, where the hodograph is tangent to this ray, the numerator vanishes and generically changes sign along the candidate curve, reversing the eigenvalue crossing direction; with a nonzero cubic denominator, this is the $q_{\on}=0$ degeneracy discussed above.

These local rules are special cases of a global count.
The function $\fun{C_1}{\cOmega - \I\lambda}$ is analytic for $\Re\lambda > -1$, tends to zero as $\abs{\lambda} \to \infty$ in the closed half-plane $\Re\lambda \geq 0$, and reduces to $\fun{C_1}{\cOmega + y}$ on the imaginary axis $\lambda = \I y$.
The hodograph is therefore the Nyquist plot\cite{astrom_feedback_2008} of the dispersion relation~\eqref{eq:incoherent_dispersion}, and the encirclement count below is the counterpart of the Penrose criterion for the Vlasov equation,\cite{penrose_electrostatic_1960} previously applied to the noiseless inertia-free model\cite{dietert_stability_2016,fernandez_landau_2016} and to a related inertial Kuramoto model with phase noise.\cite{alexandrov_penrose_2024}
Away from marginal stability, when the hodograph does not pass through $\lfrac{\E^{-\I\alpha}}{\varepsilon}$, the argument principle gives the number of eigenvalues with $\Re\lambda > 0$ carried by the harmonic $\E^{-\I\theta}$, counted with multiplicity, as the net number of clockwise encirclements of this point by the hodograph traversed in the direction of increasing frequency.

\subsection{\label{subsec:weak_branch_stability}Stability of the weak branch}

The stability of the weak branch follows under explicit hypotheses.
Assume that the cubic denominator of Eq.~\eqref{eq:q_on} is nonzero and that (H1) the critical eigenvalue is simple in the first harmonic and crosses transversally, $\fun{\Im}{\E^{\I\alpha}\fun{C_1'}{\cOmega_{\on}}}\neq0$; (H2) no additional mode is critical, apart from the complex conjugate required for real perturbations; and (H3) the remaining spectrum is bounded away from the imaginary axis and a smooth center-manifold reduction applies.
In the frame rotating with $\cOmega_{\on}$, phase-shift symmetry gives the amplitude equation $\dot z=\fun{\lambda}{\varepsilon}z+c z\abs{z}^2+\cdots$.
Its rotating-wave solutions are the weakly synchronized stationary states calculated here.
Normalizing the complex amplitude so that $\abs{z}=r+\fun{\smallo}{r}$ gives $r^2=-\lfrac{\fun{\Re}{\lambda}}{\fun{\Re}{c}}+\cdots$.
Comparison with Eq.~\eqref{eq:q_on} therefore yields $\Re c=-\lfrac{\fun{\Re}{\fun{\lambda'}{\varepsilon_{\on}}}}{q_{\on}}$ at onset.

Within the center manifold, the branch is stable apart from the neutral global phase when $\Re c<0$, and unstable when $\Re c>0$.
Thus, a destabilizing crossing gives a stable forward and an unstable backward branch, whereas a restabilizing crossing gives an unstable forward and a stable backward branch.
Stability extends to the full kinetic equation when all noncritical modes are stable.
At a first destabilizing crossing, $q_{\on}>0$ therefore gives locally stable synchrony and a continuous, supercritical transition.
For $q_{\on}<0$, the weak branch is unstable, so stable stationary synchrony cannot emerge continuously from incoherence at this crossing.
Whether the transition is hysteretic or proceeds through nonstationary states may depend on $g$, $\alpha$, and $\mu$ and is not decided by the stationary theory.

The imaginary part of $\fun{\lambda'}{\varepsilon_{\on}}$ gives the frequency drift of the linear mode, not generally the slope of the synchronized branch.
In the above normalization, complex self-consistency gives $c=-\lfrac{\I\varepsilon_{\on}^2\fun{C_3}{\cOmega_{\on}}}{\fun{C_1'}{\cOmega_{\on}}}$ and $\fun{\Im}{\fun{\lambda'}{\varepsilon_{\on}}+q_{\on}c}$ reproduces the preceding $\cOmega$ correction.

For $\mu=0$, a centered Cauchy density of half-width at half-maximum (HWHM) $\gamma$ gives $\lambda=\lfrac{\varepsilon\E^{\I\alpha}}{2}-(1+\gamma)-\I\cOmega$ near onset.
At $\alpha=0$, this recovers $\varepsilon_{\on}=2(1+\gamma)$.\cite{strogatz_stability_1991}
For continuous $g$ in this inertia-free case, the first-harmonic continuous spectrum lies on $\Re\lambda=-1$, while isolated collective eigenvalues near the imaginary axis satisfy Eq.~\eqref{eq:incoherent_dispersion}.\cite{strogatz_stability_1991}
For $\mu>0$ and $\alpha=0$, substitution of the pole series~\eqref{eq:first_order_series_poles} of Appendix~\ref{appsec:representations_of_the_first-order_perturbation} into Eq.~\eqref{eq:incoherent_dispersion} in the laboratory frame gives the complex conjugate of the dispersion relation in Eq.~(24) of Ref.~\onlinecite{acebron_synchronization_2000}, with unit noise intensity.
The first-harmonic continuous spectrum, when present, lies on the lines $\Re\lambda=-1-\lfrac{n}{\mu}$ for $n=0,1,\ldots$.\cite{acebron_synchronization_2000}
Assumption (H3) is retained here; its spectral-gap requirement must be checked for the chosen $g$, $\alpha$, and $\mu$, for example numerically from the linearized kinetic equation.

The simple-mode assumption is essential: when two independent modes become critical at the same coupling, condition (H2) fails and a single amplitude equation is insufficient.\cite{crawford_amplitude_1994}
For a sufficiently separated symmetric bimodal distribution centered at $\omega = 0$, the first loss of stability may involve two simultaneously critical modes with frequencies $\pm\cOmega_{\on}$.
The rotating-wave branches associated with the individual modes can be unstable even when they are forward.\cite{crawford_amplitude_1994,acebron_synchronization_2000}
Breaking the symmetry separates the two thresholds and can make the branch associated with the first critical mode stable near onset.\cite{kostin_synchronization_2023}

\subsection{\label{subsec:spectral_form}Spectral form, symmetric distributions, universal bounds}

The Fourier convolution theorem expresses $\fun{C_j}{\cOmega}$ through the characteristic function $g_{\xi} = \int_{-\infty}^{\infty} \E^{\I\xi\omega}\fun{g}{\omega}\D{\omega}$ of $\fun{g}{\omega}$,
\begin{gather}
  \label{eq:Cj_fourier}
  \fun{C_j}{\cOmega} = \int_{-\infty}^{\infty} \E^{-\I\cOmega\xi} \fun{\Kf{j}}{\xi} g_{\xi} \D{\xi}\point
\end{gather}
The spectral formula~\eqref{eq:Cj_fourier} is more convenient than the definition~\eqref{eq:Cj_original} for narrow and broad frequency distributions.
For the noiseless inertia-free model, it underlies earlier stability analyses.\cite{dietert_stability_2016,fernandez_landau_2016}

For symmetric distributions, $\fun{g}{\omega} = \fun{g}{-\omega}$, the characteristic function is real and even, $g_{\xi} = g_{-\xi} = g_{\xi}^{*}$, and the functions $\fun{C_j}{\cOmega}$ are Hermitian-symmetric with real $\fun{C_j}{0}$.
For purely odd coupling, $\sin\alpha = 0$, the center frequency $\cOmega = 0$ then solves the phase equation and defines a finite admissible candidate if $\fun{C_1}{0}\cos\alpha > 0$, with the bifurcation coupling
\begin{gather}
  \label{eq:eps_on_symmetric}
  \varepsilon_{\on} = \frac{1}{\abs{\fun{C_1}{0}}} = \frac{2}{\abs{\int_{0}^{\infty} \E^{\mu\left(1 - \E^{-\lfrac{\xi}{\mu}}\right) - \xi} \left(1 - \E^{-\lfrac{\xi}{\mu}}\right) g_{\xi} \D{\xi}}}
\end{gather}
and
\begin{multline*}
  q_{\on} = -\frac{\fun{C_1^4}{0}}{\fun{C_3}{0}} \sign \fun{C_1}{0} \\
  {}= -\frac{\sign \fun{C_1}{0}}{\varepsilon_{\on}^4\int_{0}^{\infty} \left[\fun{\Kf{3}}{\xi} + \fun{\Kf{3}}{-\xi}\right] g_{\xi} \D{\xi}}\point
\end{multline*}
The sign of $\fun{C_1}{0}$ determines whether the candidate corresponds to attractive ($\fun{C_1}{0} > 0$, $\cos\alpha = 1$) or repulsive ($\fun{C_1}{0} < 0$, $\cos\alpha = -1$) coupling, and the sign of $q_{\on}$ is opposite to that of $\fun{C_3}{0}$ for attractive and equal to it for repulsive coupling.
Note, however, that there may be other roots of Eq.~\eqref{eq:phase_omega} besides $\cOmega_{\on} = 0$, occurring by symmetry in pairs $\pm\cOmega_{\on}$ with a common candidate coupling, possibly below the value~\eqref{eq:eps_on_symmetric}.

Since the first-order spectrum $\fun{\Kf{1}}{\xi}$ vanishes for $\xi < 0$ and is positive for $\xi > 0$, $\abs{\fun{\K{1}}{\nu}}$ reaches its maximum of $\lfrac{1}{2}$ at $\nu = 0$ only---that is, $\abs{\fun{\K{1}}{\nu}} < \lfrac{1}{2}$ for any $\nu \neq 0$---and every finite stationary candidate satisfies $\varepsilon_{\on} \geq 2$ for any frequency distribution, $\alpha$, and $\mu \geq 0$.
The equality $\varepsilon_{\on} = 2$ is achieved only for a Dirac delta distribution at $\alpha = 0$, at any mass, in agreement with the known inertia independence of the critical coupling for identical frequencies;\cite{acebron_synchronization_2000} in this case $q_{\on} = 1$ is also independent of the mass.

In the inertia-free case, Eq.~\eqref{eq:linear_massless_kernel} gives $\Re \fun{\K{1}}{\nu} > 0$ and hence $\Re\fun{C_1}{\cOmega} > 0$ for any frequency distribution, so any finite admissible candidate requires attractive coupling, $\cos\alpha > 0$; no finite candidates are possible for repulsive ($\cos\alpha < 0$) or purely reactive (neutral) coupling ($\cos\alpha = 0$).
In the inertial case, $\Re\fun{C_1}{\cOmega}$ can be nonpositive, so weakly synchronized states may exist also for $-1 < \cos\alpha \leq 0$; as we establish in Sec.~\ref{sec:uni_multimodal_distributions}, for $\cos\alpha = -1$ there are no onset candidates for symmetric monotone distributions, while they and the corresponding weakly synchronized states can occur for sufficiently resolved multimodal distributions.

\section{\label{sec:width_dependence}Broad frequency distributions}

\subsection{\label{subsec:broad_expansions}Broad-distribution expansions of the response coefficients}

To study broad frequency distributions, consider the scaled family
\begin{gather}
  \label{eq:scaled_family}
  \fun{g^{\left(\gamma,\omega_0\right)}}{\omega} = \frac{1}{\gamma}\fun{G}{\frac{\omega - \omega_0}{\gamma}},
\end{gather}
where $\gamma>0$ is a scale parameter, $\omega_0$ is a location parameter, and $\fun{G}{x}$ is a normalized probability density, $\fun{G}{x} \geq 0$, $\int_{-\infty}^{\infty}\fun{G}{x}\D{x}=1$.
Then, the corresponding characteristic function is $g_{\xi}^{\left(\gamma,\omega_0\right)} = \E^{\I\omega_0\xi} G_{\gamma\xi}$, where $G_{\cXi} = \int_{-\infty}^{\infty} \E^{\I\cXi x}\fun{G}{x}\D{x}$.
At $\gamma \to \infty$, the main contribution to the integral~\eqref{eq:Cj_fourier} comes from the vicinity of $\xi = 0$, and, as in Laplace's method,\cite{dlmf} an asymptotic expansion of $\fun{C_j}{\cOmega}$ follows from the one-sided Taylor expansions of $\fun{\Kf{j}}{\xi}$ at $\xi = 0$; since the functions $\fun{\Kf{j}}{\xi}$ have discontinuous derivatives at $\xi = 0$ starting from some order (at $\mu = 0$, $\fun{\Kf{1}}{\xi}$ is discontinuous itself), the positive and negative half-lines must be expanded separately.

For $\mu = 0$, the linear spectrum is discontinuous at $\xi = 0$:
\begin{gather*}
  \lim_{\xi \to 0-} \fun{\Kf{1}}{\xi} = 0, \qquad \lim_{\xi \to 0+} \fun{\Kf{1}}{\xi} = \frac 12, \\
  \frac{1}{2\piup}\pvint_{-\infty}^{\infty} \fun{\K{1}}{\nu}\D{\nu} = \frac 14,
\end{gather*}
where $\pvint$ stands for the principal value integral.
The cubic spectrum is continuous at the origin and satisfies
\begin{gather*}
  \fun{\Kf{3}}{0} = \frac{1}{2\piup}\int_{-\infty}^{\infty} \fun{\K{3}}{\nu}\D{\nu} = \fun{p_0}{0} = 0\point
\end{gather*}
For $\mu > 0$,
\begin{gather}
  \label{eq:linear_response_area}
  \fun{\Kf{1}}{0} = \frac{1}{2\piup}\int_{-\infty}^{\infty} \fun{\K{1}}{\nu}\D{\nu} = 0, \\
  \label{eq:cubic_response_area}
  \fun{\Kf{3}}{0} = \frac{1}{2\piup}\int_{-\infty}^{\infty} \fun{\K{3}}{\nu}\D{\nu} = \fun{p_0}{\mu} > 0,
\end{gather}
where (see Appendix~\ref{appsec:broad_distribution_C3} for derivation)
\begin{gather*}
  \fun{p_0}{\mu} = \frac18 \int_0^1 \left(1-y\right)^{2\mu}\E^{2\mu y} \frac{\E^{\mu y^2}-1}y \D{y}\point
\end{gather*}
Equation~\eqref{eq:linear_response_area} implies cancellation of the leading contribution from a locally constant frequency density to the convolution $\fun{C_1}{\cOmega}$.
The cancellation has the same origin as in the Vlasov equation: with inertia, the mean-field torque acts on the angular momentum, so that the linear density response is generated by the momentum derivative of the unperturbed distribution (Appendix~\ref{appsec:kubo_derivation}), and a frequency band over which the density is constant contributes nothing at leading order; without inertia, the torque shifts the phase velocity directly.
The positivity of $\fun{\Kf{3}}{0}$, Eq.~\eqref{eq:cubic_response_area}, is the key ingredient in the transition-type reversal with growing $\gamma$ for purely odd attractive coupling; see Sec.~\ref{subsec:width_reversal}.

For $j = 1$ and $\mu > 0$, the spectrum vanishes for $\xi < 0$, while its one-sided expansion for $\xi \to 0+$ is given by Eq.~\eqref{eq:linear_spectrum_origin_expansion}.
Substituting this expansion into Eq.~\eqref{eq:Cj_fourier} with $g_{\xi} = \E^{\I\omega_0\xi} G_{\gamma\xi}$ and returning from $G$ to $g$ by the scaling property of the Hilbert transform, one obtains
\begin{multline}
  \label{eq:C1_broad_distribution}
  \fun{C_1}{\cOmega} = \frac{\I\piup}{2\mu} \fun{\tilde g'}{\cOmega} + \frac{\piup}{4\mu^2} \fun{\tilde g''}{\cOmega} - \frac{\I\piup \left(1 - 3\mu\right)}{12\mu^3} \fun{\tilde g'''}{\cOmega} \\
  {}- \frac{\piup \left(1 - 10\mu\right)}{48\mu^4} \fun{\tilde g^{\left(4\right)}}{\cOmega} + \frac{\I\piup\left(1 - 25\mu + 15\mu^2\right)}{240\mu^5} \fun{{\tilde g}^{\left(5\right)}}{\cOmega} + \cdots,
\end{multline}
where $\fun{\tilde g}{\omega} = \fun{g}{\omega} + \I\Hilbert{g}{\omega}$ is the analytic signal of $g$, $\mathcal H$ denotes the Hilbert transform,
\begin{gather*}
  \Hilbert{f}{y} = \frac{1}{\piup}\pvint_{-\infty}^{\infty} \frac{\fun{f}{x}}{x - y} \D{x},
\end{gather*}
and a prime denotes differentiation with respect to the argument; for the family~\eqref{eq:scaled_family}, $\fun{\tilde g^{\left(n\right)}}{\cOmega} = \gamma^{-n-1}\fun{\tilde G^{\left(n\right)}}{x}$ with $x = \lfrac{\left(\cOmega - \omega_0\right)}{\gamma}$ and $\fun{\tilde G}{x} = \fun{G}{x} + \I\Hilbert{G}{x}$, so that successive terms decrease by powers of $\gamma^{-1}$.
The sign convention for $\mathcal H$ follows Sec.~1.14 of Ref.~\onlinecite{dlmf}; with it, $\fun{\tilde g}{\omega}$ is the boundary value of a function analytic in the lower half of the complex $\omega$-plane, that is, the complex conjugate of the analytic signal in the signal-processing convention.
For sufficiently smooth and decaying $f$, differentiation commutes with the Hilbert transform: $\Hilbert{f^{\left(n\right)}}{y} = \Hilbert{f}{y}[^{\left(n\right)}]$.
This gives a simple way to evaluate $C_1$ and hence $\varepsilon_{\on}$ for arbitrary broad frequency distributions.
For $C_3$, a similar expansion is more complicated because the value of $\fun{\Kf{3}}{\xi}$ and its derivatives at $\xi = 0$ no longer have closed forms, while the spectrum is nonzero on both sides of the origin $\xi = 0$.
However, $\fun{\Kf{3}}{\xi}$ is of class $\mathrm{C}^4$ at $\xi=0$, while its fifth derivative has the jump $\lfrac{5}{16\mu^3}$; see Appendix~\ref{appsec:broad_distribution_C3}.
Consequently, one gets
\begin{multline}
  \label{eq:C3_broad_distribution}
  \fun{C_3}{\cOmega} = 2\piup \fun{p_0}{\mu} \fun{g}{\cOmega} + 2\I\piup \fun{p_1}{\mu} \fun{g'}{\cOmega} - \piup \fun{p_2}{\mu} \fun{g''}{\cOmega} \\
  {}- \frac{\I\piup}{3} \fun{p_3}{\mu} \fun{g'''}{\cOmega} + \frac{\piup}{12} \fun{p_4}{\mu} \fun{g^{\left(4\right)}}{\cOmega} \\
  {}+ \frac{\piup}{60} \left[\I\fun{p_5}{\mu} \fun{g^{\left(5\right)}}{\cOmega} - \frac{5}{32\mu^3} \Hilbert{g^{\left(5\right)}}{\cOmega}\right] + \cdots,
\end{multline}
where $\fun{p_i}{\mu}$ denotes the arithmetic mean of the $i$th derivative of $\fun{\Kf{3}}{\xi}$ at $\xi = 0\pm$, as defined by Eqs.~\eqref{appeq:pnpm_definition} and \eqref{appeq:pn_definition}.

The broad-distribution expansions above are obtained for fixed $\mu>0$.
They are not uniform as $\mu \to 0$, because the one-sided behavior of the spectra at $\xi = 0$ changes singularly in the inertia-free limit.
The one-sided expansions of Eqs.~\eqref{eq:linear_massless_spectrum} and \eqref{eq:cubic_massless_spectrum} at $\xi = 0$ give
\begin{gather*}
  \begin{multlined}
    \left.\fun{C_1}{\cOmega}\right|_{\mu=0}=\frac{\piup}{2}\fun{\tilde g}{\cOmega}-\frac{\I\piup}{2}\fun{\tilde g'}{\cOmega}-\frac{\piup}{4}\fun{\tilde g''}{\cOmega} \\
    {}+\frac{\I\piup}{12}\fun{\tilde g'''}{\cOmega}+\frac{\piup}{48}\fun{\tilde g^{\left(4\right)}}{\cOmega}-\frac{\I\piup}{240}\fun{\tilde g^{\left(5\right)}}{\cOmega}+\cdots,
  \end{multlined} \\
  \begin{multlined}
    \left.\fun{C_3}{\cOmega}\right|_{\mu=0}=\frac{\piup}{16}\fun{\tilde g''}{\cOmega}-\frac{\I\piup}{12}\fun{\tilde g'''}{\cOmega}-\frac{11\piup}{192}\fun{\tilde g^{\left(4\right)}}{\cOmega} \\
    {}+\frac{13\I\piup}{480}\fun{\tilde g^{\left(5\right)}}{\cOmega}+\cdots\point
  \end{multlined}
\end{gather*}

For the scaled family, these inertia-free expansions give
\begin{gather}
  \label{eq:C1_broad_distribution_mu0_scaled}
  \left.\fun{C_1}{\cOmega}\right|_{\mu=0}=\frac{\piup}{2\gamma}\fun{\tilde G}{x}+\fun{\bigO}{\gamma^{-2}}, \\
  \notag
  \left.\fun{C_3}{\cOmega}\right|_{\mu=0}=\frac{\piup}{16\gamma^3}\fun{\tilde G''}{x}+\fun{\bigO}{\gamma^{-4}}\point
\end{gather}
At leading order in $\gamma^{-1}$, these expressions recover the noiseless onset coefficients.\cite{omelchenko_bifurcations_2013}
In the joint small-mass and broad-distribution limit, the characteristic function resolves the spectral layer of width of order $\mu$ only when $\mu\gamma \gg 1$.
The center-branch reversal derived in Sec.~\ref{subsec:width_reversal} occurs earlier, at $\mu\gamma^2$ of order unity.

Unless stated otherwise, $G$ is continuous with no atomic component, and the formal broad-distribution expansions assume sufficient smoothness of $G$ and its Hilbert transform and sufficient decay of $G_{\cXi}$ at the retained order.
A scaled frequency $x$ is \emph{regular} if $G$ is smooth near $x$, $\fun{G}{x} > 0$, and the leading linear response does not vanish.
A candidate is \emph{regular} if its scaled frequency is regular, the leading phase condition is transverse, and the cubic denominator of Eq.~\eqref{eq:q_on} is nonzero at leading order.
Zeros, nonsmooth points, support edges, and the tails $\abs{x} \to \infty$ may require higher-order terms or direct use of the convolution~\eqref{eq:Cj_original} (Sec.~\ref{subsec:nonsmooth_densities}).
Weak-branch stability is understood under hypotheses (H1)--(H3) of Sec.~\ref{subsec:weak_branch_stability}.

For a fixed frequency density $g$ satisfying the same assumptions, Fourier convolution gives in the large-mass limit
\begin{gather}
  \label{eq:large_mass_smooth_response}
  \mu\fun{C_1}{\cOmega}\to\frac{\I\piup}{2}\fun{\tilde g'}{\cOmega}, \\
  \notag
  \fun{C_3}{\cOmega}\sim2\piup\fun{p_0}{\mu}\fun{g}{\cOmega}
\end{gather}
as $\mu\to\infty$, where the second relation additionally requires $\fun{g}{\cOmega}>0$.
The leading responses thus have the same forms as the first terms of Eqs.~\eqref{eq:C1_broad_distribution} and \eqref{eq:C3_broad_distribution}.
The large-mass expansion in Appendix~\ref{appsec:broad_distribution_C3} gives $\fun{p_0}{\mu}\sim\lfrac{\fun{\ln}{\mu}}{48}$, so the leading cubic response is positive, real, and logarithmically increasing.
These are separate asymptotic limits with coinciding leading forms; the full expansions cannot be interchanged.
In either limit, the leading linear response vanishes, as $\lfrac{1}{\mu\gamma^2}$ at a regular candidate for $\gamma \to \infty$ and as $\lfrac{1}{\mu}$ at a smooth point with $\fun{\tilde g'}{\cOmega} \neq 0$ for $\mu \to \infty$, so that the candidate coupling diverges along persisting candidate branches.
The proportionality of the candidate coupling to the mass parallels the mass-proportional divergence of the incoherence threshold reported for the noiseless model in the thermodynamic limit.\cite{olmi_hysteretic_2014,barre_bifurcations_2016}

\subsection{\label{subsec:width_reversal}Width-induced reversal of the weak-branch direction}

Here, it is important that $\fun{p_0}{\mu} > 0$ for $\mu > 0$, while $\fun{p_0}{0}=0$.
Let $x_\gamma = \lfrac{\left(\cOmega_{\on}-\omega_0\right)}{\gamma}$ along a candidate branch.
If $x_\gamma \to x_*$ with $x_*$ regular, then Eq.~\eqref{eq:C3_broad_distribution} gives
\begin{gather*}
  \fun{C_3}{\cOmega_{\on}} = \frac{2\piup\fun{p_0}{\mu}}{\gamma}\fun{G}{x_*} + \fun{\smallo}{\gamma^{-1}}\point
\end{gather*}
Hence, $\arg\fun{C_3}{\cOmega_{\on}}\to0$ and its real part is positive.
The positive real leading term is not guaranteed if the scaled onset frequency moves progressively into the tails, $\abs{x_\gamma}\to\infty$, or approaches a zero or a nonsmooth point of $\fun{G}{x}$.
For a regular candidate, Eq.~\eqref{eq:q_on} then gives, for all sufficiently large $\gamma$,
\begin{gather*}
  \sign q_{\on} = \sign\frac{\fun{\Im}{\E^{\I\alpha}\fun{C_1'}{\cOmega_{\on}}}}{\Im \fun{{C_1'}^{*}}{\cOmega_{\on}}}\point
\end{gather*}
For purely odd coupling, $\sin\alpha = 0$, this immediately yields $\sign q_{\on} = -\cos\alpha$.
That is, for attractive coupling $\alpha = 0$, one gets $q_{\on} < 0$ in the broad-distribution limit along every such branch.
The same sign rule governs the singular cubic coefficient of the unstable-manifold expansion in the noiseless inertial model.\cite{barre_bifurcations_2016,metivier_onset_2020}

However, in the opposite narrow-distribution limit, $\gamma \to 0$, $\fun{g^{\left(\gamma,\omega_0\right)}}{\omega}$ converges weakly to $\fun{\deltaup}{\omega - \omega_0}$.
For $\alpha = 0$, the candidate branch that converges to the single-frequency onset $\cOmega_{\on} = \omega_0$ therefore satisfies $q_{\on} \to 1$.
Suppose this phase-condition root persists continuously, remains admissible at finite coupling and transverse for every finite $\gamma$, and satisfies $x_\gamma \to x_*$ with $x_*$ regular as $\gamma \to \infty$.
Then $q_{\on} > 0$ for sufficiently small $\gamma$ and $q_{\on} < 0$ for sufficiently large $\gamma$.
Continuity of the coefficients requires at least one intermediate width $\gamma_*$ at which $\fun{\Im}{\fun{{C_1'}^{*}}{\cOmega_{\on}}\fun{C_3}{\cOmega_{\on}}}=0$.
At $\gamma=\gamma_*$, the cubic-order expression for $q_{\on}$ is singular rather than zero, and terms including $C_5$ and the associated frequency corrections must be retained.
This establishes a reversal of the local candidate-branch direction.
The previously reported hardening of the bifurcation from incoherence with increasing inertia\cite{acebron_synchronization_2000,acebron_kuramoto_2005} is an instance of this reversal.
At a first destabilizing crossing, this reversal changes the local bifurcation criticality; determining the ensuing transition route still requires additional dynamical analysis.

For an even shape density $G$ and purely odd coupling, $\sin\alpha = 0$, the center frequency $\cOmega = \omega_0$ solves the phase equation at every width.
We set $\omega_0 = 0$ by shifting the frequency origin.
Assume that the center candidate is regular, so that, in particular, $\fun{G}{0} > 0$ and $\Hilbert{G'}{0} \neq 0$.
Then the leading terms at $\gamma\to\infty$ are
\begin{gather*}
  \varepsilon_{\on} \sim \frac{2\mu\gamma^2}{\piup\abs{\Hilbert{G'}{0}}}, \\
  q_{\on} \sim \frac{\piup^3\Hilbert{G'}{0}^4 \sign\Hilbert{G'}{0}}{32\gamma^7\mu^4\fun{p_0}{\mu}\fun{G}{0}}\point
\end{gather*}
For this center candidate, the coupling is attractive, $\cos\alpha=1$, if $\Hilbert{G'}{0}<0$, and repulsive, $\cos\alpha=-1$, if $\Hilbert{G'}{0}>0$.
These formulas concern the center candidate, which does not necessarily correspond to the smallest positive candidate coupling when additional phase-condition roots exist.
The inertia-free case behaves differently: for $\mu = 0$ and $\alpha = 0$, with $\fun{G''}{0} \neq 0$, the regular center candidate satisfies the classical relations\cite{kuramoto_chemical_1984,sakaguchi_soluble_1986,crawford_synchronization_1999,strogatz_kuramoto_2000,omelchenko_bifurcations_2013,chiba_proof_2015}
\begin{gather*}
  \varepsilon_{\on} \sim \frac{2\gamma}{\piup\fun{G}{0}}, \qquad q_{\on} \sim -\frac{\piup^3\fun{G}{0}^{4}}{\gamma\fun{G''}{0}}\point
\end{gather*}

For the center candidate of a symmetric density at $\alpha = 0$, Hermitian symmetry makes $\fun{C_3}{0}$ real and $\fun{C_1'}{0}$ purely imaginary, so that, for a transverse center root, the degeneracy condition $\fun{\Im}{\fun{{C_1'}^{*}}{0}\fun{C_3}{0}} = 0$ reduces to $\fun{C_3}{0} = 0$, and $\sign q_{\on} = -\sign\fun{C_3}{0}$ [see the discussion following Eq.~\eqref{eq:eps_on_symmetric}].
For the scaled family~\eqref{eq:scaled_family}, this condition gives the reversal curve $\mu = \fun{\mu_*}{\gamma}$.

The small-mass expansion,\cite{munyaev_analytical_2020} $\fun{C_3}{0} = \fun{C_3^{\left(0\right)}}{0} + \mu\fun{C_3^{\left(1\right)}}{0} + \fun{\bigO}{\mu^2}$, where $C_3^{\left(0\right)}$ is the inertia-free coefficient\cite{bonilla_nonlinear_1992,crawford_amplitude_1994} and $C_3^{\left(1\right)}$ its first inertial correction, provides the independent prediction $\mu_*^{\mathrm{M}} = -\lfrac{\fun{C_3^{\left(0\right)}}{0}}{\fun{C_3^{\left(1\right)}}{0}}$,
\begin{gather}
  \label{eq:reversal_small_mass}
  \mu_*^{\mathrm{M}} = \frac{\displaystyle\int_{-\infty}^{\infty} \fun{g}{\nu} \frac{2 - 4\nu^2}{\left(1 + \nu^2\right)^2\left(4 + \nu^2\right)} \D{\nu}}{\displaystyle\int_{-\infty}^{\infty} \fun{g}{\nu} \frac{\nu^2\left(13 + \nu^2\right)}{\left(1 + \nu^2\right)^2\left(4 + \nu^2\right)} \D{\nu}}\point
\end{gather}
For the Cauchy density with HWHM $\gamma$, this gives $\mu_*^{\mathrm{M}} = \lfrac{1}{\gamma\left(\gamma + 3\right)}$; for the normal density with standard deviation $\gamma$,
\begin{gather*}
  \mu_*^{\mathrm{M}} = \frac{1 - \left(1 + \gamma^2\right)F_1 + \gamma^2F_2}{\left(2 + 3\gamma^2\right)F_1 - 2 - 2\gamma^2F_2}
\end{gather*}
with $F_k = \sqrt{\lfrac{\piup}{2}}\,\gamma^{-1}\E^{\lfrac{k^2}{2\gamma^2}}\fun{\erfc}{\lfrac{k}{\sqrt{2}\,\gamma}}$, $k = 1, 2$, where $\fun{\erfc}{z} = \left(\lfrac{2}{\sqrt{\piup}}\right)\int_z^{\infty}\E^{-s^2}\D{s}$ is the complementary error function.\cite{dlmf}

In the broad-distribution limit, Eq.~\eqref{eq:reversal_small_mass} is asymptotically exact.
Along the reversal curve $\mu_*\gamma \to 0$ (as the result below confirms), so that $g_\xi$, which varies on the scale $\lfrac{1}{\gamma}$, does not resolve the layer of width of order $\mu$ at $\xi = 0$ in which $\fun{\Kf{3}}{\xi}$ departs from its inertia-free form~\eqref{eq:cubic_massless_spectrum}, and the small-mass expansion can be integrated against $g$ termwise; the fixed-mass expansion~\eqref{eq:C3_broad_distribution}, which requires the opposite ordering $\mu\gamma \gg 1$, is inapplicable there.
With $\fun{C_3^{\left(0\right)}}{0} \sim \lfrac{\piup\fun{g''}{0}}{16}$ (the inertia-free expansion of Sec.~\ref{subsec:broad_expansions}) and $\fun{C_3^{\left(1\right)}}{0} \sim \lfrac{\piup\fun{g}{0}}{8} = 2\piup\fun{p_0'}{0}\fun{g}{0}$ (Appendix~\ref{appsec:broad_distribution_C3}), one obtains for $\fun{G}{0} > 0$ and $\fun{G''}{0} < 0$ the broad-width law $\fun{\mu_*}{\gamma} = -\left[1 + \fun{\bigO}{\gamma^{-1}}\right]\lfrac{\fun{G''}{0}}{2\fun{G}{0}\gamma^2}$, that is, $\mu_* \sim \lfrac{1}{\gamma^2}$ for the Cauchy and $\mu_* \sim \lfrac{1}{2\gamma^2}$ for the normal density.
A two-term truncation of Eq.~\eqref{eq:C3_broad_distribution} with $\fun{p_0}{\mu} \approx \lfrac{\mu}{16}$ and $\fun{p_2}{\mu} \approx -\lfrac{11}{192}$ would replace the coefficient $\lfrac{1}{2}$ by $\lfrac{11}{24}$, since $\fun{p_2}{\mu}$ samples the curvature of $\fun{\Kf{3}}{\xi}$ inside the layer $\abs{\xi} \lesssim \mu$ instead of the inertia-free value $\fun{p_2}{0} = -\lfrac{1}{16}$; this is the nonuniformity of Eq.~\eqref{eq:C3_broad_distribution} as $\mu \to 0$ noted above.

The two-circular-cumulant (2CC) approximation\cite{tyulkina_dynamics_2018} in its small-inertia extension\cite{goldobin_kinetic_2025} provides another prediction; retaining only terms linear in $\mu$ in its cubic coefficient gives
\begin{gather}
  \label{eq:mu_2cc_lin}
  \mu_*^{\mathrm{2CC,lin}} = \frac{\mu_*^{\mathrm{M}}}{1 + \mu_*^{\mathrm{M}}},
\end{gather}
and both the full and the linearized 2CC expressions reproduce the same leading broad-width law.

Re-expanding the normalized stationary density of the three-mode Hermite closure in Eqs.~(57)--(60) of Ref.~\onlinecite{acebron_synchronization_2000} gives the prediction $\mu_*^{\mathrm{3m}}$ as the positive root of
\begin{multline}
  \label{eq:mu_3m}
  \fun{C_3^{\left(0\right)}}{0} + \mu_*^{\mathrm{3m}}\fun{C_3^{\left(1\right)}}{0} \\
  {}+ \frac{\left(\mu_*^{\mathrm{3m}}\right)^2}{4} \int_{-\infty}^{\infty} \frac{\nu^2\fun{g}{\nu}}{\left(1+\nu^2\right)^2} \D{\nu} = 0\point
\end{multline}
This re-expansion differs from Eq.~(63) of that reference as printed in the terms proportional to $\nu^4$; the quadratic term is specific to the closure, rather than a controlled second-order mass correction.

\begin{figure}
\includegraphics[width=\columnwidth]{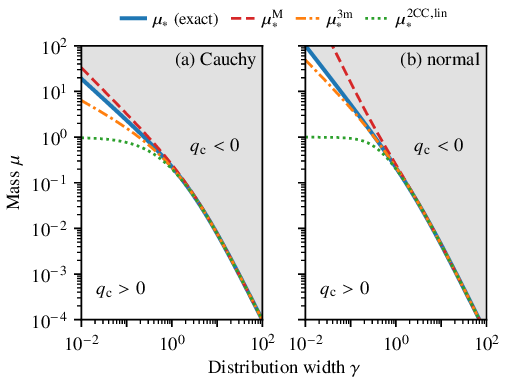}
\caption{%
  Reversal curve $\mu = \fun{\mu_*}{\gamma}$ of the weak-branch direction for the center candidate at $\alpha = 0$ for (a)~the Cauchy density with HWHM $\gamma$ and (b)~the normal density with standard deviation $\gamma$.
  Solid blue curves: exact curve $\fun{C_3}{0} = 0$ computed from the cubic spectrum~\eqref{appeq:third_order_fourier_final}; the weak branch is forward ($q_{\on} > 0$, white) below it and backward ($q_{\on} < 0$, shaded) above it.
  Red dashed curves: the small-mass expansion\cite{munyaev_analytical_2020} gives the prediction $\mu_*^{\mathrm{M}}$, Eq.~\eqref{eq:reversal_small_mass}.
  Green dotted curves: the small-inertia closure\cite{goldobin_kinetic_2025} gives the linearized 2CC prediction $\mu_*^{\mathrm{2CC,lin}}$, Eq.~\eqref{eq:mu_2cc_lin}.
  Orange dash-dotted curves: re-expanding the stationary closure\cite{acebron_synchronization_2000} gives the three-mode Hermite prediction $\mu_*^{\mathrm{3m}}$, Eq.~\eqref{eq:mu_3m}.
  All curves approach the broad-width law $\mu_* \sim -\lfrac{\fun{G''}{0}}{2\fun{G}{0}\gamma^2}$, i.e., $\mu_* \sim \lfrac{1}{\gamma^2}$ in~(a) and $\mu_* \sim \lfrac{1}{2\gamma^2}$ in~(b).%
}
\label{fig:reversal_boundary}
\end{figure}

Figure~\ref{fig:reversal_boundary} compares the exact reversal curves for the Cauchy and normal densities with these approximations.
For the Cauchy density, the numerical reversal boundary and the first-order prediction $\mu_*^{\mathrm{M}}$ were already reported.\cite{acebron_synchronization_2000}
For $\gamma \gtrsim 1$, the exact curve is indistinguishable on the scale of the figure from Eq.~\eqref{eq:reversal_small_mass}, and both approach the broad-width law; the linearized 2CC curve shares this law but saturates at $\mu = 1$ as $\gamma \to 0$.
For narrow distributions, the reversal occurs at masses of order unity and larger, where neither the small-mass nor the broad-distribution expansions apply and the curve has to be computed from the full cubic response; its large-mass behavior is left to the separate study mentioned in Sec.~\ref{sec:conclusions}.

\section{\label{sec:uni_multimodal_distributions}Geometry of onset: hodographs, multimodality, and weak-branch direction}

As discussed in works on bimodal distributions,\cite{bonilla_nonlinear_1992,crawford_amplitude_1994,bonilla_time-periodic_1998,acebron_breaking_1998,acebron_synchronization_2000,martens_exact_2009,pazo_existence_2009,pietras_first-order_2018,campa_phase_2020,kostin_synchronization_2023} sufficiently separated maxima of the frequency density can give rise to separate onset branches and affect the criticality of the transition to synchrony.
These two effects are related to multimodality but not equivalent to it.
We shall therefore distinguish \emph{geometric multimodality}, defined by the number of local maxima of $\fun{G}{x}$, from multimodality \emph{resolved} by the onset response, which, for a given coupling phase, means that the convolved linear response produces distinct candidate frequencies associated with different modes.
Several maxima do not necessarily produce several resolved candidates because the onset probes the distribution only after convolution with the linear response kernel, while a persisting candidate can change direction without a change in the number of candidates.
The broad-distribution results make this distinction particularly transparent and allow a simple geometric interpretation of how additional candidates and changes of weak-branch direction arise.

\subsection{\label{subsec:center_tests}Center tests for symmetric densities}

For an even density $G$ with $\fun{G}{0} > 0$ and purely odd coupling, $\sin\alpha = 0$, consider the regular \emph{center candidate} $x = 0$ of Sec.~\ref{subsec:width_reversal}.
In the inertia-free broad-distribution limit, $\sign q_{\on} = -\sign\fun{G''}{0}$: a central maximum gives a forward and a central minimum a backward branch,\cite{kuramoto_chemical_1984,sakaguchi_soluble_1986,crawford_synchronization_1999,strogatz_kuramoto_2000,omelchenko_bifurcations_2013} so the local curvature of the density distinguishes the two cases directly.
For every fixed $\mu > 0$, the limit instead involves the derivative of the analytic signal, $\fun{C_1}{\omega_0} \sim -\lfrac{\piup\Hilbert{G'}{0}}{2\mu\gamma^2}$, and a regular center candidate, which now requires $\fun{G''}{0} \neq 0$, obeys $\sign q_{\on} = \sign\Hilbert{G'}{0}$.
Thus, $\Hilbert{G'}{0} < 0$ gives an attractive center candidate, $\cos\alpha = 1$, with $q_{\on} < 0$, and $\Hilbert{G'}{0} > 0$ a repulsive one, $\cos\alpha = -1$, with $q_{\on} > 0$; at $\Hilbert{G'}{0} = 0$, the leading center response vanishes and higher-order terms are needed.

Unlike $\fun{G''}{0}$, the quantity $\Hilbert{G'}{0}$ depends nonlocally on the entire distribution.
Indeed, integration by parts gives
\begin{gather*}
  \Hilbert{G'}{0} = \frac{1}{\piup}\int_{-\infty}^{\infty}\frac{\fun{G}{x} - \fun{G}{0}}{x^2}\D{x}\point
\end{gather*}
It follows immediately that $\Hilbert{G'}{0} < 0$ when the center is a strict global maximum.
A positive value of $\Hilbert{G'}{0}$ requires the density to exceed $\fun{G}{0}$ on a sufficiently influential part of the frequency axis but does not require the center to be a local minimum: the center may be a lower local maximum accompanied by higher side maxima.
Conversely, even a local center minimum is not sufficient for a positive sign because a shallow central dip may be outweighed by the tails in the integral above (cf.\ Ref.~\onlinecite{pazo_existence_2009}, where the depth and the width of the central dip were found to affect the transition differently).
Thus, the splitting of the central peak into two geometric modes and the reversal of the leading positive-mass center response need not occur at the same modal separation.
The first is controlled locally by the curvature at the center, whereas the second is controlled by $\Hilbert{G'}{0}$ and therefore depends on the entire density.

Mixtures of Cauchy components provide a useful testbed.
With the component of center $a$ and HWHM $\delta$,
\begin{gather*}
  \fun{L_{\delta,a}}{x} = \frac{1}{\piup} \frac{\delta}{\left(x - a\right)^2 + \delta^2},
\end{gather*}
a normalized $K$-component mixture is
\begin{gather}
  \label{eq:cauchy_mixture}
  \fun{G_\cauchy}{x} = \sum_{m = 1}^{K}\beta_m\fun{L_{\delta_m,a_m}}{x},
\end{gather}
where $\beta_m > 0$ and $\sum_{m = 1}^{K}\beta_m = 1$, and its analytic signal has the simple form
\begin{gather*}
  \fun{\tilde G_\cauchy}{x} = \frac{1}{\piup}\sum_{m = 1}^{K}\frac{\beta_m}{\delta_m + \I\left(x - a_m\right)}\point
\end{gather*}

Consider first a symmetric equal-weight pair,
\begin{gather*}
  \fun{G_{a,\delta}^\cauchy}{x} = \frac{\fun{L_{\delta,a}}{x} + \fun{L_{\delta,-a}}{x}}{2}\point
\end{gather*}
Geometric mode splitting occurs at $a = \lfrac{\delta}{\sqrt{3}}$, whereas the leading center response reverses at $a = \delta$, since
\begin{gather*}
  \Hilbert{{G_{a,\delta}^{\cauchy\familyprime}}}{0} = \frac{a^2 - \delta^2}{\piup\left(a^2 + \delta^2\right)^2}\point
\end{gather*}

The same distinction occurs for rapidly decaying densities.
Let
\begin{gather*}
  \fun{\cPhi_{\delta,a}}{x} = \frac{\E^{-\lfrac{\left(x - a\right)^2}{2\delta^2}}}{\sqrt{2\piup}\,\delta}\point
\end{gather*}
Its analytic signal can be written in terms of the Faddeeva function (also known as the Kramp function) $\fun{\wFaddeeva}{z} = \E^{-z^2}\fun{\erfc}{-\I z} = \E^{-z^2} + \left(\lfrac{2\I}{\sqrt{\piup}}\right)\fun{\DawsonF}{z}$:
\begin{gather*}
  \fun{\tilde{\cPhi}_{\delta,a}}{x} = \frac{1}{\sqrt{2\piup}\,\delta}\fun{\wFaddeeva}{\frac{a - x}{\sqrt{2}\,\delta}},
\end{gather*}
where $\fun{\DawsonF}{z} = \E^{-z^2} \int_0^z \E^{\zeta^2}\D{\zeta}$ is Dawson's integral.\cite{dlmf}

For the symmetric normal pair
\begin{gather*}
  \fun{G_{a,\delta}^\normal}{x} = \frac{\fun{\cPhi_{\delta,a}}{x} + \fun{\cPhi_{\delta,-a}}{x}}{2},
\end{gather*}
one obtains
\begin{gather*}
  \Hilbert{{G_{a,\delta}^{\normal\familyprime}}}{0} = -\frac{1}{\piup\delta^2}\left[1 - \sqrt{2}\,\frac{a}{\delta}\fun{\DawsonF}{\frac{a}{\sqrt{2}\,\delta}}\right]\point
\end{gather*}
Geometric mode splitting now occurs at $a = \delta$, whereas the leading center response reverses at $a = \sqrt{2}\,a_\normal\delta$.
Here $a_\normal \approx 0.924139$ is the maximum point of Dawson's integral, satisfying $\fun{\DawsonF}{a_\normal} = \lfrac{1}{2a_\normal}$.
In the positive-mass broad-distribution limit, both pairs therefore have an attractive backward center candidate between their geometric-splitting and response-reversal thresholds, and a repulsive forward center candidate beyond the latter.
At the response-reversal threshold, the leading scaled inverse coupling vanishes, so the leading approximation for $\lfrac{\varepsilon_{\on}}{\mu\gamma^2}$ diverges.

Both examples are instances of a general property of symmetric pairs of identical components.
Let $\fun{G}{x} = \lfrac{\left[\fun{M}{x - a} + \fun{M}{x + a}\right]}{2}$ with an even component density $\fun{M}{x}$.
Since both $\fun{M'}{x}$ and $\Hilbert{M}{x}$ are odd, one has $\fun{G''}{0} = \fun{M''}{a}$ and $\Hilbert{G'}{0} = \Hilbert{M}{a}[']$.
Thus, when geometric mode splitting occurs through a nondegenerate change of the center extremum, its critical center-to-center separation is twice the position of the corresponding inflection point of $\fun{M}{x}$.
Similarly, if $a_M>0$ is the position of a nondegenerate extremum of $\Hilbert{M}{x}$, then the leading positive-mass center response reverses at the center-to-center separation $2a_M$.
If $\fun{M}{x}$ is nonincreasing in $\abs{x}$, then $\Hilbert{M}{x} < 0$ for $x > 0$.
In both examples above, $\Hilbert{M}{x}$ has a unique minimum on the positive half-line, and its position lies beyond the relevant inflection point; consequently, the center-response reversal occurs at a larger modal separation than geometric mode splitting.

\subsection{\label{subsec:hodograph_representation}Hodograph representation of candidate onsets}

The center tests above rely on symmetry.
To treat asymmetric distributions and mixtures with more than two components, we now follow the hodograph of the linear response (Sec.~\ref{subsec:incoherence_stability}) over the full scaled-frequency axis in the broad-distribution limits.
For the inertia-free ($\mu = 0$, subscript $0$) and positive-mass (any fixed $\mu > 0$, subscript $+$) broad-distribution limits, define
\begin{gather*}
  \fun{\mathcal B_0}{x} = \frac{\piup\fun{\tilde G}{x}}{2}, \qquad \fun{\mathcal B_+}{x} = \frac{\I\piup\fun{\tilde G'}{x}}{2}\point
\end{gather*}
Equation~\eqref{eq:C1_broad_distribution_mu0_scaled} gives
\begin{gather*}
  \gamma\fun{C_1}{\omega_0 + \gamma x} = \fun{\mathcal B_0}{x} + \fun{\bigO}{\gamma^{-1}}\point
\end{gather*}
Since the inertia-free broad-distribution limit is the limit of negligible noise, $\mathcal B_0$ is the onset function of the noiseless Sakaguchi--Kuramoto model, in which the candidates are determined by the density and its Hilbert transform;\cite{sakaguchi_soluble_1986,omelchenko_bifurcations_2013} for a single Cauchy component of HWHM $\gamma$ centered at $\omega_0$ it gives $\varepsilon_{\on} = \lfrac{2\gamma}{\cos\alpha}$ and $\cOmega_{\on} = \omega_0 + \gamma\tan\alpha$.\cite{sakaguchi_soluble_1986,pikovsky_dynamics_2015}
For every fixed $\mu > 0$, the leading term of Eq.~\eqref{eq:C1_broad_distribution} similarly gives
\begin{gather*}
  \mu\gamma^2\fun{C_1}{\omega_0 + \gamma x} = \fun{\mathcal B_+}{x} + \fun{\bigO}{\gamma^{-1}}\point
\end{gather*}
At a finite zero of either limiting hodograph, the leading broad-distribution response vanishes and the corresponding candidate-coupling scale diverges; at any finite $\gamma$, the behavior near this point must be determined from the subleading terms of the exact response.

Candidate onsets satisfy $\fun{C_1}{\cOmega_{\on}} = \lfrac{\E^{-\I\alpha}}{\varepsilon_{\on}}$, which is the marginal-stability condition established by Eq.~\eqref{eq:incoherent_dispersion} in Sec.~\ref{sec:order_parameter}.
They are therefore found by intersecting the appropriate hodograph with the ray of polar angle $-\alpha$, in accordance with the Nyquist construction of Sec.~\ref{subsec:incoherence_stability}.
The hodographs are depicted in the complex inverse-coupling plane $\lfrac{\E^{-\I\alpha}}{\varepsilon} = \varepsilon^{-1} \cos\alpha - \I\varepsilon^{-1} \sin\alpha$, with the radial coordinate scaled by $\gamma$ for $\mu = 0$ and by $\mu\gamma^2$ for fixed $\mu > 0$.
As $\varepsilon$ increases from zero, $\lfrac{\E^{-\I\alpha}}{\varepsilon}$ moves inward from infinity along a fixed ray, so the outermost intersection gives the lowest candidate coupling and the first marginal candidate on that ray.
A transverse outermost intersection of the exact hodograph gives the first loss of linear stability, whereas simultaneous critical modes or a degenerate intersection require further dynamical analysis.

\begin{figure*}
  \includegraphics[width=\textwidth]{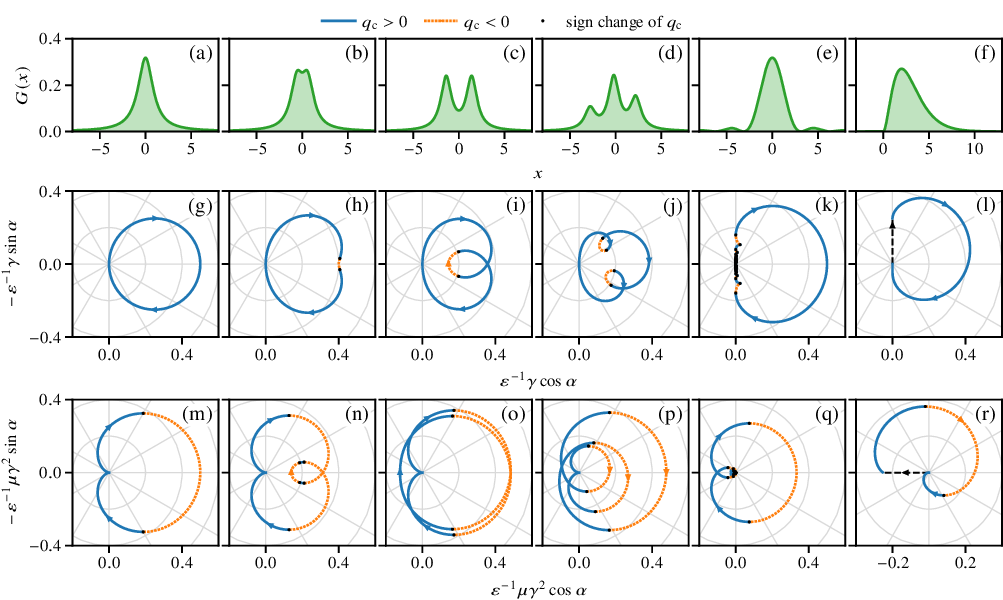}
  \caption{%
    Scaled frequency densities and their broad-distribution onset hodographs.
    (a)--(f)~Densities $\fun{G}{x}$.
    The Cauchy mixtures in~(a)--(d) are specified by the triples $\left(\beta_m,a_m,\delta_m\right)$ of Eq.~\eqref{eq:cauchy_mixture}, where $\beta_m$, $a_m$, and $\delta_m$ are the component weight, center, and HWHM, respectively.
    The triples are $\left(1,0,1\right)$ in~(a); $\left(0.5,-0.6,0.8\right)$ and $\left(0.5,0.6,0.8\right)$ in~(b); $\left(0.5,-1.4,0.7\right)$ and $\left(0.5,1.4,0.7\right)$ in~(c); and $\left(0.2,-2.8,0.7\right)$, $\left(0.5,-0.2,0.7\right)$, and $\left(0.3,2.2,0.7\right)$ in~(d).
    Panel~(e) shows the sinc-square density $\fun{G}{x} = \lfrac{\fun{\sin}{x}^2}{\piup x^2}$.
    Panel~(f) shows the gamma density with shape parameter $3$, $\fun{G}{x} = \lfrac{\fun{\Hv}{x}x^2\E^{-x}}{2}$, whose support is bounded on one side.
    (g)--(l)~Hodographs of $\fun{\mathcal B_0}{x}$ in the complex $\lfrac{\gamma\E^{-\I\alpha}}{\varepsilon}$ plane for the inertia-free broad-distribution limit; see Eq.~\eqref{eq:C1_broad_distribution_mu0_scaled}.
    (m)--(r)~Hodographs of $\fun{\mathcal B_+}{x}$ in the complex $\lfrac{\mu\gamma^2\E^{-\I\alpha}}{\varepsilon}$ plane for fixed $\mu > 0$; see the leading term of Eq.~\eqref{eq:C1_broad_distribution}.
    The leading terms themselves, rather than their complex conjugates, are plotted, so positive $\alpha$ corresponds to the lower half-plane.
    Arrows indicate the direction of increasing synchronization frequency $\cOmega$ (equivalently, increasing $x$).
    Solid blue and short-dashed orange portions correspond to $q_{\on} > 0$ and $q_{\on} < 0$, respectively, while black points mark changes between these signs.
    The dashed black segments in~(l) and~(r) are the portions $x < 0$ of the limiting hodographs of the one-sided density, on which the density vanishes identically; they carry no candidates at any finite width (Sec.~\ref{subsec:nonsmooth_densities}) and are therefore left uncolored.
    For the sinc-square density, the sign-change points form infinite sequences, of which only finite subsets are shown in panels~(k) and~(q).%
  }
  \label{fig:broad_distribution_hodographs}
\end{figure*}

Figure~\ref{fig:broad_distribution_hodographs} illustrates the relation between geometric modes, hodograph loops, and complete windings for a single Cauchy component, three Cauchy mixtures, a sinc-square density, and a one-sided gamma density.
For the Cauchy mixture~\eqref{eq:cauchy_mixture}, the inertia-free limiting response plotted in the middle row reduces to
\begin{gather*}
  \fun{\mathcal B_0^\cauchy}{x} = \frac{1}{2}\sum_{m = 1}^{K}\frac{\beta_m}{\delta_m + \I\left(x - a_m\right)}\point
\end{gather*}
The positive-mass limiting response plotted in the bottom row is
\begin{gather*}
  \fun{\mathcal B_+^\cauchy}{x} = \frac{1}{2}\sum_{m = 1}^{K}\frac{\beta_m}{\left[\delta_m + \I\left(x - a_m\right)\right]^2}\point
\end{gather*}

The inertia-free hodographs in Fig.~\ref{fig:broad_distribution_hodographs}(g)--(l) remain in the closed right half-plane because $\Re\fun{\mathcal B_0}{x} = \lfrac{\piup\fun{G}{x}}{2} \geq 0$, in accordance with the exact property $\Re\fun{C_1}{\cOmega} > 0$ at $\mu = 0$ (Sec.~\ref{subsec:spectral_form}): multimodality can produce several candidate frequencies for attractive coupling, but no finite candidates for $\cos\alpha \leq 0$.
The contacts of the sinc-square limiting hodograph with the imaginary axis occur at zeros of $\fun{G}{x}$, and the whole portion $x < 0$ of the one-sided hodograph in panel~(l) lies on this axis; both are singular limiting features, and the exact finite-width response retains a positive real part.

The derivative entering the positive-mass hodographs in Fig.~\ref{fig:broad_distribution_hodographs}(m)--(r) removes this right-half-plane restriction: finite candidates can occur for purely reactive coupling and for phase lags with $\cos\alpha < 0$.
The special case of purely odd repulsive coupling, $\alpha = \piup$, is governed by the winding and stationary-point conditions developed in Sec.~\ref{subsec:winding_number}.

The same intersection construction applies to the exact hodograph $\fun{C_1}{\cOmega}$ at finite parameter values.
A common way for multimodality to create new candidate branches is for the hodograph to develop a cusp and then fold back into a loop as the mass, the distribution width, the separation or contrast of the modes, or another control parameter is varied.
For a symmetric density and $\sin\alpha = 0$, a cusp at the center candidate means $\fun{C_1'}{0} = 0$, that is, the merging of the pair $\pm\cOmega_{\on}$ with the center root; in the laboratory frame this is the double zero eigenvalue of incoherence, the $\fun{\mathrm{O}}{2}$-symmetric Bogdanov--Takens point known from bimodal ensembles.\cite{crawford_amplitude_1994,bonilla_time-periodic_1998,bonilla_chapman-enskog_2000}
For the symmetric Cauchy pair, the inertia-free limiting hodograph $\mathcal B_0$ has this cusp at $a = \delta$, in agreement with the noiseless bimodal Cauchy model,\cite{crawford_amplitude_1994,martens_exact_2009} whereas $\mathcal B_+$ has it at the geometric splitting threshold $a = \lfrac{\delta}{\sqrt 3}$ (Sec.~\ref{subsec:winding_number}).
Before the loop surrounds the origin, it spans only a finite range of coupling phases.
For a phase inside this range, the ray enters and leaves the loop and therefore cuts its arc at two points with opposite crossing directions; at either boundary of the range the ray is tangent to the loop, and these two intersections coalesce.
If the cubic denominator of Eq.~\eqref{eq:q_on} remains nonzero along the arc between them, the two intersections have opposite signs of $q_{\on}$ and hence opposite local weak-branch directions (both degeneracies of Eq.~\eqref{eq:q_on} are characterized in terms of the hodograph in Sec.~\ref{subsec:weak_branch_direction}).
Since the loop is produced by a local fold of the curve, a ray passing through it meets, near the former cusp, two points of the loop arc and one point of the adjacent arc; consecutive intersections along the curve alternate in crossing direction as long as the arc between them does not cross the opposite ray.
In the fixed-positive-mass broad-distribution limit, away from zeros of $\fun{G}{x}$, the nonvanishing of the denominator is ensured by the absence of a horizontal tangency between the intersections.

A self-intersection of the exact hodograph away from the origin means that two distinct frequencies give the same value of $\fun{C_1}{\cOmega}$, so two independent modes become critical at the same coupling and phase; the single-mode assumption (H2) of the stability statement in Sec.~\ref{sec:order_parameter} then fails.
For a symmetric density, the hodograph is symmetric about the real axis, $\fun{C_1}{-\cOmega} = \fun{C_1^{*}}{\cOmega}$; the self-intersections produced by this symmetry, $\fun{C_1}{\cOmega} = \fun{C_1}{-\cOmega}$, lie on the real axis and correspond, for $\sin\alpha = 0$, to the simultaneously critical pair $\pm\cOmega_{\on}$.

When the more distant, lower-coupling intersection is forward and the nearer, higher-coupling intersection is backward, nonlinear continuation commonly connects them into one synchronized branch: its amplitude grows from zero at the first candidate, reaches a maximum, and decreases back to zero at the second.
Such a global connection cannot be inferred from the linear hodograph alone and must be checked by nonlinear continuation or dynamical analysis.
If the loop subsequently expands through the origin, the corresponding candidate curve passes through $\varepsilon_{\on} = \infty$ and reconnects through infinity; in the simplest cusp unfolding, the two radial tangencies that bounded its former phase range disappear, and the loop now intersects every coupling-phase ray, including the negative real ray for $\cos\alpha = -1$.
More complicated loops can retain other radial tangencies, but a loop that surrounds the origin still has a nonzero intersection with every ray, irrespective of the net number of turns discussed below.

\subsection{\label{subsec:winding_number}Winding number and candidates for repulsive coupling}

For sufficiently localized normalized distributions, the positive-mass hodograph approaches the origin along the negative real direction: $\fun{\mathcal B_+}{x} \sim -\lfrac{1}{2x^2}$ as $x \to \pm\infty$.
Suppose that $\fun{\mathcal B_+}{x}$ has no finite zero and that its phase has the stated negative-real limits as $x\to\pm\infty$.
Let $\fun{\phi_+}{x}$ be a continuously unwrapped phase of $\fun{\mathcal B_+}{x}$ and define
\begin{gather*}
  W_+ = \frac{\fun{\phi_+}{-\infty}-\fun{\phi_+}{+\infty}}{2\piup} \in \mathbb Z\point
\end{gather*}
We call $W_+$ the positive-mass broad-distribution \emph{winding number}.
The order of the endpoint phases is chosen so that clockwise net turns are counted positively.
The common negative-real endpoint direction and the absence of finite zeros make $W_+$ an integer.
For the analytic-signal hodograph $\mathcal B_+$, the argument principle shows that $W_+$ is one plus the number of zeros of its continuation into the lower half of the complex $x$-plane, counted with multiplicity, and is therefore positive.
At a parameter value for which $\fun{\mathcal B_+}{x} = 0$ at a finite $x$, the phase is undefined and $W_+$ may change.
If $W_+\geq2$, the hodograph has at least one nonzero finite intersection with every coupling-phase ray, including the negative real ray corresponding to $\alpha=\piup$.
This condition is sufficient but not necessary for a repulsive candidate: a loop that does not enclose the origin can intersect the negative real ray twice, with opposite crossing directions, without changing the net winding.
Asymmetric mixtures can therefore have two repulsive candidates already at $W_+=1$.
The winding number thus counts complete net turns of the limiting onset hodograph about the origin, not local maxima of the density or candidate intersections.

In Fig.~\ref{fig:broad_distribution_hodographs}, the single Cauchy mode [panels~(a) and~(m)] has $W_+ = 1$; the pair in panels~(b) and~(n) already has two maxima, but its loop does not surround the origin, so $W_+$ remains equal to one; the more widely separated pair [(c) and~(o)] has $W_+ = 2$; the asymmetric three-component mixture [(d) and~(p)] has $W_+ = 3$; the sinc-square density [(e) and~(q)] has infinitely many side lobes, and its hodograph returns to the origin at every nonzero root of $\tan x = x$; and the unimodal one-sided density [(f) and~(r)] has $W_+ = 1$, the radial portions of its hodographs in panels~(l) and~(r) being discussed in Sec.~\ref{subsec:nonsmooth_densities}.

The sinc-square density falls outside these winding-number assumptions.
For $x \neq 0$, its positive-mass hodograph factors as
\begin{gather*}
  \fun{\mathcal B_+}{x} = \E^{-\I x}\frac{\sin x - x \cos x}{x^3},
\end{gather*}
with $\fun{\mathcal B_+}{0} = \lfrac{1}{3}$.
It vanishes at every nonzero real root of $\tan x = x$, producing infinitely many arcs meeting the origin.
These finite zeros and the nonconvergent endpoint phase preclude a global continuously unwrapped phase and hence $W_+$ as defined above.

The imaginary part of the positive-mass broad-distribution hodograph is directly tied to the slope of the density: $\Im\fun{\mathcal B_+}{x} = \lfrac{\piup\fun{G'}{x}}{2}$.
Away from a zero of $\fun{\mathcal B_+}{x}$, every nondegenerate stationary point of the density therefore gives a transverse crossing of the real axis.
Additional extrema can supply additional crossings and allow the hodograph to fold into a loop, but geometric multimodality alone does not guarantee either a loop or an additional complete winding.

For a regular candidate at $\alpha = \piup$, with $\fun{G}{x_*} > 0$, the negative-real intersection and phase-transversality conditions are
\begin{gather*}
  \fun{G'}{x_*} = 0, \qquad \Hilbert{G'}{x_*} > 0, \qquad \fun{G''}{x_*} \neq 0\point
\end{gather*}
Indeed, at a stationary point one has $\fun{\mathcal B_+}{x_*} = -\lfrac{\piup\Hilbert{G'}{x_*}}{2}$, and the integration by parts used in Sec.~\ref{subsec:center_tests} gives
\begin{gather*}
  \Hilbert{G'}{x_*} = \frac{1}{\piup}\int_{-\infty}^{\infty}\frac{\fun{G}{x} - \fun{G}{x_*}}{\left(x - x_*\right)^2}\D{x}\point
\end{gather*}
The integral is strictly negative at a global maximum of a nonconstant localized density.
A regular repulsive candidate must therefore occur at a local minimum or at a local maximum that is not the global maximum, either of which requires at least two density maxima.
This necessity argument applies to asymmetric as well as symmetric densities, but relies on the derivative-type limiting response and excludes degenerate stationary points.

The existence of a minimum $x_*$ with a positive integral is Penrose's criterion\cite{penrose_electrostatic_1960} for electrostatic instability of a collisionless plasma with velocity distribution $G$.
Here the inverse coupling plays the part of the squared wavenumber, and the two-stream instability corresponds to an instability of incoherence under purely odd repulsive coupling.
The attractive candidate at a global maximum has counterparts in the long-wavelength Jeans instability\cite{lynden-bell_stability_1962} of a self-gravitating medium and the Vlasov instability\cite{campa_statistical_2009} of the attractive Hamiltonian mean-field model.

For the symmetric Cauchy and normal pairs, this general cusp-and-loop mechanism is realized in the positive-mass broad-distribution limit at the geometric mode-splitting threshold.
At that point the center changes from a maximum to a minimum and $\fun{G''}{0} = 0$.
Symmetry also gives $\Hilbert{G''}{0} = 0$, so $\fun{\mathcal B_+'}{0} = 0$ and the limiting hodograph develops a cusp on the positive real ray.
The \emph{side candidates} for purely odd attractive coupling are born as this cusp unfolds into a loop at $a=\lfrac{\delta}{\sqrt{3}}$ for the Cauchy pair and at $a = \delta$ for the normal pair.
They form the self-intersection of the loop on the positive real ray, so the pair $\pm x_s$ has a common candidate coupling and a common sign of $q_{\on}$.
This sign is negative, as for the attractive center candidate and for every regular broad-distribution candidate with $\cos\alpha = 1$ and $\fun{G}{x_*} > 0$.
The center and side candidates have opposite crossing directions and hence opposite signs of the numerator in Eq.~\eqref{eq:q_on}.
The intervening inflection points of $\fun{G}{x}$ supply horizontal tangencies at which the denominator changes sign, so $q_{\on}$ has the same sign at these candidates.
For the Cauchy pair of Fig.~\ref{fig:broad_distribution_hodographs}(n), the self-intersection, $\fun{\mathcal B_+}{\pm x_s} = \lfrac{5}{16}$ at $x_s = \lfrac{1}{\sqrt{5}}$, lies farther from the origin than the center point, $\fun{\mathcal B_+}{0} = \lfrac{7}{50}$, so the degenerate pair is encountered first.
For these symmetric pairs, as the loop expands further, it passes through the origin at the center-reversal thresholds $a = \delta$ and $a = \sqrt{2}\,a_\normal\delta$ found above; $W_+$ then increases from one to two, and a finite candidate for purely odd repulsive coupling appears.

\begin{figure}[t]
  \includegraphics[width=\columnwidth]{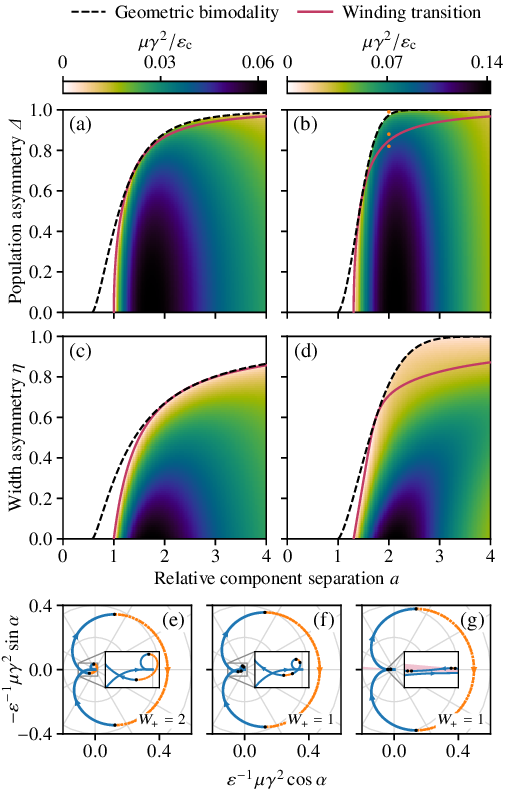}
  \caption{%
    Repulsive-coupling candidates in asymmetric two-component mixtures in the broad-distribution limit at fixed $\mu > 0$.
    (a)--(d)~Scaled inverse coupling $\lfrac{\mu\gamma^2}{\varepsilon_{\on}}$ at $\alpha = \piup$ for the smallest positive candidate coupling; white denotes no candidate at finite scaled coupling.
    Components are centered at $\pm a$, with $\delta_1 = 1$; widths are HWHM for Cauchy components in~(a) and~(c), and standard deviations for normal components in~(b) and~(d).
    Panels~(a) and~(b) vary $\cDelta = \beta_2 - \beta_1$ at $\delta_2 = 1$; panels~(c) and~(d) vary $\eta = 1 - \lfrac{\delta_1}{\delta_2}$ at $\beta_1 = \beta_2 = \lfrac{1}{2}$.
    Black dashed and red solid curves mark geometric mode splitting and the winding transition, respectively.
    (e)--(g)~Hodographs $\fun{\mathcal B_+}{x}$ for the normal mixtures marked by orange points in~(b), at $a = 2$ and $\cDelta = 0.82$, $0.88$, and $0.99$, respectively.
    They have one finite negative-real intersection at $W_+ = 2$ in~(e), two at $W_+ = 1$ in~(f), and none at $W_+ = 1$ in~(g).
    Solid blue and short-dashed orange portions denote $q_{\on} > 0$ and $q_{\on} < 0$; black points mark sign changes and arrows indicate increasing $x$.
    Insets enlarge the near-origin structure; the pink sector in~(g) marks the phase range bounded by radial tangencies.%
  }
  \label{fig:asymmetric_bimodality}
\end{figure}

Panels~(a)--(d) of Fig.~\ref{fig:asymmetric_bimodality} map the smallest positive candidate coupling for purely odd repulsive coupling in two-component Cauchy and normal mixtures with centers $a_1 = -a$ and $a_2 = a$, using $\delta_1 = 1$ as the width unit.
Panels~(a) and~(b) vary the population asymmetry $\cDelta = \beta_2 - \beta_1$ at equal component widths, and panels~(c) and~(d) vary the width asymmetry $\eta = 1 - \lfrac{\delta_1}{\delta_2}$ at equal component weights.
The color represents the limiting scaled inverse coupling $\lfrac{\mu\gamma^2}{\varepsilon_{\on}}$ at $\alpha=\piup$, selected by the outermost negative-real intersection of the hodograph.
The geometric mode-splitting and winding-transition boundaries are generically distinct: the former requires $\fun{G'}{x_*}=\fun{G''}{x_*}=0$, whereas the latter requires $\fun{G'}{x_*}=\Hilbert{G'}{x_*}=0$.
For Cauchy components, the winding curves are $a=\lfrac{\delta_1}{2\sqrt{\beta_1\beta_2}}$ at equal widths and $a=\lfrac{\left(\delta_1+\delta_2\right)}{2}$ at equal weights.
The endpoint $\cDelta = 1$ is a single normalized component.
At $\eta \to 1-$ and fixed $a$, half the probability mass escapes to infinite width, so the pointwise response tends to half the narrow-component hodograph; $\eta = 1$ therefore represents a response limit rather than a normalized limiting density.

The geometric and winding boundaries meet tangentially.
At their contact, the same stationary point satisfies $\fun{G'}{x_*} = \fun{G''}{x_*} = \Hilbert{G'}{x_*} = 0$.
For Cauchy components with $\delta_1 = 1$, the contact occurs at $a = \sqrt{2}$ and $\cDelta = \lfrac{1}{\sqrt{2}}$ for equal widths, and at $a = \lfrac{\left(3 + \sqrt{3}\right)}{2}$ and $\eta = \sqrt{3} - 1$ for equal weights.
For the corresponding normal mixtures, numerical solution of the contact conditions gives $a \approx 1.44644$, $\cDelta \approx 0.536167$ and $a \approx 1.74401$, $\eta \approx 0.596158$, respectively.
Beyond these tangential contacts toward larger asymmetry, the intervening region contains two repulsive candidates despite having $W_+ = 1$, providing an explicit example of the mechanism discussed above.
The candidates coalesce on the upper portion of the geometric boundary, where $\Hilbert{G'}{x_*}>0$; on the corresponding winding-boundary segment, one candidate instead reaches $\fun{\mathcal B_+}{x_*}=0$ and its scaled coupling diverges.
The density minimum gives a destabilizing crossing and the secondary maximum a restabilizing crossing, but both regular branches are forward, $q_{\on}>0$.
At their coalescence the phase condition is nontransverse and the regular expansion is invalid.
The secondary maximum and the intervening minimum then form a stationary shoulder, so a nontransverse limiting candidate can exist on the geometric boundary without two distinct density maxima.

The selected normal-mixture hodographs in Fig.~\ref{fig:asymmetric_bimodality}(e)--(g) show explicitly how negative-real intersections differ from net winding.
At $a = 2$, the equal-width normal mixture has its winding transition at $\cDelta \approx 0.847423$.
The examples at $\cDelta = 0.82$ and $0.88$ in panels~(e) and~(f) lie on opposite sides of this boundary.
The former has $W_+ = 2$ and one finite negative-real intersection, whereas the latter has $W_+ = 1$ and two.
As the population asymmetry increases through the winding boundary, the secondary-maximum intersection passes through the origin from the positive to the negative real ray, adding a repulsive candidate although the net winding decreases.
In panel~(f), the loop intersects the negative real ray twice without surrounding the origin.

Panel~(g), at $\cDelta = 0.99$, lies beyond the geometric mode-splitting boundary $\cDelta \approx 0.973075$ and is unimodal, with $W_+ = 1$ and no purely odd repulsive candidate.
Its radial tangencies nevertheless delimit a range of coupling phases near $\alpha = -\piup$ for which the same ray has three intersections (approximately $-3.12006 < \alpha < -3.05343$ for this example).
As the coupling increases, these crossings first destabilize incoherence, then restore its stability, and finally destabilize it again.
At one boundary of this phase range, the two outer intersections coalesce at a radial tangency.
This reentrant linear-stability scenario for a unimodal density is analogous to those found in the noiseless Sakaguchi--Kuramoto model\cite{omelchenko_nonuniversal_2012,omelchenko_bifurcations_2013} and, for a two-scale unimodal density, at finite inertia and noise.\cite{komarov_synchronization_2014}
The maps thus illustrate both distinctions of the regular positive-mass broad-distribution regime: geometric multimodality is necessary but not sufficient for a candidate at $\alpha = \piup$ with finite scaled coupling (part of the bimodal region admits none), whereas $W_+ \geq 2$, when $W_+$ is defined, is sufficient for a finite negative-real intersection but not necessary (sufficiently asymmetric mixtures admit two such candidates already at $W_+ = 1$).
The regularity qualification is essential for the necessity statement; stationary shoulders and support-induced radial segments require separate treatment.

The direct connection between density extrema and real-axis crossings is specific to derivative-type onset hodographs.
It applies to the positive-mass broad-distribution limit and, at regular points of continuous sufficiently smooth densities, to the large-mass limit~\eqref{eq:large_mass_smooth_response} after the corresponding radial rescaling.
The cusp-and-loop mechanism itself is not so restricted: the inertia-free limiting hodograph, as well as the exact hodograph $\fun{C_1}{\cOmega}$ at any finite width and mass, can also fold into loops and yield several candidate frequencies for the same coupling phase, but their loops are not tied to density extrema through real-axis crossings.

\subsection{\label{subsec:weak_branch_direction}Weak-branch direction along the hodograph}

The two kinds of color-change point in Fig.~\ref{fig:broad_distribution_hodographs} correspond to the two degeneracies discussed in Sec.~\ref{sec:order_parameter}.
At a radial tangency (Sec.~\ref{subsec:incoherence_stability}), the numerator of Eq.~\eqref{eq:q_on} vanishes at any inertia and width; with a nonzero denominator, $q_{\on} = 0$, the nondegenerate square-root expansion fails, and two candidate roots are generically created or annihilated as the coupling phase or a distribution parameter varies---the local event at the boundary of the coupling-phase range spanned by the loop described above.

The vanishing denominator of Eq.~\eqref{eq:q_on} is the second type of degeneracy.
In general, it has no equally simple hodograph interpretation.
For fixed $\mu > 0$ in the broad-distribution limit, and away from zeros of $\fun{G}{x}$, Eq.~\eqref{eq:C3_broad_distribution} gives $\fun{C_3}{\omega_0 + \gamma x} \sim \lfrac{2\piup\fun{p_0}{\mu}\fun{G}{x}}{\gamma}$.
The leading cubic response is then positive and real.
At a regular point of the limiting hodograph, the denominator therefore vanishes when the tangent is horizontal.
Since $\Im\fun{\mathcal B_+'}{x} = \lfrac{\piup\fun{G''}{x}}{2}$, a regular \emph{horizontal tangency} occurs where $\fun{G''}{x} = 0$.
A simple zero is an ordinary inflection point of the frequency density.
If the horizontal tangency is not also radial, the cubic-order expression for $q_{\on}$ diverges and the nondegenerate square-root expansion must be replaced by a higher-order analysis.
If the horizontal and radial tangencies coincide, both the numerator and denominator vanish.
At the cusp discussed above, the tangent itself vanishes and this simultaneous degeneracy occurs in the limiting hodograph.

At a regular point away from radial and horizontal tangencies, one may write
\begin{gather*}
  \sign q_{\on} = -\fun{\sign}{\fun{\Im}{\fun{\mathcal B_+^*}{x}\fun{\mathcal B_+'}{x}}\fun{G''}{x}}\point
\end{gather*}
The first factor inside the sign is positive when the hodograph is traced counterclockwise and negative when it is traced clockwise.
On a segment where this direction does not change, the sign of $q_{\on}$ is therefore tied directly to the sign of $\fun{G''}{x}$ and reverses at every simple inflection point.
For the clockwise one-mode portions shown in Fig.~\ref{fig:broad_distribution_hodographs}, $q_{\on}$ has the same sign as $\fun{G''}{x}$.
At a zero of $\fun{G}{x}$, the leading cubic response vanishes and the sign of $q_{\on}$ is decided by the next terms of Eq.~\eqref{eq:C3_broad_distribution}.
At a nondegenerate double zero $x_0$ of $\fun{G}{x}$, both the leading and the first-derivative terms of Eq.~\eqref{eq:C3_broad_distribution} vanish.
Hence $\fun{C_3}{\omega_0 + \gamma x_0} = -\lfrac{\piup\fun{p_2}{\mu}\fun{G''}{x_0}}{\gamma^3} + \fun{\smallo}{\gamma^{-3}} > 0$ because $\fun{p_2}{\mu}<0$ for every $\mu > 0$ (see Appendix~\ref{appsec:broad_distribution_C3}).
Provided also that $\fun{\mathcal B_+}{x_0} \neq 0$ and $\fun{\Im}{\fun{\mathcal B_+^*}{x_0}\fun{\mathcal B_+'}{x_0}} \neq 0$, the sign rule above therefore extends to this point.
For the sinc-square density this concerns the negative-real crossings $\fun{\mathcal B_+}{\piup n} = -\lfrac{1}{\piup^2n^2}$, $n \neq 0$, which are mirror self-intersections of the pairs $\pm \piup n$ and carry the leading candidates for $\cos\alpha = -1$; there the hodograph is traced clockwise and $\fun{G''}{\piup n} > 0$, so $q_{\on} > 0$, in agreement with Fig.~\ref{fig:broad_distribution_hodographs}(q).

In the inertia-free broad-distribution limit, $\fun{C_3}{\cOmega}\sim\lfrac{\fun{\mathcal B_0''}{x}}{8\gamma^3}$, so the leading cubic denominator is proportional to $\fun{\Im}{\fun{\mathcal B_0'^*}{x}\fun{\mathcal B_0''}{x}}$.\cite{omelchenko_bifurcations_2013}
For a nonzero tangent, this quantity is the numerator of the signed hodograph curvature.
The cubic denominator therefore vanishes at points of zero hodograph curvature, rather than at inflection points of the density.
The branch direction cannot generally be inferred from $\fun{G''}{x}$ alone; at a regular symmetric center, symmetry reduces the criterion to $\sign q_{\on} = -\sign\fun{G''}{0}$.

A single Cauchy mode centered at $x = 0$ and having HWHM $\delta$ gives a useful benchmark.
Setting $K = 1$ in the Cauchy-mixture hodographs gives a circle for $\mathcal B_0^\cauchy$, identical in shape to the inertia-free single-frequency hodograph after radial rescaling, and a cardioid for $\mathcal B_+^\cauchy$.
The phase of $\mathcal B_0^\cauchy$ decreases monotonically from $\lfrac{\piup}{2}$ to $-\lfrac{\piup}{2}$, so every ray with $\abs{\alpha} < \lfrac{\piup}{2}$ crosses the circle once, transversally and clockwise, and $\fun{\Im}{\fun{\mathcal B_0'^*}{x}\fun{\mathcal B_0''}{x}} = -\lfrac{\delta}{2\left(\delta^2 + x^2\right)^3} < 0$.
Hence $q_{\on} > 0$: without inertia, the weak branch of a single Cauchy mode is forward for every admissible phase.\cite{sakaguchi_soluble_1986,pikovsky_dynamics_2015}
The cardioid has horizontal tangencies at $x = \pm\lfrac{\delta}{\sqrt{3}}$, corresponding to $\alpha = \pm\lfrac{\piup}{3}$.
Consequently, $q_{\on} < 0$ for $\cos\alpha > \lfrac{1}{2}$ and $q_{\on} > 0$ for $\cos\alpha < \lfrac{1}{2}$ along the finite candidate curve, with cubic degeneracies at $\cos\alpha = \lfrac{1}{2}$.
The negative real direction is reached only at the origin cusp and therefore gives no finite candidate.

A single normal mode provides a second benchmark.
Setting $y = \lfrac{x}{\sqrt{2}\,\delta}$ gives
\begin{gather*}
  \fun{\mathcal B_+^\normal}{x} = \frac{1 - \I\sqrt{\piup}\,y\fun{\wFaddeeva}{-y}}{2\delta^2} = \frac{1 - 2y\fun{\DawsonF}{y} - \I\sqrt{\piup}\,y\E^{-y^2}}{2\delta^2}\point
\end{gather*}
Up to scaling and reflection, this is the Nyquist curve of a Maxwellian plasma (Fig.~1 of Ref.~\onlinecite{penrose_electrostatic_1960}).
The same curve arises for identical rotators in the large-mass limit: for $\mu \to \infty$, the autocorrelation~\eqref{eq:free_rotator_correlation} reduces to $\E^{-\lfrac{t^2}{2\mu}}$ on the relevant time scale, and Eq.~\eqref{eq:linear_kernel_coherence} gives $\fun{\K{1}}{\nu} \to \lfrac{\left[1 + \I\sqrt{\piup}\,z\fun{\wFaddeeva}{z}\right]}{2}$ with $z = \nu\sqrt{\lfrac{\mu}{2}}$, so that the single-frequency hodograph coincides with $\delta^2\fun{\mathcal B_+^\normal}{x}$ at $x = \delta\sqrt{\mu}\left(\cOmega - \omega_0\right)$; the Maxwellian distribution of the thermal angular velocities, of standard deviation $\mu^{-\lfrac{1}{2}}$, then plays the part of the frequency density.
The horizontal tangencies occur at $x = \pm\delta$, again precisely at the inflection points of the density, and correspond to the critical angle
\begin{gather*}
  \alpha_\normal = \fun{\arccot}{\sqrt{\frac{2\E}{\piup}}\left[1 - \sqrt{2}\,\fun{\DawsonF}{\frac{1}{\sqrt{2}}}\right]} \approx 1.22343 \approx 70.1\degree\point
\end{gather*}
Thus, in the positive-mass broad-distribution limit, $q_{\on} < 0$ for $\cos\alpha > \cos\alpha_\normal$ and $q_{\on} > 0$ for $\cos\alpha < \cos\alpha_\normal$ along the finite candidate curve, and at $\cos\alpha = \cos\alpha_\normal$ the cubic-order expression is singular.
Without inertia, $\fun{\mathcal B_0^\normal}{x} = \lfrac{\sqrt{\piup}\,\fun{\wFaddeeva}{-y}}{2\sqrt{2}\,\delta}$ has a phase decreasing monotonically from $\lfrac{\piup}{2}$ to $-\lfrac{\piup}{2}$ and $\fun{\Im}{\fun{\mathcal B_0'^*}{x}\fun{\mathcal B_0''}{x}} = -\lfrac{\sqrt{\piup}\,\E^{-y^2}}{4\sqrt{2}\,\delta^5} < 0$, so, as for the Cauchy mode, the inertia-free weak branch of a single normal mode is forward for every admissible phase.

For the sinc-square density, the factorization above gives $\fun{\Im}{\fun{\mathcal B_+^*}{x}\fun{\mathcal B_+'}{x}} = -\abs{\fun{\mathcal B_+}{x}}^2 < 0$ away from hodograph zeros.
On the central-lobe arc $\abs{x} < \piup$, one has $\alpha = x$.
The first branch-direction boundaries are therefore $\alpha = \pm\alpha_{\sinc}$, where $\alpha_{\sinc} \approx 1.30308 \approx 74.7\degree$ is the smallest positive root of $\left(2x^2 - 3\right)\cos 2x - 4x \sin 2x + 3 = 0$.
The central-lobe branch is backward for $\abs{\alpha} < \alpha_{\sinc}$ and forward for $\alpha_{\sinc} < \abs{\alpha} < \piup$, with a cubic degeneracy at each boundary.
The side lobes supply further candidates and sign boundaries.

For the symmetric Cauchy pair $G_{a,\delta}^\cauchy$, the maximal phase half-width supporting a backward branch at the first loss of stability is obtained by maximizing the phase along the cubic-degeneracy boundary over the separation.
In the inertia-free broad-distribution limit, the resulting bound $\alpha_{\max,\cauchy}^{\left(0\right)} \approx 0.0821083 \approx 4.70\degree$ is the smaller positive solution of $\sin^2\alpha_{\max,\cauchy}^{\left(0\right)}\cos^6\alpha_{\max,\cauchy}^{\left(0\right)} = \lfrac{27}{4096}$, exactly matching the Cauchy-noise result\cite{kostin_synchronization_2023} for the inertia-free model.
The maximum occurs at $a \approx 0.687992\,\delta$ and $\abs{x} \approx 0.217973\,\delta$.
At finite width, with the component HWHM $\gamma\delta$ measured in the units of Sec.~\ref{sec:problem_statement}, numerical optimization of the exact inertia-free convolutions over the separation gives a half-width bounded between the two-atom value $\alpha_{\mathrm{at}} \approx 0.0390678 \approx 2.24\degree$ and $\alpha_{\max,\cauchy}^{\left(0\right)}$, approached as $\gamma\delta \to 0$ and $\gamma\delta \to \infty$, respectively.
The lower endpoint corresponds to two atoms at the frequencies $\pm d$ and is specified by
\begin{gather*}
  \alpha_{\mathrm{at}} = \arctan\max_{\lfrac{1}{2} < d^2 < 1} \frac{\cOmega_{\on}\left(1 + \cOmega_{\on}^2 - d^2\right)}{1 + \cOmega_{\on}^2 + d^2}, \\
  \begin{multlined}
    \cOmega_{\on}^6 + \left(8d^2 + 6\right)\cOmega_{\on}^4 + \left(5d^4 + 9d^2 + 9\right)\cOmega_{\on}^2 \\
    {}+ \left(d^2 - 1\right)\left(2d^2 - 1\right)\left(d^2 + 4\right) = 0,
  \end{multlined}
\end{gather*}
where $\cOmega_{\on} = \fun{\cOmega_{\on}}{d} > 0$ is the unique positive root of the second equation.
The interval endpoints $d^2 = \lfrac{1}{2}$ and $d^2 = 1$ are, respectively, the $\alpha = 0$ cubic-degeneracy and Bogdanov--Takens points of the symmetric two-atom model.\cite{bonilla_nonlinear_1992,crawford_amplitude_1994,acebron_kuramoto_2005}

For every fixed $\mu > 0$, the broad-distribution cubic boundary is instead determined by the inflection points $\fun{G''}{x} = 0$.
Maximizing $-\arg\fun{\mathcal B_+}{x}$ along the outer inflection branch gives $\alpha_{\max,\cauchy}^{\left(+\right)} = \arctan\sqrt{6} \approx 1.18320 \approx 67.8\degree$, attained at $a = \lfrac{\delta}{\sqrt{2}}$ and $\abs{x} = \sqrt{\lfrac{3}{2}}\,\delta$.
Thus, optimal separation increases the positive-mass half-width from $60\degree$ for a single Cauchy component to $67.8\degree$, and the inertia-free half-width from zero to $4.70\degree$.

For the symmetric normal pair $G_{a,\delta}^\normal$, numerical maximization over the separation gives the corresponding broad-distribution half-widths $\alpha_{\max,\normal}^{\left(0\right)} \approx 0.0971977 \approx 5.57\degree$ without inertia and $\alpha_{\max,\normal}^{\left(+\right)} \approx 1.36391 \approx 78.1\degree$ at any fixed $\mu>0$, again for a backward branch at the first loss of stability.
The maxima are attained on the cubic-degeneracy boundary at $\left(\lfrac{a}{\delta}, \lfrac{\abs{x}}{\delta}\right) \approx \left(1.08437, 0.335051\right)$ and $\left(1.01760, 1.93985\right)$, respectively.

\subsection{\label{subsec:nonsmooth_densities}Nonsmooth, compactly supported, and oscillatory densities}

The smooth-hodograph picture has several useful counterexamples.
Elementary shapes with a cusp, a jump, or an algebraic support-edge singularity include densities proportional to $\E^{-\abs{x}}$, $\sqrt{1-x^2}\fun{\Hv}{1-x^2}$, $\left(1-x^2\right)^{-\lfrac{1}{2}}\fun{\Hv}{1-x^2}$, and $\fun{\Hv}{1-x^2}$.
For such densities, $\fun{G'}{x}$ or $\fun{G''}{x}$ can be discontinuous, unbounded, or distributional, and the limiting hodograph can contain jumps, unbounded arcs, or finite real-axis segments rather than ordinary smooth tangencies.
These features require a singularity-specific asymptotic treatment or direct use of the original convolution.

Compact support changes the way the negative real direction is approached, even when the density and its first derivative vanish at the support edge.
For example, let $\fun{G}{x} = \left(\lfrac{15}{16}\right)\left(1-x^2\right)^2\fun{\Hv}{1-x^2}$.
Outside the support, $\fun{G'}{x} = 0$ and $\fun{\mathcal B_+}{x} = -\lfrac{\piup\Hilbert{G'}{x}}{2} < 0$, so the limiting hodograph runs along the negative real axis for $\abs{x} \geq 1$; direct evaluation gives $\fun{\mathcal B_+}{\pm1} = -\lfrac{5}{4}$.
If the broad-distribution limit is taken first, the finite candidate curve therefore approaches $\lfrac{\varepsilon_{\on}}{\mu\gamma^2} = \lfrac{4}{5}$ as $\alpha \to \pm\piup$, and at $\cos\alpha = -1$ the limiting hodograph provides a whole segment $\left(0, \lfrac{5}{4}\right]$ of scaled inverse couplings.
At every finite $\gamma$, however, the exact hodograph of this density has no finite candidate at $\cos\alpha = -1$, so the limits $\gamma \to \infty$ and $\alpha \to \pm\piup$ do not commute.
Indeed, for any symmetric density nonincreasing in $\abs{\omega}$, the exact hodograph crosses the real axis only at $\cOmega = 0$, and there $\fun{C_1}{0} > 0$.
To establish the first statement, use the oddness of $\Im\fun{\K{1}}{\nu}$ to write
\begin{gather*}
  \Im\fun{C_1}{\cOmega} = \int_0^{\infty} \left[\fun{g}{\cOmega + \nu} - \fun{g}{\cOmega - \nu}\right]\Im\fun{\K{1}}{\nu}\D{\nu}\point
\end{gather*}
For $\cOmega > 0$, the bracket is nonpositive and is strictly negative on a set of positive measure.
Since $\Im\fun{\K{1}}{\nu} \geq 0$ for $\nu > 0$ with at most isolated zeros (Sec.~\ref{subsec:linear_kernel}), it follows that $\Im\fun{C_1}{\cOmega} < 0$ for $\cOmega > 0$, and symmetry gives the opposite sign for $\cOmega < 0$.
The same folding argument was used previously for unimodal densities.\cite{gupta_nonequilibrium_2014,gupta_kuramoto_2014}

For $\mu > 0$ and $b > 0$, Fourier inversion gives
\begin{gather*}
  \fun{\mathcal A}{b} = \int_0^b \Re\fun{\K{1}}{\nu}\D{\nu} = \int_0^{\infty}\frac{\fun{\Kf{1}}{\xi}}{\xi}\fun{\sin}{b\xi}\D{\xi} > 0\point
\end{gather*}
Indeed, $\lfrac{\fun{\Kf{1}}{\xi}}{\xi}$ is positive and strictly decreasing for $\xi > 0$, so each positive half-period of the sine outweighs the following negative half-period.
Integration by parts then gives $\fun{C_1}{0} = -2\int_0^{\infty}\fun{\mathcal A}{b}\D{\fun{g}{b}} > 0$, with the integral understood in the Stieltjes sense for a nonsmooth monotone density.
For $\mu = 0$, center positivity follows directly from $\Re\fun{\K{1}}{\nu} > 0$.
At regular points, the large-mass limit at fixed width behaves analogously, with $\lfrac{\varepsilon_{\on}}{\mu}$ as the scaled coupling.

If the support is bounded on only one side, the same happens on one side only.
Consider the gamma density with shape parameter $3$, $\fun{G}{x} = \lfrac{\fun{\Hv}{x} x^2 \E^{-x}}{2}$, shown in Fig.~\ref{fig:broad_distribution_hodographs}(f) together with its limiting hodographs in Fig.~\ref{fig:broad_distribution_hodographs}(l) and (r).
For this distribution,
\begin{gather*}
  \fun{\mathcal B_0}{x} = \frac{\piup}{4} x^2 \E^{-x} \fun{\Hv}{x} + \frac{\I}{4}\left[1 + x - x^2\E^{-x}\fun{\Ei}{x}\right], \\
  \fun{\mathcal B_+}{x} = \frac{x - 1}{4} - \frac{x\left(x - 2\right)}{4} \E^{-x} \left[\fun{\Ei}{x} + \I\piup\fun{\Hv}{x}\right],
\end{gather*}
where $\fun{\Ei}{x} = -\pvint_{-x}^{\infty} \E^{-s} s^{-1} \D{s}$ is the exponential integral\cite{dlmf} with the products $x\fun{\Ei}{x}$ and $x^2\fun{\Ei}{x}$ understood as zero at $x = 0$.
In particular, $\fun{G}{0} = \fun{G'}{0} = 0$, $\Hilbert{G'}{0} = \lfrac{1}{2\piup}$, $\fun{\mathcal B_0}{0} = \lfrac{\I}{4}$, and $\fun{\mathcal B_+}{0} = -\lfrac{1}{4}$.
For $x < 0$, both $\fun{G}{x}$ and $\fun{G'}{x}$ vanish, so $\fun{\mathcal B_0}{x}$ runs along the positive imaginary axis and $\fun{\mathcal B_+}{x}$ along the negative real axis, from the origin, approached as $x \to -\infty$, to the support-edge values $\lfrac{\I}{4}$ and $-\lfrac{1}{4}$; these radial portions are drawn as dashed black segments in Fig.~\ref{fig:broad_distribution_hodographs}(l) and (r).
These portions are a singular limiting feature and carry no candidates.
Indeed, for every finite $\gamma$ and every $\cOmega$ to the left of the support, $\fun{g}{\cOmega - \nu} = 0$ for all $\nu > 0$, so that
\begin{gather*}
  \Im\fun{C_1}{\cOmega} = \int_0^{\infty} \fun{g}{\cOmega + \nu} \Im\fun{\K{1}}{\nu} \D{\nu} > 0,
\end{gather*}
because $\Im\fun{\K{1}}{\nu} \geq 0$ for $\nu > 0$ with at most isolated zeros (Sec.~\ref{subsec:linear_kernel}).
The exact hodograph therefore approaches the segment from the upper half-plane without reaching the negative real axis (for $\mu = 0$ it also stays strictly to the right of the imaginary axis), no candidate with $\sin\alpha = 0$ exists left of the support edge at any finite width, and the segments are left uncolored.
For $x > 0$, the positive-mass hodograph makes one clockwise turn from $-\lfrac{1}{4}$ through the mode value $\fun{\mathcal B_+}{2} = \lfrac{1}{4}$ and back to the origin along the negative real direction, so that $W_+ = 1$.
The limiting candidate has $\lfrac{\varepsilon_{\on}}{\mu\gamma^2} \to 4$ as $x \to 0+$ and $\alpha \to -\piup + 0$, but $\lfrac{\varepsilon_{\on}}{\mu\gamma^2} \to \infty$ as $x \to +\infty$ and $\alpha \to \piup - 0$.
Inside the support, the limiting hodograph crosses the real axis only at the mode; whether the exact response at finite $\gamma$ acquires an additional negative-real crossing close to the support edge is not decided by this argument and requires direct evaluation of the convolution.

For this distribution, $\fun{\Im}{\fun{\mathcal B_+^*}{x}\fun{\mathcal B_+'}{x}} = -\lfrac{\piup\E^{-x}}{8} < 0$ inside the support, so $\sign q_{\on} = \sign\fun{G''}{x}$.
The inflection points $x_\pm = 2 \pm \sqrt{2}$ therefore give the limiting boundaries $\alpha_{\Gamma,\pm} = -\arg\fun{\mathcal B_+}{x_\pm}$:
\begin{gather*}
  \alpha_{\Gamma,-}=-\piup+\fun{\arctan}{\frac{2\piup}{\E^{x_-}-2\fun{\Ei}{x_-}}}\approx-1.62539 \approx -93.1\degree, \\
  \alpha_{\Gamma,+}=\fun{\arctan}{\frac{2\piup}{\E^{x_+}-2\fun{\Ei}{x_+}}}\approx 0.990735 \approx 56.8\degree\point
\end{gather*}
The branch is backward for $\alpha_{\Gamma,-} < \alpha < \alpha_{\Gamma,+}$ and forward on the remaining portions of the finite candidate curve.
Both boundaries are cubic degeneracies.

An infinite sequence of modes whose side maxima or slopes do not decay sufficiently rapidly can, in addition, prevent the endpoint phase from settling, as in the sinc-square example.
These examples indicate that nonsmooth points and support edges are the places where the onset is most sensitive to the shape of the frequency distribution: a jump of $\fun{G'}{x}$, as for the Laplace density $\lfrac{\E^{-\abs{x}}}{2}$, produces a logarithmically unbounded arc of the limiting hodograph and hence an enhanced response, whereas a density whose curvature has a constant sign wherever $\fun{G}{x} > 0$, or everywhere except at a single point of discontinuous derivative, has no interior inflection points, so that all sign changes of $q_{\on}$ are confined to radial tangencies and to the singular point.
A systematic study of these classes lies outside the scope of the present work.

\subsection{\label{subsec:resolution}Resolution of multimodal features at finite width}

The hodographs in Fig.~\ref{fig:broad_distribution_hodographs} describe broad-distribution limits; several maxima in a density of arbitrary width do not automatically produce them, because the loops and additional candidate branches become pronounced only when the corresponding frequency features cease to be smoothed out by the linear response kernel.
A convenient heuristic frequency resolution is $\fun{w_{50\%}}{\mu}$, the full width at half-maximum of $\abs{\fun{\K{1}}{\nu}}^2$.
The approximation $w_{50\%} \approx 2\left(1 + 0.66\mu\right)^{-\lfrac{1}{2}}$ is exact at $\mu = 0$ and reproduces the $\lfrac{1}{\sqrt{\mu}}$ large-mass scaling, although not its exact leading coefficient.
Numerical comparison with widths computed from the exact linear kernel indicates a maximum relative error below $4\%$.
If a feature of the fixed shape $\fun{G}{x}$ has a dimensionless frequency scale $s > 0$, its scale in the original frequency variable is $\gamma s$, and its effect should become pronounced when $\gamma s$ is comparable with or larger than $\fun{w_{50\%}}{\mu}$.
Thus, the width required to reveal this particular structure is of order $\gamma_{\mathrm{res}} \sim \lfrac{\fun{w_{50\%}}{\mu}}{s}$.
This is not a sharp universal criterion because the crossover also depends on the component weights, overlap, and cancellations in the complex convolution.
Increasing the inertia lowers the required width because $\fun{w_{50\%}}{\mu}$ decreases as $\lfrac{1}{\sqrt{\mu}}$.
For an infinite hierarchy of modes whose separations or weights accumulate at zero, there is no single resolution threshold; each frequency scale has its own crossover.

\section{\label{sec:conclusions}Conclusions}

We have reduced the stationary onset problem for noisy inertial rotators to two response kernels that do not depend on the frequency distribution.
Their convolutions with the distribution determine the candidate synchronization frequencies and couplings, together with the direction of the emerging weak branch.
The hodograph of the linear response is a Nyquist plot: its intersections with the coupling-phase ray locate the marginal candidates, and its net clockwise turns about the inverse-coupling point count the unstable first-harmonic modes.
Under hypotheses (H1)--(H3), a forward branch at the first destabilizing crossing is locally stable, whereas a backward branch is unstable.

Every finite candidate satisfies $\varepsilon_{\on} \geq 2$, with equality only for identical frequencies at $\alpha = 0$.
Without inertia, the real part of the linear response is positive, so candidates exist only for attractive coupling, $\cos\alpha > 0$.
With inertia, candidates also occur for reactive and repulsive coupling phases, $-1 < \cos\alpha \leq 0$.
For purely odd repulsive coupling, $\cos\alpha = -1$, symmetric densities nonincreasing in $\abs{\omega}$ admit no candidates at any finite width and mass, while regular candidates in the positive-mass broad-distribution limit require at least two density maxima.
Multimodality is not sufficient, however: what matters is whether the hodograph reaches the negative real ray away from the origin.
The condition $W_+ \geq 2$, whenever $W_+$ is defined, guarantees such an intersection but is not necessary: asymmetric two-component mixtures can have two repulsive candidates already at $W_+ = 1$.
Which maxima are resolved depends on the width of the linear kernel, which shrinks as $\lfrac{1}{\sqrt{\mu}}$ at large mass, so inertia lowers the distribution width at which multimodal features take effect.

For regular broad-distribution candidates, the leading linear response is the analytic signal of the density without inertia and its derivative at any fixed positive inertia, with the respective coupling scales $\gamma$ and $\mu\gamma^2$.
For a symmetric density and purely odd coupling, the center test accordingly changes from the local rule $\sign q_{\on} = -\sign\fun{g''}{0}$ to the nonlocal rule $\sign q_{\on} = \sign\Hilbert{g'}{0}$.
In general, geometric mode splitting and reversal of the center response do not coincide: the first is controlled by the local curvature, the second by the whole density, and for symmetric Cauchy and normal pairs the reversal occurs at the larger separation.

The integrated cubic response is positive at every fixed $\mu > 0$, which gives $\sign q_{\on} = -\cos\alpha$ for regular broad-distribution candidates with purely odd coupling: purely odd attractive branches are backward in this limit, and purely odd repulsive branches are forward.
A branch that continues the forward single-frequency onset must therefore reverse its direction as the width grows if it persists into this regular regime.
For a broad symmetric density with a nondegenerate central maximum, the reversal mass is $\mu_* \sim -\lfrac{\fun{g''}{0}}{2\fun{g}{0}}$, that is, $\mu_* \sim \lfrac{1}{\gamma^2}$ for the Cauchy density with HWHM $\gamma$ and $\mu_* \sim \lfrac{1}{2\gamma^2}$ for the normal density with standard deviation $\gamma$.

The geometry also separates loss of phase transversality from cubic degeneracy.
The former is a radial tangency of the hodograph at any mass and width, whereas the latter, in the broad-distribution limits, is a point of zero hodograph curvature without inertia and a horizontal tangency, that is, an inflection point of the density, at fixed positive inertia.
The consequences are visible already for unimodal shapes: without inertia, a single Cauchy or normal mode has a forward weak branch for every admissible coupling phase, whereas at fixed positive inertia the branch is backward for $\abs{\alpha} < \lfrac{\piup}{3}$ and $\abs{\alpha} < \alpha_\normal \approx 70.1\degree$, respectively.
Splitting the density into a symmetric Cauchy pair with optimal separation widens the backward range at the first instability from zero to $\alpha_{\max,\cauchy}^{\left(0\right)} \approx 4.70\degree$ without inertia and from $\lfrac{\piup}{3}$ to $\alpha_{\max,\cauchy}^{\left(+\right)} = \arctan\sqrt{6} \approx 67.8\degree$ at fixed positive inertia.
The corresponding normal-pair half-widths are $5.57\degree$ and $78.1\degree$, respectively.
These values are specific to the shapes considered rather than universal bounds; other shapes give other ranges, which for asymmetric densities need not be symmetric in $\alpha$.
The jump at arbitrarily small positive inertia reflects the nonuniformity of the broad-distribution limit in the mass.

The stationary theory leaves several questions open.
It does not decide whether a backward branch leads to hysteresis or to nonstationary states, it does not resolve the competition of simultaneously critical modes, and the spectral-gap hypothesis (H3) has to be verified for each distribution, phase lag, and mass.
The absence of real zeros of both kernels and the monotonicity of their phases at positive mass are numerical observations that still await proof.
The small- and large-mass asymptotics of the kernels and the dependence of the onset on inertia at a fixed frequency distribution are the subject of a separate study.

\begin{acknowledgments}
The Russian Science Foundation supported this work (Project No.~22-12-00348).
\end{acknowledgments}

\section*{Data Availability Statement}

The data that support the findings of this study are available from the corresponding author upon reasonable request.

\appendix

\section{\label{appsec:representations_of_the_first-order_perturbation}Representations of the linear kernel}

\subsection{Series and special-function representations}

After expanding the real exponential in Eq.~\eqref{eq:first_order_main_fourier} and collecting terms, we obtain
\begin{gather}
  \label{eq:first_order_series_fourier_poles}
  \fun{\Kf{1}}{\xi}=\frac{\fun{\Hv}{\xi}\E^\mu}{2}\sum_{n=0}^{\infty}\frac{\left(\mu+n\right)\left(-\mu\right)^n}{\mu n!}\E^{-\left(1+\lfrac{n}{\mu}\right)\xi}\point
\end{gather}
For $\mu>0$, Fourier inversion gives
\begin{gather}
  \label{eq:first_order_series_poles}
  \fun{\K{1}}{\nu}=\frac{\E^\mu}{2}\sum_{n=0}^{\infty}\frac{\left(\mu+n\right)\left(-\mu\right)^n}{n!\left(\mu-\I\mu\nu+n\right)}\point
\end{gather}
For every fixed $\mu>0$, Eq.~\eqref{eq:first_order_series_poles} converges absolutely and uniformly for real $\nu$, since the magnitude of $\lfrac{\left(\mu+n\right)}{\left(\mu-\I\mu\nu+n\right)}$ does not exceed unity.
Its poles lie at $\nu=-\I\left(1+\lfrac{n}{\mu}\right)$.
Termwise convolution is therefore justified for any normalized frequency distribution.

The integral~\eqref{eq:recursive_integral} can be reduced to the defining integral for the incomplete gamma function $\fun{\gammaup}{a, z} = \int_0^z \zeta^{a - 1} \E^{-\zeta} \D{\zeta}$,\cite{dlmf}
\begin{multline*}
  \fun{\K{1}}{\nu} = \frac 12 \left[1 + \frac{\I\mu\nu \E^{\mu}}{\mu^{\mu  - \I\mu\nu}} \fun{\gammaup}{\mu - \I\mu\nu, \mu}\right] \\
  {}= \frac 1{2\left(1 - \I\nu\right)} \left[1 + \frac{\I\nu \E^{\mu}}{\mu^{\mu - \I\mu\nu}} \fun{\gammaup}{\mu - \I\mu\nu + 1, \mu}\right]\point 
\end{multline*}
The same function appears in earlier dispersion relations.\cite{acebron_synchronization_2000}
Another class of representations involves the Kummer confluent hypergeometric function $\KummerF{a}{b}{z}$ and the associated hypergeometric series.\cite{dlmf}
One can obtain such representations using the relations $\fun{\gammaup}{a, z} = a^{-1} z^a \E^{-z} \KummerF{1}{1 + a}{z} = a^{-1} z^a \KummerF{a}{1 + a}{-z}$.
Alternatively, one may expand the exponential in the integrand of Eq.~\eqref{eq:recursive_integral} into a Taylor series or start from the pole expansion~\eqref{eq:first_order_series_poles},
\begin{align*}
  \fun{\K{1}}{\nu} &= \frac{\mu \E^{\mu}}2 \sum_{n = 0}^{\infty} \frac{\left(-\mu\right)^n}{n!\left(\mu - \I\mu\nu + n\right)\left(\mu - \I\mu\nu + n + 1\right)} \\
  {}&= \frac 12 + \frac{\I\mu\nu\E^{\mu}}2 \sum_{n = 0}^{\infty} \frac 1{\mu - \I\mu\nu + n} \frac{\left(-\mu\right)^n}{n!} \\
  {}&= \frac 12 + \frac{\I\nu\E^{\mu}}{2\left(1 - \I\nu\right)} \KummerF{\mu - \I\mu\nu}{\mu - \I\mu\nu + 1}{-\mu} \\
  {}&= \frac 12 + \frac{\I\nu}{2\left(1 - \I\nu\right)} \sum_{n = 0}^{\infty} \frac{\mu^n}{\left(\mu - \I\mu\nu + 1\right)_n} \\
  {}&= \frac 12 + \frac{\I\nu}{2\left(1 - \I\nu\right)} \KummerF{1}{\mu - \I\mu\nu + 1}{\mu},
\end{align*}
where $\left(a\right)_n = \lfrac{\fun{\Gamma}{a + n}}{\fun{\Gamma}{a}}$ denotes the Pochhammer symbol and $\fun{\Gamma}{z}$ is the gamma function.\cite{dlmf}

For fixed $\mu > 0$, repeated endpoint integration by parts using Eq.~\eqref{eq:linear_spectrum_origin_expansion} gives
\begin{multline*}
  \fun{\K{1}}{\nu} = -\frac{1}{2\mu\nu^2} \twolineleftright{[}{]}{1 - \frac{\I}{\mu\nu} + \frac{3\mu - 1}{\mu^2\nu^2} - \frac{\I\left(10\mu - 1\right)}{\mu^3\nu^3}}%
  {{} + \frac{1 - 25\mu + 15\mu^2}{\mu^4\nu^4} + \fun{\bigO}{\nu^{-5}}}
\end{multline*}
as $\nu \to +\infty$.
The corresponding principal phase satisfies
\begin{gather*}
  \arg\fun{\K{1}}{\nu} = \piup - \frac{1}{\mu\nu} + \frac{1 - 21\mu}{3\mu^3\nu^3} + \fun{\bigO}{\nu^{-5}}\point
\end{gather*}

\subsection{Exact linear response for Cauchy mixtures and the sinc-square density}

For two of the shapes used in Sec.~\ref{sec:uni_multimodal_distributions}, the exact linear response at finite width follows in closed form from the representations above.

For the Cauchy component $g=L_{\gamma,\omega_0}$, the one-sided spectrum~\eqref{eq:first_order_main_fourier} gives
\begin{align}
  \fun{C_1}{\cOmega} &= \fun{\K{1}}{\omega_0-\cOmega+\I\gamma} \notag \\
  &= \frac{\mu}{2U_\cauchy\left(U_\cauchy+1\right)}\KummerF{2}{U_\cauchy+2}{\mu},
  \label{eq:C1_cauchy_exact}
\end{align}
where $U_\cauchy=\mu\left[1+\gamma+\I\left(\cOmega-\omega_0\right)\right]$.
The special-function expression assumes $\mu>0$, whereas the complex-detuning identity also holds at $\mu=0$.
For the scaled family~\eqref{eq:scaled_family} with the mixture shape~\eqref{eq:cauchy_mixture}, the corresponding response is $\fun{C_1}{\cOmega}=\sum_{m=1}^{K}\beta_m\fun{\K{1}}{\omega_0+\gamma a_m-\cOmega+\I\gamma\delta_m}$; by linearity, signed mixtures\cite{pazo_existence_2009} are also covered.
For $\mu>0$, the cubic spectrum has a negative-half-line contribution, so the complex-shift identity~\eqref{eq:C1_cauchy_exact} does not extend to the full cubic kernel.

For the sinc-square shape in Fig.~\ref{fig:broad_distribution_hodographs}(e), the triangular characteristic function $G_{\cXi}=\left(1-\lfrac{\abs{\cXi}}{2}\right)\fun{\Hv}{2-\abs{\cXi}}$ restricts the linear convolution to $0\leq\xi\leq\lfrac{2}{\gamma}$.
Termwise integration of Eq.~\eqref{eq:first_order_series_fourier_poles} gives, for $\mu>0$,
\begin{multline*}
  \fun{C_1}{\cOmega}=\fun{\K{1}}{\omega_0-\cOmega} \\
  {}-\frac{\mu\gamma\E^\mu}{4}\left[\fun{\mathcal S_{\sinc}}{\mu,U,-\mu}-\vartheta^U\fun{\mathcal S_{\sinc}}{\mu,U,-\mu\vartheta}\right],
\end{multline*}
where $\sigma=1+\I\left(\cOmega-\omega_0\right)$, $U=\mu\sigma$, and $\vartheta=\E^{-\lfrac{2}{\mu\gamma}}$, with $\vartheta^U$ evaluated using the real logarithm of $\vartheta$.
The auxiliary function is
\begin{multline*}
  \fun{\mathcal S_{\sinc}}{\mu,U,z}=\frac{1}{U}\KummerF{U}{U+1}{z} \\
  {}+\frac{\mu-U}{U^2}\HypergeometricPFQ{2}{2}{U,U}{U+1,U+1}{z}\point
\end{multline*}
At $\mu=0$, direct integration gives $\fun{C_1}{\cOmega}=\lfrac{1}{2\sigma}-\lfrac{\gamma\left(1-\E^{-\lfrac{2\sigma}{\gamma}}\right)}{4\sigma^2}$.

\subsection{\label{appsec:kubo_derivation}Kubo-formula derivation of the linear spectrum}

We use the standard linear-response formalism.\cite{risken_fokker-planck_1996}
For $\mu > 0$, let $L_0$ denote the Fokker--Planck operator of the free rotator, so that the time-dependent counterpart of Eq.~\eqref{eq:fokker-planck} reads $\lfrac{\partial P}{\partial t} = L_0 P + A\mathop{\lfrac{\partial}{\partial u}}\left[\fun{\sin}{\theta - \alpha}P\right]$.
Writing $P = P_0 + A P_1 + \cdots$, with $P_0$ the $\theta$-independent Maxwellian of Sec.~\ref{subsec:general_equations}, gives $P_1 = \int_0^{\infty}\E^{L_0 t}\mathop{\lfrac{\partial}{\partial u}}\left[\fun{\sin}{\theta - \alpha}P_0\right]\D{t}$.
Since $\lfrac{\partial P_0}{\partial u} = -\lfrac{\left(u - \mu\nu\right)P_0}{\mu}$, Eq.~\eqref{eq:subgroup_order_parameter_asymptotics} expresses the linear kernel as a time integral of a correlation function of the stationary free process,
\begin{gather*}
  \E^{\I\alpha}\fun{\K{1}}{\nu} = -\frac{1}{\mu}\int_0^{\infty}\left\langle \E^{\I\fun{\theta}{t}}\fun{\sin}{\fun{\theta}{0} - \alpha}\left[\fun{u}{0} - \mu\nu\right]\right\rangle\D{t}\point
\end{gather*}
For this process, $\fun{\theta}{0}$ is uniformly distributed and independent of the zero-mean Gaussian pair $\fun{u}{0} - \mu\nu$ and the unwrapped phase increment $\fun{\theta}{t} - \fun{\theta}{0} - \nu t$, whose covariance is $\mu\left(1 - \E^{-\lfrac{t}{\mu}}\right)$, the variance of the second member being $2t - 2\mu\left(1 - \E^{-\lfrac{t}{\mu}}\right)$.
Averaging over $\fun{\theta}{0}$ and using $\left\langle Y\E^{\I X}\right\rangle = \I\left\langle XY\right\rangle\left\langle\E^{\I X}\right\rangle$ for jointly Gaussian zero-mean $X$ and $Y$, one obtains
\begin{gather*}
  \fun{\K{1}}{\nu} = \frac{1}{2}\int_0^{\infty}\E^{\I\nu t}\left(1 - \E^{-\lfrac{t}{\mu}}\right)\E^{\mu\left(1 - \E^{-\lfrac{t}{\mu}}\right) - t}\D{t},
\end{gather*}
which is the inverse Fourier representation of Eq.~\eqref{eq:first_order_main_fourier}, with the time lag $t$ as the spectral variable $\xi$.
The limit $\mu \to 0+$ recovers Eq.~\eqref{eq:linear_massless_kernel}.

\section{\label{appsec:representations_of_the_third-order_perturbation}Representations of the cubic kernel}

Here we derive integral representations for the cubic kernel $\fun{\K{3}}{\nu}$ and its Fourier transform $\fun{\Kf{3}}{\xi}$.
Sequential application of the recursion~\eqref{eq:recursive_integral} gives $\fun{\K{3}}{\nu}$ as a sum of three triple integrals,
\begin{widetext}
\begin{multline}
  \label{appeq:third_order_triple_integral}
  \fun{\K{3}}{\nu} = \frac{\mu^3 \E^{2\mu}}{8} \left[
  \int_0^1 \int_0^{\tau - 1} \int_0^{\upsilon - 1} \E^{\mu\left(\varsigma - \upsilon - \tau\right)} \left(1 + \frac 1{\varsigma}\right) \left(1 - \frac 1{\tau}\right) \left(\frac{\varsigma\tau}{\upsilon - 1}\right)^{\mu} \left(\frac{\left(\upsilon - 1\right)\tau}{\varsigma}\right)^{-\I\mu\nu} \D{\varsigma} \D{\upsilon} \D{\tau} \vphantom{\left(\frac{\varsigma\upsilon^4\tau}{\left(\upsilon - 1\right)\left(\tau + 1\right)^4}\right)^{\mu}} \right. \\
  {}+ \int_0^1 \int_0^{\tau - 1} \int_0^{\upsilon + 1} \E^{\mu\left(-\varsigma + \upsilon - \tau\right)} \left(1 - \frac 1{\varsigma}\right) \left(1 - \frac 1{\tau}\right) \left(\frac{\varsigma\tau}{\upsilon + 1}\right)^{\mu - \I\mu\nu} \D{\varsigma} \D{\upsilon} \D{\tau} \\
  \left. {}+ \int_0^1 \int_0^{\tau + 1} \int_0^{\upsilon - 1} \E^{\mu\left(-\varsigma - \upsilon + \tau\right)} \left(1 - \frac 1{\varsigma}\right) \left(1 - \frac 2{\upsilon}\right) \left(1 - \frac 1{\tau}\right) \left(\frac{\varsigma\upsilon^4\tau}{\left(\upsilon - 1\right)\left(\tau + 1\right)^4}\right)^{\mu} \left(\frac{\varsigma\upsilon^2\tau}{\left(\upsilon - 1\right)\left(\tau + 1\right)^2}\right)^{-\I\mu\nu} \D{\varsigma} \D{\upsilon} \D{\tau}
  \right]\point
\end{multline}
\end{widetext}
The three integrals in Eq.~\eqref{appeq:third_order_triple_integral} correspond, in the order of appearance, to the three routes $\left(0, 0\right) \rightarrow \left(1, 1\right) \rightarrow \left(2, 0\right) \rightarrow \left(3, -1\right)$, $\left(0, 0\right) \rightarrow \left(1, -1\right) \rightarrow \left(2, 0\right) \rightarrow \left(3, -1\right)$, and $\left(0, 0\right) \rightarrow \left(1, -1\right) \rightarrow \left(2, -2\right) \rightarrow \left(3, -1\right)$ shown in Fig.~\ref{fig:recursion_schematic}(a).

As for the linear kernel, Fourier transformation of Eq.~\eqref{appeq:third_order_triple_integral} with respect to $\nu$ produces a Dirac delta function in the integrand and eliminates the innermost integral; taking the next integral results in $\fun{\Kf{3}}{\xi} = \fun{D_1}{\xi} + \fun{D_2}{\xi} + \fun{D_3}{\xi}$ with
\begin{gather}
  \label{appeq:third_order_fourier_direct}
  \begin{multlined}
    \fun{D_1}{\xi} = \frac{\mu^2 \E^{2\mu} a^{\mu}}{8} \int_0^{\fun{\min}{1,a^{-1}}} \tau^{2\mu - 1} \left(1 - \tau\right)^2 \E^{-\mu\left(a + 1\right)\tau} \\
    {}\times \int_0^1 \E^{\mu\left(1 - a\tau\right) \left(1 - \tau\right) u} \left[1 - a\tau - a\tau\left(1 - \tau\right)u\right] \D{u} \D{\tau},
  \end{multlined} \\
  \begin{multlined}
    \fun{D_2}{\xi} = -\frac{\fun{\Hv}{\xi} \mu^2\E^{2\mu}}{8 a^{\mu}} \int_{a^{-1}}^1 \frac{\left(1 - \tau\right)^2}{\tau} \E^{-\mu \left(\tau + \lfrac{1}{a\tau}\right)} \\
    {}\times \int_0^1 \E^{-\mu \left(1 - \lfrac{1}{a\tau}\right)\left(1 - \tau\right)u} \left[1 - \frac 1{a\tau} + \frac{1 - \tau}{a\tau} u\right] \D{u} \D{\tau},
  \end{multlined}\notag \\
  \begin{multlined}
    \fun{D_3}{\xi} = \frac{\fun{\Hv}{\xi} \mu^2\E^{2\mu}}{16 a^{2\mu}} \\
    {}\times \iint\limits_{\substack{0 \leq \varsigma, \tau \leq 1\\\varsigma\tau > a^{-1}}} \left(\varsigma\tau\right)^{-\mu - 1} \E^{\mu\left[-\left(\varsigma + 1\right)
    \left(\tau + 1\right)\rho + \varsigma + \tau\right]} \\
    {}\times \left(\tau - 1\right) \left[\rho\left(\tau + 1\right) - 2\right] \left[\varsigma\rho\left(\tau + 1\right) - \varsigma - 1\right] \D{\varsigma} \D{\tau}
  \end{multlined}\notag
\end{gather}
and $a = \E^{\lfrac{\xi}{\mu}}$, $\rho = \left(a\varsigma\tau\right)^{-\lfrac{1}{2}}$.
The inner integrals over $u$ in $\fun{D_{1,2}}{\xi}$ are elementary, but the resulting expressions are inconvenient for practical use.

A neater integral representation can be obtained with the following trick.
First, we normalize the integration regions in Eq.~\eqref{appeq:third_order_triple_integral} to the unit cube by a linear variable transformation.
Writing the new unit-cube variables as $\left(s, v, t\right)$, we can express the successive rescalings for the three paths as, respectively,
\begin{gather*}
  \tau = t, \quad \upsilon = \left(t - 1\right) v, \quad \varsigma = \left[\left(t - 1\right) v - 1\right] s, \\
  \tau = t, \quad \upsilon = \left(t - 1\right) v, \quad \varsigma = \left[\left(t - 1\right) v + 1\right] s,\\
  \tau = t, \quad \upsilon = \left(t + 1\right) v, \quad \varsigma= \left[\left(t + 1\right) v - 1\right] s,
\end{gather*}
where $0 \leq s, v, t \leq 1$.
Afterward, we rename the unit-cube variables back to $\left(\varsigma, \upsilon, \tau\right)$ and obtain
\begin{widetext}
\begin{multline*}
  \fun{\K{3}}{\nu} = \frac{\mu^3 \E^{2\mu}}{8} \left[
  \int_0^1 \int_0^1 \int_0^1 \E^{\mu\left[\left(\varsigma - 1\right)\left(\tau - 1\right)\upsilon - \varsigma - \tau\right]} \left(\tau - 1\right)^2 \left(\varsigma\upsilon\tau - \varsigma\upsilon - \varsigma + 1\right) \left(\varsigma\tau\right)^{\mu - 1} \left(\frac{\tau}{\varsigma}\right)^{-\I\mu\nu} \D{\varsigma} \D{\upsilon} \D{\tau} \right. \\
  {}+ \int_0^1 \int_0^1 \int_0^1 \E^{\mu\left[-\left(\varsigma - 1\right)\left(\tau - 1\right)\upsilon - \varsigma - \tau\right]} \left(\tau - 1\right)^2 \left(\varsigma\upsilon\tau - \varsigma\upsilon + \varsigma - 1\right) \left(\varsigma\tau\right)^{\mu - 1} \left(\varsigma\tau\right)^{-\I\mu\nu} \D{\varsigma} \D{\upsilon} \D{\tau} \\
  \left. {}+ \int_0^1 \int_0^1 \int_0^1 \E^{\mu\left[-\left(\varsigma + 1\right)\left(\tau + 1\right)\upsilon + \varsigma + \tau\right]} \upsilon^3 \left(\tau - 1\right) \left(\upsilon\tau + \upsilon - 2\right) \left(\varsigma\upsilon\tau + \varsigma\upsilon - \varsigma - 1\right) \left(\varsigma\upsilon^4\tau\right)^{\mu - 1} \left(\varsigma\upsilon^2\tau\right)^{-\I\mu\nu} \D{\varsigma} \D{\upsilon} \D{\tau}
  \vphantom{\left(\frac{\tau}{\varsigma}\right)^{-\I\mu\nu}} \right]\point
\end{multline*}
\end{widetext}
Second, we introduce an independent phantom frequency $\nu_j$ at each step of recursion,
\begin{multline*}
  \fun{b_{j, l}}{\kappa, \nu_1, \ldots, \nu_j} \\
  {}= \frac{\mu}{2} \int_0^{\kappa - l} \E^{l\mu \left(\tau - \kappa + l\right)} \left(1 + \frac{l}{\tau}\right) \left(\frac{\tau}{\kappa - l}\right)^{l\mu\left(l +\I\nu_j\right)} \\
  {}\times \left[\fun{b_{j - 1, l - 1}}{\tau + l, \nu_1, \ldots, \nu_{j - 1}} \vphantom{- \fun{b_{j - 1, l + 1}}{\tau + l, \nu_1, \ldots, \nu_{j - 1}}}\right. \\
  \left.\vphantom{\fun{b_{j - 1, l - 1}}{\tau + l, \nu_1, \ldots, \nu_{j - 1}}} - \fun{b_{j - 1, l + 1}}{\tau + l, \nu_1, \ldots, \nu_{j - 1}}\right] \D{\tau},
\end{multline*}
with $\fun{b_{j, l}}{\kappa, \nu} \equiv \fun{b_{j, l}}{\kappa, \nu_1 = \nu, \ldots, \nu_j = \nu}$.
Accordingly, we make the substitutions
\begin{gather*}
  \left(\frac{\tau}{\varsigma}\right)^{-\I\mu\nu} \mapsto \tau^{-\I\mu\nu_3} \varsigma^{\I\mu\nu_1}, \quad
  \left(\varsigma\tau\right)^{-\I\mu\nu} \mapsto \tau^{-\I\mu\nu_3} \varsigma^{-\I\mu\nu_1}, \\
  \left(\varsigma\upsilon^2\tau\right)^{-\I\mu\nu} \mapsto \tau^{-\I\mu\nu_3} \upsilon^{-2\I\mu\nu_2} \varsigma^{-\I\mu\nu_1},
\end{gather*}
and only then perform the triple Fourier transform with respect to $\nu_1$, $\nu_2$, and $\nu_3$,
\begin{multline}
  \label{appeq:triple_fourier_definition}
  \fun{\tilde{b}_{3, -1}}{0, x, y, z} = \frac 1{8\piup^3} \int_{-\infty}^{\infty} \D{\nu_1} \int_{-\infty}^{\infty} \D{\nu_2} \int_{-\infty}^{\infty} \D{\nu_3} \\
  {}\times \fun{b_{3, -1}}{0, \nu_1, \nu_2, \nu_3}\, \E^{-\I\left(\nu_1 x + \nu_2 y + \nu_3 z\right)}\point
\end{multline}
On setting $\nu_1 = \nu_2 = \nu_3 = \nu$, the conjugate Fourier variable is $x + y + z$, so the spectrum is the convolution
\begin{multline}
  \label{appeq:fourier_convolution}
  \fun{\Kf{3}}{\xi} = \int_{-\infty}^{\infty} \D{x} \int_{-\infty}^{\infty} \D{y} \int_{-\infty}^{\infty} \D{z} \\
  {}\times \fun{\tilde{b}_{3, -1}}{0, x, y, z}\, \fun{\deltaup}{\xi - x - y - z}\point
\end{multline}
Evaluating the integral~\eqref{appeq:triple_fourier_definition} amounts to imposing the delta-function constraints
\begin{gather*}
  \varsigma = \E^{\lfrac{x}{\mu}}, \quad \tau = \E^{-\lfrac{z}{\mu}} \qquad \text{ for the first path}; \\
  \varsigma = \E^{-\lfrac{x}{\mu}}, \quad \tau = \E^{-\lfrac{z}{\mu}} \qquad \text{ for the second path};\\
  \varsigma = \E^{-\lfrac{x}{\mu}}, \quad \upsilon=\E^{-\lfrac{y}{2\mu}}, \quad \tau=\E^{-\lfrac{z}{\mu}} \qquad\text{ for the third path}\point
\end{gather*}
The corresponding delta-function Jacobian factors are $\lfrac{\varsigma\tau}{\mu^2}$, $\lfrac{\varsigma\tau}{\mu^2}$, and $\lfrac{\varsigma\upsilon\tau}{2\mu^3}$, respectively.
Integration gives the combined expression~\eqref{appeq:triple_fourier_combined} below.
In its first term, $x < 0$ and $x > 0$ correspond to the first and second routes in Eq.~\eqref{appeq:third_order_triple_integral}; its second term corresponds to the third route.
The Fourier transforms involving $\fun{\deltaup}{y}$ are understood in the sense of tempered distributions.
The first route can have either sign, whereas the other two are negative.
The first route is the only one contributing to Eq.~\eqref{appeq:fourier_convolution} at $\xi\leq0$ and therefore supplies the leading cubic response in the broad-distribution limit for smooth finite-width densities, at fixed positive mass and regular scaled frequencies where the limiting density is positive.
Conversely, in the narrow-distribution limit at fixed mass and purely odd attractive coupling, along the candidate $\cOmega_{\on}\to\omega_0$, the third route supplies the leading value $\fun{C_3}{\cOmega_{\on}}\to-\lfrac1{16}$.
In this limit, the contributions of the first two routes cancel at zero subgroup detuning.
Explicitly,
\begin{widetext}
\begin{multline}
  \label{appeq:triple_fourier_combined}
  \fun{\tilde{b}_{3, -1}}{0, x, y, z} = -\fun{\deltaup}{y} \fun{\Hv}{z} \frac{\E^{2\mu}}{8} \E^{-\abs{x} - z} \left(1 - \E^{-\lfrac{z}{\mu}}\right) \E^{-\mu\left(\E^{-\lfrac{\abs{x}}{\mu}} + \E^{-\lfrac{z}{\mu}}\right)} \\
  {}\times \left[1 + \frac 1{4\mu \sinh^2\frac{x}{2\mu}} - \left(1 + \frac 1{4\mu \sinh^2\frac{x}{2\mu}} - \fun{\sign}{x} \frac{1 - \E^{-\lfrac{z}{\mu}}}{1 - \E^{\lfrac{\abs{x}}{\mu}}}\right) \E^{-\fun{\sign}{x} \mu\left(1 - \E^{-\lfrac{\abs{x}}{\mu}}\right)\left(1 - \E^{-\lfrac{z}{\mu}}\right)}\right] \\
  {}- \fun{\Hv}{x} \fun{\Hv}{y} \fun{\Hv}{z} \frac{\E^{2\mu}}{16} \E^{-x - 2y - z} \left(1 - \E^{-\lfrac{z}{\mu}}\right) \left(2 - \E^{-\lfrac{y}{2\mu}} - \E^{-\lfrac{y}{2\mu} - \lfrac{z}{\mu}}\right) \left(1 + \E^{-\lfrac{x}{\mu}} - \E^{-\lfrac{x}{\mu} - \lfrac{y}{2\mu}} - \E^{-\lfrac{x}{\mu} - \lfrac{y}{2\mu} - \lfrac{z}{\mu}}\right) \\
  {}\times \E^{\mu\left(\E^{-\lfrac{x}{\mu}} + \E^{-\lfrac{z}{\mu}}\right)} \E^{-\mu \E^{-\lfrac{y}{2\mu}} \left(1 + \E^{-\lfrac{x}{\mu}}\right)\left(1 + \E^{-\lfrac{z}{\mu}}\right)}
\end{multline}
and, evaluating the convolution~\eqref{appeq:fourier_convolution},
\begin{multline}
  \label{appeq:third_order_fourier_final}
  \fun{\Kf{3}}{\xi} = -\frac{\E^{2\mu}}{8} \int_0^{\infty} \E^{-\abs{\xi - z} - z} \left(1 - \E^{-\lfrac{z}{\mu}}\right) \E^{-\mu\left(\E^{-\lfrac{\abs{\xi - z}}{\mu}} + \E^{-\lfrac{z}{\mu}}\right)} \left[1 + \frac 1{4\mu \sinh^2\frac{\xi - z}{2\mu}} \vphantom{\left(1 + \frac 1{4\mu \sinh^2\frac{\xi - z}{2\mu}}\right)} \right. \\
  \left.{}- \left(1 + \frac 1{4\mu \sinh^2\frac{\xi - z}{2\mu}} - \fun{\sign}{\xi - z} \frac{1 - \E^{-\lfrac{z}{\mu}}}{1 - \E^{\lfrac{\abs{\xi - z}}{\mu}}}\right) \E^{-\fun{\sign}{\xi - z} \mu\left(1 - \E^{-\lfrac{\abs{\xi - z}}{\mu}}\right)\left(1 - \E^{-\lfrac{z}{\mu}}\right)}\right] \D{z} \\
  {}- \frac{\fun{\Hv}{\xi}\E^{2\mu - 2\xi}}{4} \int_0^{\xi} \D{z} \int_0^{\xi - z} \D{x} \E^{x + z} \left(1 - \E^{-\lfrac{z}{\mu}}\right) \left(\E^{-\lfrac{x}{2\mu}} - \E^{-\lfrac{\xi}{2\mu}} \cosh\frac{z}{2\mu}\right) \left(\cosh\frac{x}{2\mu} - \E^{-\lfrac{\xi}{2\mu}} \cosh\frac{z}{2\mu}\right) \\
  {}\times \E^{\mu\left(\E^{-\lfrac{x}{\mu}} + \E^{-\lfrac{z}{\mu}}\right)} \E^{-4\mu \E^{-\lfrac{\xi}{2\mu}} \fun{\cosh}{\lfrac{x}{2\mu}} \fun{\cosh}{\lfrac{z}{2\mu}}}\point
\end{multline}
\end{widetext}
The integral representation~\eqref{appeq:third_order_fourier_final} is convenient for the numerical evaluation of $\fun{\Kf{3}}{\xi}$.
At $x = 0$, the square bracket in Eq.~\eqref{appeq:triple_fourier_combined} is understood by continuity, with the value $\left(\lfrac{\mu}{2}\right)\left(1-\E^{-\lfrac{z}{\mu}}\right)^2$.

\section{\label{appsec:broad_distribution_C3}Coefficients of the broad-distribution expansion for the cubic response}

For fixed $\mu > 0$, define
\begin{gather}
  \label{appeq:pnpm_definition}
  \fun{p_n^{\pm}}{\mu} = \left.\frac{\D{}^n}{\D{\xi}^n} \fun{\Kf{3}}{\xi}\right|_{\xi = 0\pm}, \\
  \label{appeq:pn_definition}
  \fun{p_n}{\mu} = \frac{\fun{p_n^+}{\mu} + \fun{p_n^-}{\mu}}2, \\
  \notag
  \fun{q_n}{\mu} = \fun{p_n^+}{\mu} - \fun{p_n^-}{\mu}\point
\end{gather}
One-sided expansion of Eq.~\eqref{appeq:third_order_fourier_final}, or equivalently the large-detuning recursion following from Eq.~\eqref{eq:amplitudes}, shows that $\fun{\Kf{3}}{\xi} \in \mathrm{C}^4$ and $\fun{q_0}{\mu} = \fun{q_1}{\mu} = \fun{q_2}{\mu} = \fun{q_3}{\mu} = \fun{q_4}{\mu} = 0$, while
\begin{gather*}
  \fun{q_5}{\mu} = \frac{5}{16\mu^3}, \qquad \fun{q_6}{\mu} = -\frac{15}{32\mu^4}, \\
  \fun{q_7}{\mu} = \frac{59 - 596\mu}{64\mu^5}, \qquad \fun{q_8}{\mu} = \frac{2992\mu - 155}{128\mu^6}, \\
  \fun{q_9}{\mu} = \frac{50720\mu^2 - 22644\mu + 459}{256\mu^7}, \\
  \fun{q_{10}}{\mu} =\frac{-384800\mu^2 + 94760\mu -1131}{512\mu^8}\point
\end{gather*}
Assuming sufficient piecewise smoothness and decay to justify repeated integration by parts, one obtains the formal endpoint expansion
\begin{gather*}
  \fun{\K{3}}{\nu}\sim\sum_{n=0}^{\infty}\frac{\fun{q_n}{\mu}}{\left(-\I\nu\right)^{n+1}}
\end{gather*}
as $\nu \to+ \infty$.
Since $\fun{q_n}{\mu}=0$ for $0\leq n\leq4$, the expansion starts with the term proportional to $\nu^{-6}$.
For fixed $\mu > 0$, the first terms are
\begin{multline*}
  \fun{\K{3}}{\nu} = -\frac{5}{16\mu^3\nu^6} + \frac{15\I}{32\mu^4\nu^7} + \frac{59 - 596\mu}{64\mu^5\nu^8} \\
  {}+ \frac{\I\left(2992\mu - 155\right)}{128\mu^6\nu^9} + \fun{\bigO}{\nu^{-10}},
\end{multline*}
as $\nu \to +\infty$.
The corresponding principal phase satisfies
\begin{gather*}
  \arg\fun{\K{3}}{\nu} = \piup - \frac{3}{2\mu\nu} + \frac{23 - 1204\mu}{40\mu^3\nu^3} + \fun{\bigO}{\nu^{-5}}\point
\end{gather*}

The two one-sided Taylor expansions can be combined formally as
\begin{gather*}
  \fun{\Kf{3}}{\xi} \sim \sum_{n=0}^{\infty} \frac{\xi^n}{n!} \left[\fun{p_n}{\mu} + \frac{\fun{q_n}{\mu}}{2}\fun{\sign}{\xi} \right]\point
\end{gather*}
Consequently, the broad-distribution expansion of the cubic response has the general form
\begin{multline*}
  \fun{C_3}{\cOmega} \\
  {}\sim 2\piup\sum_{n=0}^{\infty}\frac{\I^n}{n!} \left[\fun{p_n}{\mu}\fun{g^{(n)}}{\cOmega} + \frac{\I\fun{q_n}{\mu}}{2} \Hilbert{g^{(n)}}{\cOmega}\right]\point
\end{multline*}
Equivalently, for the scaled family~\eqref{eq:scaled_family},
\begin{multline*}
  \fun{C_3}{\omega_0 + \gamma x} \\
  {}\sim \frac{2\piup}{\gamma} \sum_{n=0}^{\infty} \frac{\I^n}{n!\gamma^n} \left[\fun{p_n}{\mu}\fun{G^{(n)}}{x} + \frac{\I\fun{q_n}{\mu}}{2} \Hilbert{G^{(n)}}{x}\right]\point
\end{multline*}
These are formal asymptotic series, subject to the standing assumptions of Sec.~\ref{subsec:broad_expansions}.
Since $\fun{q_n}{\mu}=0$ for $0 \leq n \leq 4$, the first Hilbert-transform contribution occurs at the fifth derivative and is $-\left(\lfrac{\piup}{384\mu^3}\right)\Hilbert{g^{(5)}}{\cOmega}$.

For $\xi < 0$, only the first route in Eq.~\eqref{appeq:third_order_fourier_direct} contributes.
Repeated differentiation of this expression gives
\begin{multline}
  \label{appeq:pn_double_integral}
  \fun{p_n}{\mu} = \frac{\fun{q_n}{\mu}}{2} + \frac{\mu^2\E^{2\mu}}{8} \int_0^1 t^{2\mu-1} \left(1-t\right)^2 \E^{-2\mu t}\D{t} \\
  {}\times \int_0^1 \E^{\mu\left(1-t\right)^2u} \fun{P_n}{{t\left[1+\left(1-t\right)u\right]}; \mu} \D{u},
\end{multline}
where the polynomials $P_n$ satisfy the recurrence
\begin{gather*}
  \fun{P_0}{z;\mu} = 1 - z, \\
  \fun{P_{n+1}}{z; \mu} = \left(1-z\right)\fun{P_n}{z; \mu} + \frac{z}{\mu}\frac{\partial}{\partial z}\fun{P_n}{z; \mu}\point
\end{gather*}
The first polynomials required in Eq.~\eqref{appeq:pn_double_integral} are
\begin{gather*}
  \fun{P_1}{z; \mu} = \left(1 - z\right)^2 - \frac{z}{\mu}, \\
  \fun{P_2}{z; \mu} = \left(1 - z\right)^3 - \frac{3z\left(1 - z\right)}{\mu} - \frac{z}{\mu^2}, \\
  \fun{P_3}{z; \mu} = \left(1 - z\right)^4 - \frac{6z\left(1 - z\right)^2}{\mu} - \frac{z\left(4 - 7z\right)}{\mu^2} - \frac{z}{\mu^3}\point
\end{gather*}

For a compact representation of the remaining integrations, introduce the auxiliary function
\begin{multline}
  \label{appeq:J_definition}
  \fun{J_{a,b,k}}{\mu} = \int_0^1 t^{a-1}\left(1-t\right)^b\E^{-2\mu t}\D{t} \int_0^1 u^k\E^{\mu\left(1-t\right)^2u}\D{u} \\
  {}= \frac{1}{k+1} \int_0^1 t^{a-1}\left(1-t\right)^b\E^{-2\mu t} \KummerF{k+1}{k+2}{\mu\left(1-t\right)^2} \D{t},
\end{multline}
where $\Re a > 0$, $\Re b > -1$, and $k$ is a nonnegative integer.
Expanding the polynomials in Eq.~\eqref{appeq:pn_double_integral} then gives the finite representations
\begin{multline*}
  \fun{p_n}{\mu} = \frac{\fun{q_n}{\mu}}2 + \frac{\mu^2\E^{2\mu}}{8} \sum_{r=0}^{n+1} \left. \frac{1}{r!} \frac{\partial^r}{\partial z^r} \fun{P_n}{z;\mu}\right|_{z=0} \\
  {}\times \sum_{k=0}^{r} \binom{r}{k} \fun{J_{2\mu+r, 2+k, k}}{\mu}\point
\end{multline*}
In particular, the first three coefficients reduce to
\begin{gather*}
  \fun{p_0}{\mu} = \frac{\mu\E^{2\mu}}{8} \fun{J_{2\mu + 1, 1, 0}}{\mu}, \\
  \begin{multlined}
    \fun{p_1}{\mu} = \frac{\mu\E^{2\mu}}{16} \\
    {}\times \left[\fun{J_{2\mu + 1, 2, 0}}{\mu} - \fun{J_{2\mu + 1, 3, 1}}{\mu} - 3\fun{J_{2\mu + 2, 2, 1}}{\mu}\right],
  \end{multlined} \\
  \begin{multlined}
    \fun{p_2}{\mu} = -\frac{\E^{2\mu}}{16} \twolineleftright{[}{]}{\fun{J_{2\mu + 1, 1, 0}}{\mu} + \fun{J_{2\mu + 2, 1, 0}}{\mu}}%
    {{} + 2\fun{J_{2\mu + 2, 1, 1}}{\mu} + 2\fun{J_{2\mu + 3, 1, 1}}{\mu}}\point
  \end{multlined}
\end{gather*}
Here, we used the recurrence relations
\begin{gather*}
  \fun{J_{a, b, k}}{\mu} = \fun{J_{a + 1, b, k}}{\mu} + \fun{J_{a, b + 1, k}}{\mu}, \\
  \begin{multlined}
    a\fun{J_{a, b, k}}{\mu} \\
    {}= b\fun{J_{a + 1, b - 1, k}}{\mu} + 2\mu \fun{J_{a + 1, b, k}}{\mu} + 2\mu \fun{J_{a + 1, b + 1, k + 1}}{\mu},
  \end{multlined} \\
  \fun{J_{2\mu, b, k}}{\mu} = \frac{b - 1}{2\mu} \fun{J_{2\mu + 1, b - 2, k}}{\mu} + \fun{J_{2\mu + 1, b, k + 1}}{\mu}\point
\end{gather*}
The second identity requires $\Re b > 0$, and the third requires $\Re b > 1$, so that the corresponding boundary terms vanish.
For $\mu>0$, Eq.~\eqref{appeq:J_definition} gives $\fun{J_{a,b,k}}{\mu}>0$ for real $a > 0$, $b > -1$, and nonnegative integer $k$.
The reduced representations therefore imply $\fun{p_0}{\mu} > 0$ and $\fun{p_2}{\mu} < 0$ for every $\mu > 0$.
Since the separately evaluated inertia-free value is $\fun{p_2}{0} = -\lfrac{1}{16}$, the latter inequality holds for all $\mu \geq 0$.

The auxiliary function~\eqref{appeq:J_definition} has the convergent Kummer-series representation
\begin{multline*}
  \fun{J_{a,b,k}}{\mu} = \sum_{n=0}^{\infty} \frac{\mu^n\fun{\Gamma}{a}\fun{\Gamma}{b+2n+1}}{n!\left(n+k+1\right) \fun{\Gamma}{a+b+2n+1}} \\
  {}\times \KummerF{a}{a+b+2n+1}{-2\mu}\point
\end{multline*}
Alternatively, expansion of both exponentials gives
\begin{multline}
  \label{appeq:J_double_series}
  \fun{J_{a,b,k}}{\mu} \\
  {}= \sum_{m,n=0}^{\infty} \frac{\left(-2\mu\right)^m\mu^n\fun{\Gamma}{a+m}\fun{\Gamma}{b+2n+1}}{m!n!\left(n+k+1\right)\fun{\Gamma}{a+b+m+2n+1}}\point
\end{multline}
The double series~\eqref{appeq:J_double_series} belongs to the Srivastava--Daoust class of double hypergeometric series.\cite{srivastava_multiple_1985}
For generic real $\mu$, no useful reduction to a finite combination of ordinary one-variable generalized hypergeometric functions $\HypergeometricSymbol{p}{q}$ appears to be available.

For a particular $n$, the integration over $u$ in Eq.~\eqref{appeq:pn_double_integral} can be evaluated explicitly.
A subsequent integration by parts gives the simpler exact representations for the first three coefficients,
\begin{gather}
  \label{appeq:p0_elementary_integral}
  \fun{p_0}{\mu} = \frac18 \int_0^1 \left(1 - t\right)^{2\mu}\E^{2\mu t} \frac{\E^{\mu t^2}-1}t \D{t}, \\
  \label{appeq:p1_elementary_integral}
  \begin{multlined}
    \fun{p_1}{\mu} = \frac1{16} \int_0^1 \left(1 - t\right)^{2\mu}\E^{2\mu t} \\
    {}\times \left[\frac{\E^{\mu t^2} - 1}{\mu t^2} \left(3 - 2t\right) - 2\E^{\mu t^2} \left(1 - t\right) - 1\right]\D{t},
  \end{multlined} \\
  \label{appeq:p2_elementary_integral}
  \begin{multlined}
    \fun{p_2}{\mu} = \frac{1}{8} \int_0^1 \left(1 - t\right)^{2\mu}\E^{2\mu t} \\
    {}\times \twolineleftright{[}{]}{\frac{\E^{\mu t^2} - 1 -\mu t^2}{\mu^2 t^3} \left(6 - 6t + t^2\right)}%
    {{}- \frac{\E^{\mu t^2} - 1}{\mu t} \left(3 - 5t + t^2\right) - \E^{\mu t^2}t^2 \left(3 - 2t\right) - t}\D{t}\point
  \end{multlined}
\end{gather}
The right-hand sides of Eqs.~\eqref{appeq:p0_elementary_integral} and \eqref{appeq:p1_elementary_integral} extend continuously to $\mu = 0$ and give $\fun{p_0}{0} = \fun{p_1}{0} = 0$, with the quotient in Eq.~\eqref{appeq:p1_elementary_integral} interpreted by continuity.
Equation~\eqref{appeq:p2_elementary_integral}, by contrast, represents the positive-mass branch; its limit as $\mu \to 0+$ does not reproduce the separately evaluated value $\fun{p_2}{0}$.
Besides the exact inertia-free zero $\fun{p_1}{0} = 0$, numerical evaluation of Eq.~\eqref{appeq:p1_elementary_integral} gives one further zero at $\mu \approx 1.30609$; the coefficient is positive between the two zeros and negative beyond the second one.

Expansion of the integrands in Eqs.~\eqref{appeq:p0_elementary_integral}--\eqref{appeq:p2_elementary_integral} at fixed $t$ gives the regular expansions of $\fun{p_0}{\mu}$ and $\fun{p_1}{\mu}$ at $\mu = 0$, together with the asymptotic expansion of the positive-mass branch of $\fun{p_2}{\mu}$ as $\mu\to0+$:
\begin{gather*}
  \fun{p_0}{\mu} = \frac{\mu}{16} - \frac{17\mu^2}{192} + \fun{\bigO}{\mu^3}, \\
  \fun{p_1}{\mu} = \frac{\mu}{192} - \frac{97\mu^2}{5760} + \fun{\bigO}{\mu^3}, \\
  \fun{p_2}{\mu} = -\frac{11}{192} + \frac{107\mu}{1920} + \fun{\bigO}{\mu^2}\point
\end{gather*}
Unlike $\fun{p_0}{\mu}$ and $\fun{p_1}{\mu}$, the second-order coefficient does not vanish in the small-mass limit, which differs from the inertia-free value: $\lim_{\mu \to 0+} \fun{p_2}{\mu} = -\lfrac{11}{192} \neq \fun{p_2}{0} = -\lfrac{1}{16}$.
This is another manifestation of the nonuniformity of the broad-distribution expansion as $\mu \to 0$.

For the large-mass expansion, the endpoint exponents are
\begin{gather*}
  2\fun{\ln}{1-t}+2t=-t^2-\frac{2t^3}{3}-\frac{t^4}{2}+\fun{\bigO}{t^5}, \\
  2\fun{\ln}{1-t}+2t+t^2=-\frac{2t^3}{3}-\frac{t^4}{2}+\fun{\bigO}{t^5}\point
\end{gather*}
The two exponential factors in Eqs.~\eqref{appeq:p0_elementary_integral}--\eqref{appeq:p2_elementary_integral} are therefore localized on the scales $t=\fun{\bigO}{\mu^{-\lfrac{1}{2}}}$ and $t=\fun{\bigO}{\mu^{-\lfrac{1}{3}}}$.
Matching these regions and using $m_{x+3}=\lfrac{x m_x}{2}$ gives
\begin{gather*}
  \fun{p_0}{\mu}=\frac{\cLambda_\mu}{48}-\frac{m_1}{96\mu^{\lfrac{1}{3}}}+\frac{\sqrt{\piup}}{48\sqrt{\mu}}+\fun{\bigO}{\mu^{-\lfrac{2}{3}}}, \\
  \fun{p_1}{\mu}=-\frac{m_1}{24\mu^{\lfrac{1}{3}}}+\frac{5\sqrt{\piup}}{32\sqrt{\mu}}-\frac{m_2}{16\mu^{\lfrac{2}{3}}}+\fun{\bigO}{\mu^{-1}\ln\mu}, \\
  \fun{p_2}{\mu}=-\frac{\cLambda_\mu-2}{16\mu}+\frac{3m_1}{32\mu^{\lfrac{4}{3}}}-\frac{11\sqrt{\piup}}{32\mu^{\lfrac{3}{2}}}+\fun{\bigO}{\mu^{-\lfrac{5}{3}}}
\end{gather*}
as $\mu\to\infty$, where $m_x=\fun{\Gamma}{\lfrac{x}{3}}\left(\lfrac{3}{2}\right)^{\lfrac{x}{3}}$ for $x>0$, $\cLambda_\mu=\fun{\ln}{\lfrac{9\mu}{4}}+\gammaE$, and $\gammaE$ is Euler's constant.

\bibliographystyle{aipnum4-2}
\bibliography{shapesensitivity}

\end{document}